\documentclass[12pt,a4]{article}
\usepackage{amsthm,amsmath,latexsym,amssymb,amsfonts,amscd}
\usepackage{graphics,lscape,fancyhdr,array,stmaryrd,euscript}
\usepackage{empheq}
\usepackage{dsfont}
\usepackage{verbatim,mathrsfs}
\usepackage{color,tikz,tikz-cd}
\usetikzlibrary{arrows.meta,decorations.markings}
\usepackage{relsize,slashed}
\numberwithin{equation}{section}
\usepackage{hyperref}
\newcommand{\pl}{\partial}

\usepackage{hyperref}

\usepackage[numbers,sort&compress]{natbib}
\usepackage[nottoc]{tocbibind}

\newcommand{\bry}{{{\bar{y}}}}

\newcommand{\brk}{{{\bar{k}}}}

\newcommand{\fud}[2]{{}^{#1}{}_{#2}\,}
\newcommand{\fdu}[2]{{}_{#1}{}^{#2}\,}

\DeclareMathOperator{\sign}{sign}

\newcommand{\besubeqs}{\begin{subequations}}
\newcommand{\esubeqs}{\end{subequations}}

\newcommand{\gers}[1]{{\llbracket #1\rrbracket}}

\newcommand{\Ainf}{\mathcal{A}}
\newcommand{\Ainfdouble}{\mathcal{A}_{\mathbb{Z}_2}}
\newcommand{\AAinf}{\mathcal{B}}
\newcommand{\hs}{{\ensuremath{\mathrm{hs}}}}
\newcommand{\hsdouble}{{\ensuremath{\mathrm{hs}_{\mathbb{Z}_2}}}}

\newcommand{\hhbar}{{\lambda}}

\newcommand{\mw}{{\boldsymbol{w}}}

\newcommand{\VV}{{\mathcal{V}}}
\newcommand{\UU}{{\mathcal{U}}}

\begin{document}
\pagenumbering{gobble}
\hfill
\vskip 0.01\textheight
\begin{center}
{\Large\bfseries 
On a reasonably local higher-spin gravity dual to \\ [3mm]
Chern--Simons vector-models}

\vspace{0.4cm}

\vskip 0.03\textheight
\renewcommand{\thefootnote}{\fnsymbol{footnote}}
Alexey \textsc{Sharapov}${}^{a}$ and 
Evgeny \textsc{Skvortsov}\footnote{Research Associate of the Fund for Scientific Research -- FNRS, Belgium}${}^{b}$
\renewcommand{\thefootnote}{\arabic{footnote}}
\setcounter{footnote}{0}
\vskip 0.03\textheight

{\em ${}^{a}$ Physics Faculty, Tomsk State University, \\Lenin ave. 36, Tomsk 634050, Russia}\\
\vspace*{5pt}
{\em ${}^{b}$ Service de Physique de l'Univers, Champs et Gravitation, \\ Universit\'e de Mons, 20 place du Parc, 7000 Mons, 
Belgium}

\end{center}

\vskip 0.02\textheight

\begin{abstract}
We construct quartic interaction vertices for the higher-spin gravity duals to Chern--Simons vector models by combining chiral and anti-chiral sectors through a new product of $A_\infty$-algebras. The resulting vertices are free from field-redefinition redundancies and yield finite, well-defined contact contributions to boundary four-point correlation functions. This provides a concrete setting in which to address questions of bulk locality arising both in holographic reconstruction from CFT data and in existing higher-spin formulations. Our construction builds on~\texttt{[arXiv:2612.39813]}, which relates the vertices of chiral higher-spin gravity to indicator functions of concave polygons and offers a geometric framework for determining interactions.
\end{abstract}

\newpage
\pagenumbering{arabic}
\setcounter{page}{2}
\tableofcontents
\newpage

\section{Introduction}
\label{sec:intro}

Constructing simple and calculable models of the AdS/CFT correspondence is important for understanding the principles of quantum gravity. Such models can clarify how bulk dynamics emerges from boundary degrees of freedom and provide a controlled setting in which to investigate the role of locality in a quantum theory of spacetime. They are especially valuable when the boundary theory also connects to physical phenomena of independent interest. (Chern--Simons) vector models offer an attractive arena in this respect \cite{Klebanov:2002ja,Sezgin:2003pt,Leigh:2003gk,Giombi:2011kc}, combining analytic control at large $N$ with connections to critical phenomena, anyonic matter, and quantum Hall physics. An explicit realization of their bulk duals could therefore illuminate both the structure of quantum gravity and the dynamics of quantum matter. Among other things, the bulk dual can explain $3d$ bosonization duality, at least in the large-$N$ limit. Despite this promise, translating the relative simplicity of the boundary description into a calculable higher-spin theory with well-defined interactions has proved challenging.

Two related issues illustrate these difficulties. In~\cite{Bekaert:2015tva}, holographic reconstruction of the quartic scalar self-interaction from the free CFT yielded a vertex with exchange-type singularities, raising questions about the locality of the resulting bulk description. On the bulk side, the analysis of~\cite{Boulanger:2015ova}, building on earlier observations~\cite{Kristiansson:2003xx,Giombi:2009wh,Giombi:2010vg,Giombi:2011kc}, highlighted the need to supplement Vasiliev's equations with a concrete prescription for extracting well-defined interaction vertices. While certain low-order contributions can be obtained unambiguously, extending these results to a systematic definition of the interactions requires additional input, which is equivalent to constructing an actual theory.\footnote{The overall conclusions of~\cite{Giombi:2009wh,Giombi:2010vg,Giombi:2011kc} were encouraging, although difficulties encountered in some three-point functions left aspects of the perturbative prescription to be clarified.} Note that the first issue arises at quartic order, whereas the second is already present at the level of three-point functions. 

These two difficulties reflect two distinct---though ultimately intertwined---aspects of (non)locality in higher-spin theories, which it is helpful to distinguish informally before giving precise definitions:
\begin{description}
    \item[Physical nonlocality] occurs when a quartic (or higher-order) vertex exists\footnote{``Exists'' here means, in practice, that one can write down the most general ansatz for the interactions and fix the coefficients so that the correct correlation function is reproduced. This was explicitly achieved in \cite{Bekaert:2014cea,Bekaert:2015tva} for the scalar quartic interaction in the bulk required to reproduce the four-point function of $J_0=\phi^2$ in the free boson CFT, once summed with the corresponding exchange diagrams.} and yields the correct amplitude or correlator (possibly upon specifying a prescription to sum over infinitely many derivatives, spins, and fields), yet is too nonlocal within a standard field-theoretic framework---for example, exhibiting the same singularity structure as an exchange diagram. Since three-point amplitudes and correlators are kinematically fixed up to a few constants (once the external legs are specified), physical nonlocality can appear only from four-point functions onward.

    \item[Clone nonlocality] occurs when the space of independent interactions is not properly fixed, so that one and the same interaction appears in the form of infinitely many clones with a growing number of derivatives, related by (potentially nonlocal) field redefinitions, all of which contribute to the same amplitude or correlator. For instance, instead of a single $a_0\phi^3$ vertex, one retains $a_k \phi (\pl^k \phi)^2$ for all $k$, each contributing to the same correlator $\langle OOO\rangle$. This issue does not arise in any low-spin field theory, but it can readily occur in a theory with infinitely many fields and a globally unbounded number of derivatives.   
\end{description}

The physical nonlocality of AdS/CFT duals to (Chern--Simons) vector models could pose a serious obstacle to developing higher-spin/vector-model duality, as it would imply that standard field-theoretic tools, such as the Noether procedure, are unsuitable for constructing the theory in question. The possibility that higher-spin gravities are ``too nonlocal'' has been discussed in a number of papers \cite{Bekaert:2015tva,Maldacena:2015iua,Sleight:2017pcz,Ponomarev:2017qab} from the AdS/CFT perspective. In flat space, there are rigorous no-go results implying that a unitary, parity-even higher-spin gravity must be nonlocal \cite{Bekaert:2010hp,Roiban:2017iqg,Ponomarev:2017nrr,Taronna:2017wbx,Serrani:2026dbs}. One way to see this is to show that the Noether procedure is obstructed at quartic order \cite{Bekaert:2010hp} provided one insists on locality; another is to examine the factorization channels of quartic amplitudes of higher-spin fields \cite{Roiban:2017iqg,Taronna:2017wbx}. Somewhere between on-shell amplitudes and the Noether procedure lie the results obtained within the light-cone approach \cite{Ponomarev:2017nrr,Serrani:2026dbs}. We emphasized ``parity-even'' and ``unitary'' above because there exist numerous self-dual higher-spin theories \cite{Metsaev:1991mt,Metsaev:1991nb,Ponomarev:2016lrm,Ponomarev:2017nrr,Krasnov:2021nsq, Monteiro:2022xwq,Serrani:2025owx}, as well as conformal higher-spin gravities \cite{Segal:2002gd,Tseytlin:2002gz,Bekaert:2010ky}. 

Currently, there are no invariant results that favor an anti-de Sitter background over flat space as far as the higher-spin problem is concerned. For instance, there is a one-to-one correspondence between cubic vertices in flat and $(A)dS_4$ spaces. One important, albeit purely technical, subtlety is that what looks like a naked $1/\square$ nonlocality in flat space becomes $1/(\square+\Lambda)$ in $(A)dS$, since massless fields acquire mass-like terms measured in units of the cosmological constant. One can expand $1/(\square+\Lambda)$ and disguise it as an infinite series in derivatives, which can happen already at the cubic level via $a_k \phi (\pl^k \phi)^2$. At the same time, starting at quartic order, the most general ansatz for interactions is also a (doubly) infinite series in derivatives, designed to match a function $F(s,t)$ of two conformal cross-ratios on the CFT side. Therefore, one must exercise extra care in $(A)dS$, as the genuine degree of (non)locality of a given vertex may not be immediately apparent. 

In what follows, we restrict ourselves to $(A)dS$ and call an expression {\em nonlocal} if it remains an infinite series in derivatives when all external legs are fixed, and {\em local} if it contains only finitely many derivatives for fixed external legs. A theory whose interactions are all local in this sense---which we refer to as perturbatively local---can still involve a globally unbounded number of derivatives, as the derivative order may grow with the spins of the external legs. Prime examples of perturbatively local higher-spin theories are chiral higher-spin gravity and conformal higher-spin gravity. 

Clone nonlocality is specific to the approach developed in \cite{Vasiliev:1988sa}, which culminated in Vasiliev's equations \cite{Vasiliev:1990cm,Vasiliev:1992av}, where the central idea is to formulate the equations of motion as a Free Differential Algebra (FDA) \cite{Sullivan77, vanNieuwenhuizen:1982zf,DAuria:1980cmy}. In modern terms, this amounts to constructing an $L_\infty$-algebra (or, in fact, an $A_\infty$-algebra), i.e., a homological vector field $Q$ with $Q^2=0$, from which the equations of motion follow as the sigma-model condition $d\mw = Q(\mw)$ on an infinite-dimensional target space. This formalism effectively conceals the presence of infinitely many auxiliary fields expressed as higher derivatives (of potentially infinite order) of the physical fields; consequently, a seemingly innocuous multilinear vertex can generate a nonlocality that yields a divergent contribution to a physical observable, e.g., via $a_k \phi (\pl^k \phi)^2$, see Appendix \ref{app:clones}. Within the Noether procedure, one always fixes a basis of independent interactions (i.e., mods out by field redefinitions), so this problem does not arise. 

A similar issue could in principle arise in string field theory, since its interactions are nonlocal and it could therefore be difficult to distinguish a minimal basis of nonlocal interactions from an overcomplete set plagued by the clone problem. Fortunately, string field theory is constructed to reproduce string amplitudes, which ensures that this problem is absent; however, a bottom-up construction of string field theory could easily encounter it. By contrast, the approach of \cite{Vasiliev:1988sa} makes it possible to write down a general ansatz for higher-spin gauge-invariant interactions---a useful feature that was initially interpreted as providing a complete dynamical theory, prior to the analyses of \cite{Boulanger:2015ova}. In general, however, this ansatz spans an overcomplete set of nonlocal interactions, exhibiting the clone problem in its most severe form. As shown in \cite{Boulanger:2015ova}, already cubic interactions produce divergent correlators due to the clone problem, as the correlators are essentially proportional to a sum over $a_k$, which can be an arbitrary numerical sequence unless locality or another selection principle is imposed. 

In this paper, we overcome both obstacles up to the order required to determine all four-point AdS/CFT correlators of higher-spin gravity. We retain the main advantage of the FDA approach, namely the ability to work with higher-spin covariant quantities, while avoiding Vasiliev's equations, as the standard perturbative extraction of vertices from them inherently suffers from the clone problem and leads to divergent correlators. Indeed, efforts to modify the perturbative extraction procedure from Vasiliev's equations have so far faced difficulties in reproducing even the vertices of (perturbatively local) chiral higher-spin gravity \cite{Sharapov:2022faa,Sharapov:2022awp,Sharapov:2022wpz,Sharapov:2022nps}.

Our main tool is the fact that infinitely many (local) vertices of chiral higher-spin gravity are explicitly known \cite{Sharapov:2022faa,Sharapov:2022awp,Sharapov:2022wpz,Sharapov:2022nps}, as are the anti-chiral vertices. A key technical idea is to search directly for an $A_\infty$-algebra that encodes the vertices in the equations of motion. The $A_\infty$-algebra underlying chiral higher-spin gravity possesses several remarkable properties: for instance, its vertices are related by dualities (the algebra is cyclic) and by (braided) shuffle relations, which reduce the independent structure maps to a single one at each order. Moreover, in dual space (essentially after a Fourier transform), the vertices reduce simply to indicator functions of certain polygons \cite{Sharapov:2026dyk}. The full $A_\infty$-algebra of a higher-spin gravity dual to (Chern--Simons) vector models admits the decomposition
\begin{align}\label{MdecompositionA}
    M=\sum_{n\geq2} M_n\,, && M_n&=\sum_{i+j=n-2} g^i \bar{g}^j M_n^{i,j}\,,
\end{align}
where the maps at $g=0$ and $\bar{g}=0$ correspond to the (anti-)chiral vertices, and $M_2$ defines the higher-spin algebra. The problem is thus to fill in the mixed sector where $g\bar{g}\neq 0$. This can be done directly because: (i) the chiral vertices take a transparent form in dual space; (ii) the relevant differential is elementary (turning out to be the Alexander--Spanier differential, as we will see); and (iii) this differential admits a remarkably simple contracting homotopy. On the mathematical side, combining the chiral and anti-chiral sectors together with the mixed ones gives rise to a new type of ``tensor'' product of $A_\infty$-algebras.

Using the framework outlined above, we construct all the vertices needed to compute arbitrary four-point functions in the bulk dual of Chern--Simons vector models, although we do not undertake the explicit computation of all four-point correlators here. By construction, the resulting vertices are free from the clone problem. However, the quartic vertices are nonlocal in the naive sense, i.e., they involve infinitely many independent structures in the basis of quartic contact terms. Our crucial consistency check is therefore whether the quartic vertex yields a well-defined, finite contribution to the four-point function.  

The paper is organized as follows. In Section~\ref{sec:FDA}, we briefly review the relation between free differential algebras, equations of motion, and $L_\infty$- and $A_\infty$-algebras. In Section~\ref{sec:singlecopy}, we recall key properties of chiral vertices, as they serve as the building blocks for the mixed sector. In Section~\ref{sec:doublecopy}, we introduce a new type of product of $A_\infty$-algebras and specialize it to the case where the two factors correspond to the chiral and anti-chiral sectors. Quartic vertices in the mixed sector are constructed in Section~\ref{sec:mixedmaps}. The corresponding contact terms are analyzed in Section~\ref{sec:contact}, where we also place our results in the context of the relevant literature. Finally, we present our conclusions in Section~\ref{sec:conclusions}. Several technical details and explicit expressions are relegated to the appendices, which are referenced throughout the text.

\section{From FDA to A-infinity}
\label{sec:FDA}

Higher-spin gravities form a special class of field theories for at least three reasons: (a) they possess an infinite-dimensional symmetry, which motivates the use of frameworks that take full advantage of this structure; (b) their interactions involve higher derivatives; and (c) since the graviton is merely one member of the higher-spin multiplet, the standard gravitational covariant derivative is not a higher-spin-covariant object. As a way to address (a)--(c), it was suggested in \cite{Vasiliev:1988sa} to formulate the equations of motion as a {\em free differential algebra} (FDA)---a concept that had shortly before been imported into physics \cite{vanNieuwenhuizen:1982zf,DAuria:1980cmy} in the context of supergravity\footnote{Extended supergravities exhibit a milder version of the same features: extended symmetries and nontrivial multiplets involving higher-degree forms that do not naturally fit within the framework of ordinary Lie algebras.} from mathematics \cite{Sullivan77}. 

Unless one faces a severe instance of (a)--(c), the FDA approach does not appear to offer significant advantages. Even though any system of PDEs can, in principle, be rewritten as an FDA \cite{Barnich:2010sw}, casting even well-known theories into this form is notoriously difficult; see, e.g., \cite{Misuna:2022cma,Misuna:2024dlx}. Consequently, FDAs are primarily used in the context of higher-spin gravities. It is not the purpose of this paper to introduce all the ingredients systematically or pedagogically; we refer the reader to \cite{Didenko:2014dwa} and the original work \cite{Vasiliev:1988sa}. An additional key feature of the higher-spin problem---implicitly utilized in \cite{Vasiliev:1988sa} and made explicit in \cite{Sharapov:2019vyd}---is that the underlying algebraic structure is a strong homotopy algebra of the $A_\infty$ type. 

The equations of motion are thus sought in the form of an FDA. In practice, one considers a set of differential forms $\mw^A=\mw^A(x,dx)$ of various degrees satisfying
\begin{equation}\label{EoM}
    d\mw^A=\sum_{n=2}^\infty Q^A_{A_1\cdots A_n}\mw^{A_1}\wedge \cdots \wedge \mw^{A_n}\,.
\end{equation}
Here, $d$ is the de Rham exterior differential. Formal consistency (Frobenius integrability, $d^2=0$) of these equations implies that the odd vector field
\begin{equation}\label{Q}
Q=\sum_{n=2}^\infty w^{A_1}\cdots w^{A_n}Q_{A_1\cdots A_n}^A\frac{\partial}{\partial w^A}
\end{equation}
is nilpotent, $Q^2=0$. Here, $w^A$ denote formal graded-commutative coordinates on a supermanifold, carrying the same form degrees as $\mw^A(x,dx)$. It is well known \cite{Alexandrov:1995kv} that the Taylor coefficients of such a vector field $Q$ define the structure maps $l_n(x_1,\dots,x_n)$ of an $L_\infty$-algebra.

A crucial step is to assume that this $L_\infty$-algebra arises via graded symmetrization from the structure maps $m_n(x_1,\dots,x_n)$ of an underlying $A_\infty$-algebra. This is a strong homotopy generalization of the well-known fact that any associative algebra gives rise to a Lie algebra via its commutator bracket. In particular, the Lie algebra of higher-spin symmetries is the commutator Lie algebra of an associative higher-spin algebra. 

In the higher-spin setting, the minimal field content consists solely of one-forms $\omega$ and zero-forms $C$ \cite{Vasiliev:1988sa}. Consequently, the most general FDA---equivalently, the equations of motion---takes the form
\besubeqs\label{eq:chiraltheory}
\begin{align} 
  \label{V}  d\omega&= \VV(\omega, \omega) +\VV(\omega,\omega,C)+\VV(\omega,\omega,C,C)+\dots\,,\\
  \label{U}  dC&= \UU(\omega,C)+ \UU(\omega,C,C)+\dots \,.
\end{align}
\esubeqs
The bilinear vertices are fixed by the free theory, whereas the cubic and higher-order vertices $\VV$ and $\UU$ remain to be determined. Assuming they originate from an $A_\infty$-algebra, it is convenient to decompose them into components corresponding to all possible orderings of their arguments, e.g.,
\begin{align}
    \VV(\omega,\omega,C)\rightarrow \VV_1(\omega,\omega,C)+\VV_2(\omega,C,\omega)+\VV_3(C,\omega,\omega)    \,.
\end{align}
In what follows, we will work exclusively in the framework of $A_\infty$-algebras.

\subsection[The A-infinity approach]{The $A_\infty$ approach}
\paragraph{Initial data.}
The ordered higher-spin vertices are encoded by an $A_\infty$-structure
on $V=\hs[1]\oplus M$, with the associative algebra $A=\hs$ in degree
$-1$ and its bimodule $M$ in degree zero.\footnote{Here, we prefer to flip the sign of the degrees as compared to the form degree in the corresponding FDA/$L_\infty$-algebra. } For $a,b,c\in\hs$ and
$\alpha,\beta,\gamma\in M$, the binary operation $m_2$ is defined by 
\[
 m_2(a,b)=a\star b\,,\qquad m_2(a,\alpha)=a\alpha\,,\qquad
 m_2(\alpha,a)=-\alpha a\,,\qquad m_2(\alpha,\beta)=0\,.
\]
We use juxtaposition for both module actions and write $ab=a\star b$ for the product in $\hs$.
Associativity and the bimodule axioms are expressed by the Gerstenhaber bracket $\gers{m_2,m_2}=0$,
which for homogeneous $x,y,z\in V$ reads
\[
 m_2(m_2(x,y),z)+(-1)^{|x|}m_2(x,m_2(y,z))=0 \,.
\]

\paragraph{Higher maps.}
We seek a solution $m=m_2+m_3+\cdots$ to the Maurer--Cartan equation
$\gers{m,m}=0$, see Appendix \ref{app:Ainfinity} for a brief overview of $A_\infty$-algebras. Since $|m_n|=+1$, a vertex with $r$ algebra inputs
has output degree $1-r$. Thus, algebra-valued vertices require two
algebra inputs, whereas module-valued vertices require one. For $m_3$, each case
admits three distinct orderings.

The Gerstenhaber bracket defines the Hochschild differential
$\delta_H f=\gers{m_2,f}$, which squares to zero by virtue of the graded Jacobi
identity (see Appendix~\ref{app:Ainfinity}). At leading order, we find
\[
 \delta_H m_3=\gers{m_2, m_3}=0\,,\qquad
 m_3\sim m_3+\delta_H f\,,
\]
where $f$ is an arbitrary degree-zero bilinear map generating a quadratic field
redefinition. Inequivalent cubic deformations of $m_2$ are therefore classified
by Hochschild cohomology (see, e.g., \cite{AFLS} for explicit computations). For example, evaluated on three algebra inputs and one module input, the above cocycle condition reads
\begin{subequations}\label{m3stasheff}
\begin{align}
 -a m_3(b,c,\alpha)+m_3(ab,c,\alpha)-m_3(a,bc,\alpha)+m_3(a,b,c\alpha)&=0\,,\\
 m_3(a,b,\alpha)c-a m_3(b,\alpha,c)+m_3(ab,\alpha,c)
 -m_3(a,b\alpha,c)-m_3(a,b,\alpha c)&=0\,,\\
 m_3(a,\alpha,b)c-a m_3(\alpha,b,c)+m_3(a\alpha,b,c)
 +m_3(a,\alpha b,c)-m_3(a,\alpha,bc)&=0\,,\\
 m_3(\alpha,a,b)c-m_3(\alpha a,b,c)+m_3(\alpha,ab,c)-m_3(\alpha,a,bc)&=0\,.
\end{align}
\end{subequations}
The six orderings with two algebra and two module inputs yield the
module-valued equations.

At the next order, we obtain $\delta_H m_4=-\tfrac12\gers{m_3,m_3}$. Therefore, the 
obstruction to the existence of $m_4$ is the Hochschild cohomology class of the Gerstenhaber square $\gers{m_3,m_3}$. Even when
this class vanishes, one still needs to find an explicit primitive $m_4$.

\section{Single copy: chiral vertices}
\label{sec:singlecopy}
In this section, we review the construction of $A_\infty$-algebra underlying chiral higher-spin gravity \cite{Sharapov:2022faa,Sharapov:2022awp,Sharapov:2022wpz,Sharapov:2022nps}. The corresponding structure maps can be called chiral vertices. 

\subsection{Initial data and bilinear maps}
\paragraph{Higher-spin algebra.}
The higher-spin algebra $\hs=A_1^\hhbar$ is generated by the two components of
a spinor $\hat y_A$, $A=1,2$, subject to the commutation relations 
$[\hat y_A,\hat y_B]=-2\hhbar\,\epsilon_{AB}$.
For $\lambda\neq0$ this is just the Weyl algebra of a single oscillator: up to normalization, the two components of $\hat y_A$ can be identified
with the annihilation and creation operators $a$ and $a^\dagger$.
In the Weyl symbol realization, elements of $\hs$ are polynomials
in two commuting variables $y^A$ and all dependence of $\lambda$
resides in the Moyal--Weyl star-product
\begin{equation}\label{hsalgebra}
 (f\star g)(y)=
 \left.\exp[p_{01}+p_{02}+\hhbar\,p_{12}]\,
 f(y_1)\,g(y_2)\right|_{y_i=0}\,.
\end{equation}
Here, $p_0^A=y^A$, $p_i^A=\pl_{y_i}^A$, and $p_{ij}=p_i\cdot p_j$,
with $a\cdot b=a^Ab_A$ (for more details on our conventions, see Appendix \ref{app:notation} and Appendix \ref{app:symbols} for how to encode vertices via symbols of poly-differential operators). The terms $p_{01}$ and $p_{02}$ shift both
arguments to $y$, while $p_{12}$ contracts indices between the two
symbols. We shall often leave the evaluation at $y_i=0$ implicit.
The deformation parameter $\lambda$ is related to the cosmological
constant. Setting $\lambda=0$ recovers the ordinary polynomial
algebra $\mathbb C[y^A]$.

The bilinear map $m_2$ restricted to two algebra inputs is therefore
$m_2(a,b)=a\star b$, which gives the bilinear $L_\infty$ vertex
$\VV(\omega,\omega)=\omega\star\omega$ in the equations of motion \eqref{V}.

\paragraph{Module.}
For the degree-zero part of the $A_\infty$-algebra we choose the
canonical dual bimodule $\hs^*$. We represent a functional $\alpha$
by its generating function $\alpha(y)$ via the pairing
\begin{equation}\label{pairing}
 \langle a|\alpha\rangle=-\langle\alpha|a\rangle
 =\left.\exp[p_{12}]\,a(y_1)\,\alpha(y_2)\right|_{y_i=0}\,.
\end{equation}
The pairing is nondegenerate in each homogeneous degree. Thus
polynomials realize the restricted dual, while arbitrary linear
functionals correspond to formal power series.

The left action on $\hs^*$ is dual to right multiplication in $\hs$,
and conversely. In our shifted convention this gives
\begin{equation}
 \begin{aligned}
 m_2(a,\alpha)&=\phantom{-}\left.\exp[\hhbar\,p_{01}+p_{02}+p_{12}]\,
                   a(y_1)\,\alpha(y_2)\right|_{y_i=0}\,,\\
 m_2(\alpha,a)&=-\left.\exp[p_{01}-\hhbar\,p_{02}-p_{12}]\,
                   \alpha(y_1)\,a(y_2)\right|_{y_i=0}\,.
 \end{aligned}
\end{equation}
At $\lambda=0$ the generators act by differentiation,
$m_2(y_A,\alpha)=-\pl_A^y\alpha$ and
$m_2(\alpha,y_A)=\pl_A^y\alpha$.
At $\lambda=1$ the first exponential coincides with the kernel
of~\eqref{hsalgebra}, while the second is obtained from the same
kernel by reversing the sign of $p_2$. This gives the familiar
twisted-adjoint action~\cite{Vasiliev:1999ba}:
$m_2(a,\alpha)=a\star\alpha$ and
$m_2(\alpha,a)=-\alpha\star\pi(a)$, where $\pi(a)=\tilde a=a(-y)$.

Graded symmetrization combines the two orderings into the bilinear
$L_\infty$ vertex
\begin{equation}
 \UU(\omega,C)=
 \underbrace{m_2(\omega,C)}_{\UU_1(\omega,C)}
 +\underbrace{m_2(C,\omega)}_{\UU_2(C,\omega)}\,,
\end{equation}
which enter the equation of motion \eqref{U}.

\subsection{Higher maps}
\paragraph{Master action and dualities.} The $A_\infty$-algebra of chiral higher-spin gravity is cyclic. Using the natural pairing \eqref{pairing} between the algebra and the module, one can construct the scalar-valued pairings
\begin{align}
\begin{aligned}
    \langle m(\alpha_1,\dots,\alpha_i,a,\alpha_{i+1},\dots,\alpha_j,b,\alpha_{j+1},\dots,\alpha_n)| \alpha_0\rangle\,,\\
    \langle a| m(\alpha_0,\dots,\alpha_i,b,\alpha_{i+1},\dots,\alpha_n)\rangle
\end{aligned}
\end{align}
and require them to be related by cyclicity, which reduces the number of independent maps at each order. In general, there is no guarantee that a given $A_\infty$-algebra admits a cyclic structure. Fortunately, the $A_\infty$-algebra $\Ainf$ underlying chiral higher-spin gravity is cyclic, so all structure maps can be encoded in a single master action\footnote{The term ``master action'' is justified \cite{Sharapov:2023erv} because it satisfies a classical master equation, which is a noncommutative analogue of the BV bracket with respect to $\langle \bullet |\bullet\rangle$.}
\begin{align}
    S(\alpha_0, \alpha_1,\dots,\alpha_i,a,\alpha_{i+1},\dots,\alpha_j,b,\alpha_{j+1},\dots,\alpha_n)
\end{align}
obeying graded cyclicity:
\begin{equation}\label{eq:cyS-cyclicA}
 S_N(w_1,w_2,\dots,w_{N+2})
 =(-1)^{|w_1|\sum_{r=2}^{N+2}|w_r|}
 S_N(w_2,\dots,w_{N+2},w_1)\,.
\end{equation}
The master symbol $S_N$ has two algebra slots and $N$ module slots.
Denote the momentum vector of the marked slot by $\xi$ for the module and
by $p$ for the algebra, with the remaining vectors $p_1,\dots,p_{N+1}$
following in cyclic order. In the formulas below, two of these remaining vectors correspond
to algebra slots in the first line, and one in the second.
Since only the algebra slots are odd, graded cyclicity reduces to
\begin{equation}\label{eq:cyS-cyclicB}
 \begin{aligned}
 S_N(\xi,p_1,\dots,p_{N+1})&= S_N(p_1,\dots,p_{N+1},\xi)\,,\\
 S_N(p,p_1,\dots,p_{N+1})&=-S_N(p_1,\dots,p_{N+1},p)\,.
 \end{aligned}
\end{equation}
Let $p_0^A=y^A$ be the output variable. In accordance with the definition of the pairing, the algebra-valued vertex $\mathcal V$ and the module-valued vertex $\mathcal U$ are extracted as
\begin{equation}\label{eq:disk-extractB}
 \begin{aligned}
 \mathcal V(p_0;p_1,\dots,p_{N+1})&= S_N(p_1,\dots,p_{N+1},-p_0)\,,\\
 \mathcal U(p_0;p_1,\dots,p_{N+1})&=-S_N(p_1,\dots,p_{N+1},p_0)\,.
 \end{aligned}
\end{equation}
Moving the marked slot to the left via \eqref{eq:cyS-cyclicB} yields instead
\begin{equation}\label{eq:disk-extractC}
 \begin{aligned}
 \mathcal V(p_0;p_1,\dots,p_{N+1})&=S_N(-p_0,p_1,\dots,p_{N+1})\,,\\
 \mathcal U(p_0;p_1,\dots,p_{N+1})&=S_N(p_0,p_1,\dots,p_{N+1})\,.
 \end{aligned}
\end{equation}
Conversely, appending the marked slot on the right reconstructs the
master symbol from either vertex:
\begin{equation}\label{eq:disk-extractA}
 \begin{aligned}
 S_N(p_1,\dots,p_{N+1},\xi)&= \mathcal V(-\xi;p_1,\dots,p_{N+1})\,,\\
 S_N(p_1,\dots,p_{N+1},p)&=-\mathcal U(p;p_1,\dots,p_{N+1})\,.
 \end{aligned}
\end{equation}
In practice, we always ``rotate'' the master action into the form where the first argument belongs to the algebra:
\begin{align}
    S_N(p_1,\boldsymbol\xi,p_2,\boldsymbol\eta)\equiv S_N(p_1,\xi_1,\dots,\xi_k,p_2,\eta_1,\dots,\eta_r)\,,
\end{align}
where $\boldsymbol{\xi}=\{\xi_i\}$ and $\boldsymbol{\eta}=\{\eta_j\}$ denote the two sequences of module arguments. The simplest configuration corresponds to adjacent algebra slots $p_1$ and $p_2$, i.e., $k=0$, which we refer to as the \emph{seed}.\footnote{There are additional (braided) shuffle relations among the vertices implying that all maps can be expressed in terms of a single {seed} \cite{Sharapov:2026dyk}.} The symbol $S_N$ depends on $N+2$ variables and encodes all maps of arity $N+1$, where $N=k+r$. Its two algebra variables $p_1,p_2$ specify marked edges of a closed polygon
$\mathcal P$, while the $N\geq1$ module variables are \emph{dual} to the remaining
edges. Accordingly, it is helpful to picture the arguments $p_1,\boldsymbol\xi,p_2,\boldsymbol\eta$ as ordered points along a closed curve. Let us now explain how to construct the master action, whose main building blocks are indicator functions of maximally concave polygons that we call \emph{swallowtails}.

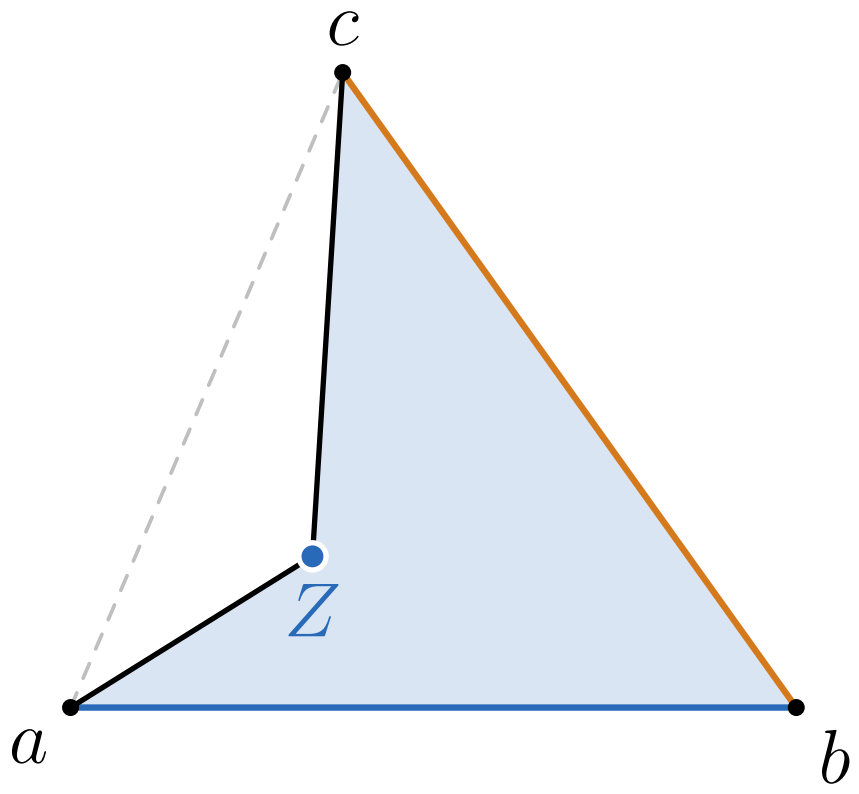
\begin{figure}[htbp]
\begin{minipage}[c]{0.48\linewidth}
\centering
\begin{tikzpicture}[scale=0.8,line cap=round,line join=round,font=\large]
  \definecolor{supportblue}{HTML}{2869B8}
  \definecolor{supportorange}{HTML}{D47A1D}

  \coordinate (a) at (0,0);
  \coordinate (b) at (6,0);
  \coordinate (c) at (2.25,5.25);
  \coordinate (X) at (2,1.25);

  \fill[supportblue,opacity=.17] (a)--(X)--(c)--(b)--cycle;

  \draw[gray!50,dashed,line width=.7pt] (a)--(c);
  \draw[supportorange,line width=1.2pt] (b)--(c);
  \draw[supportblue,line width=1.2pt] (a)--(b);

  \draw[black,line width=1pt] (a)--(X)--(c);

  \foreach \p in {a,b,c}
    \fill[black] (\p) circle (2pt);
  \node[below left,inner sep=4pt] at (a) {$a$};
  \node[below right,inner sep=4pt] at (b) {$b$};
  \node[above,inner sep=5pt] at (c) {$c$};

  \filldraw[fill=supportblue,draw=white,line width=1pt]
    (X) circle (3.2pt);
  \node[below,text=supportblue,inner sep=5pt] at (X) {$Z$};
\end{tikzpicture}
\end{minipage}
\begin{minipage}[c]{0.48\linewidth}
\caption{The triangle containment function $\Delta_{-Z}(a,b,c)$ also serves as the indicator of the simplest swallowtail, $D_1(a,b,c;Z)=\Delta_{-Z}(a,b,c)$.}
\label{fig:swallowtail3}
\end{minipage}
\end{figure}

\paragraph{The simplest swallowtail, or the triangle indicator.} The simplest swallowtail indicator simply tests whether a given vector $Z$ lies inside a triangle---a condition equivalent to having a quadrilateral with three convex vertices $a,b,c$ and one reflex vertex $Z$ (see Figure~\ref{fig:swallowtail3}). For real spinors, the signed indicator of the ordered triangle $(a,b,c)$ is\footnote{Interestingly, the same triangle indicator $\Delta=\Delta_0$ was introduced in \cite{Vasiliev:1989xz}; see also \cite{Vasiliev:1989yr,Vasiliev:1990vu}. However, it was used there to construct ``factorized'' vertices that, while formally consistent, are too nonlocal (suffer from the clone problem) to define a viable higher-spin gravity.}
\begin{equation}
 \Delta_R(a,b,c)=
 \operatorname{sgn}\!\bigl[(b-a)_A(c-a)^A\bigr]\,
 \mathbf{1}_{\{-R\in\operatorname{int}\operatorname{conv}(a,b,c)\}}\,,
 \qquad \Delta=\Delta_0\,.
 \label{eq:hmD-triangle}
\end{equation}
Thus, $\Delta$ tests the origin, whereas $\Delta_R(a,b,c)=\Delta(a+R,b+R,c+R)$
tests the point $-R$. We set the indicator to zero on the boundary and
for degenerate triangles. The swallowtail with a single reflex vertex $Z$
has the signed indicator $D_1(a,b,c;Z)=\Delta_{-Z}(a,b,c)$. In barycentric coordinates, one has, as a distribution in $R$,
\begin{equation}
 \Delta_R(a,b,c)=(b-a)_A(c-a)^A
 \int_{\substack{u,v\geq0\\u+v\leq1}} du\,dv\,
 \delta^{(2)}\!\bigl(R+a+u(b-a)+v(c-a)\bigr)\,.
 \label{eq:hmD-triangle-barycentric}
\end{equation}
Integrating out the Jacobian leaves only the sign of the prefactor. In the convention
$p\cdot q=p^Aq_A=-p_Aq^A$, the normalization is
$\int d^2R\,\Delta_R(a,b,c)=-\tfrac12(b-a)\cdot(c-a)$.

The function $\Delta_R$ possesses a number of remarkable properties, all of which follow from those of $\Delta$ \cite{Vasiliev:1989xz}. It is alternating in $a,b,c$ and satisfies
\begin{equation}
 \Delta_R(a+t,b+t,c+t)=\Delta_{R+t}(a,b,c)\,,\qquad
 \Delta_R(-a,-b,-c)=\Delta_{-R}(a,b,c)\,.
 \label{eq:hmD-triangle-symmetries}
\end{equation}
Moreover, it is an Alexander--Spanier two-cocycle,
\begin{equation}
 (d_{\mathrm{AS}}\Delta_R)(a,b,c,d):=
 \Delta_R(b,c,d)-\Delta_R(a,c,d)+\Delta_R(a,b,d)-\Delta_R(a,b,c)=0\,.
 \label{eq:hmD-triangle-cocycle}
\end{equation}
Each of the six edges appears twice with opposite orientations.
Hence, the signed sum vanishes whenever $-R$ lies off the edges,
and the identity holds as a distribution in $R$.

In general, for a function $f$ of $n$ points in a given space, the Alexander--Spanier (AS) differential is defined as
\begin{align}
    (d_{\mathrm{AS}} f)(x_0,\dots,x_n)&= \sum_{i=0}^n (-1)^i f(x_0,\dots,\widehat{x_i},\dots, x_n)\,, && (d_{\mathrm{AS}})^2=0\,,
\end{align}
i.e., it omits each argument in turn with an alternating sign. One of the key advantages of passing to the AS frame is that the AS differential is much simpler than the Hochschild differential. Furthermore, it admits a remarkably simple contracting homotopy $H_{x_*}(f)=f(x_*,x_0,\dots,x_{n-1})$ that ``freezes'' one of the points.

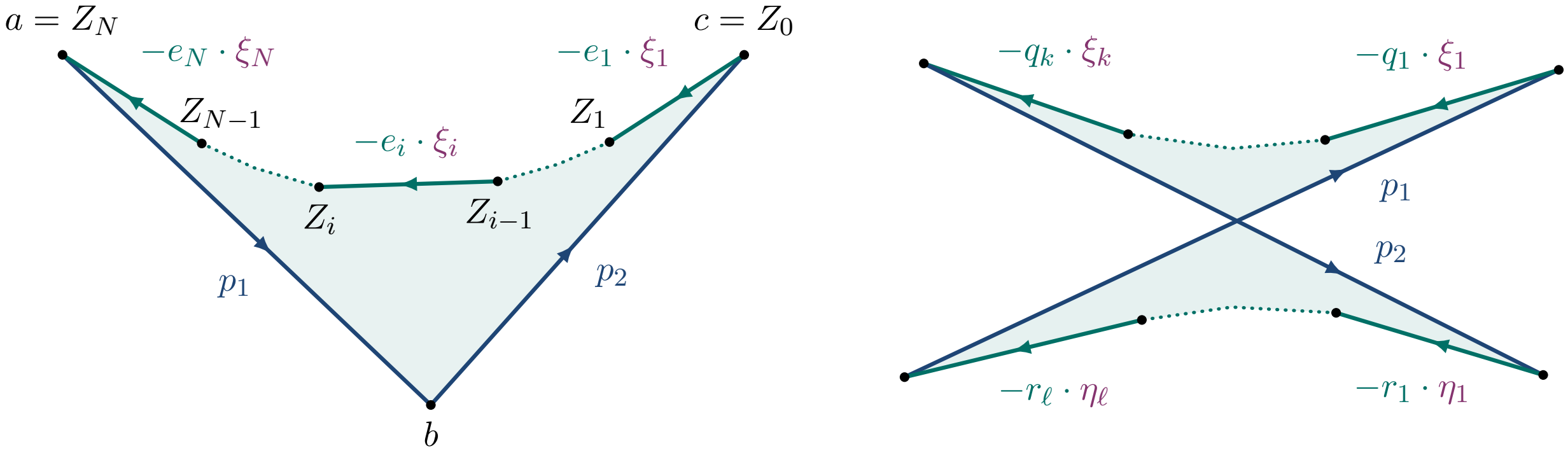
\begin{figure}[!htbp]
\centering
\resizebox{.99\linewidth}{!}{%
\begin{tikzpicture}[x=1cm,y=.78cm,font=\small,line cap=round,line join=round,
  forward/.style={postaction={decorate},decoration={markings,
      mark=at position #1 with {\arrow{Latex[length=2.1mm,width=1.6mm]}}}},
  alg/.style={draw=hmNavy,line width=1.25pt},
  modedge/.style={draw=hmTeal,line width=1.25pt},
  rest/.style={draw=hmTeal,line width=1.05pt,dash pattern=on .2pt off 2.4pt}]
 \definecolor{hmNavy}{RGB}{30,69,117}
 \definecolor{hmTeal}{RGB}{0,112,102}
 \definecolor{hmDual}{RGB}{133,52,111}
 \begin{scope}
  \coordinate (A) at (-3.72,3.35);
  \coordinate (B) at (.30,-1.55);
  \coordinate (C) at (3.72,3.35);
  \coordinate (F) at (2.25,2.13);
  \coordinate (G) at (1.03,1.58);
  \coordinate (H) at (-.92,1.50);
  \coordinate (J) at (-2.20,2.11);
  \fill[hmTeal!9] (A)--(B)--(C)--(F)--(1.69,1.82)--(G)--(H)
     --(-1.63,1.77)--(J)--cycle;
  \draw[alg,forward=.57] (A)--(B) node[pos=.57,below left=2pt,hmNavy] {$p_1$};
  \draw[alg,forward=.46] (B)--(C) node[pos=.46,below right=2pt,hmNavy] {$p_2$};
  \draw[modedge,forward=.53] (C)--(F);
  \draw[rest] (F)--(1.69,1.82)--(G);
  \draw[modedge,forward=.56] (G)--(H);
  \draw[rest] (H)--(-1.63,1.77)--(J);
  \draw[modedge,forward=.56] (J)--(A);
  \foreach \pt in {A,B,C,F,G,H,J} \fill (\pt) circle(1.5pt);
  \node[above=2pt] at (A) {$a=Z_N$};
  \node[below=1pt] at (B) {$b$};
  \node[above=2pt] at (C) {$c=Z_0$};
  \node at (2.02,2.53) {$Z_1$};
  \node at (1.05,1.11) {$Z_{i-1}$};
  \node at (-.91,1.05) {$Z_i$};
  \node at (-1.99,2.52) {$Z_{N-1}$};
  \node[hmTeal] at (2.29,3.39) {$-e_1\cdot{\color{hmDual}\xi_1}$};
  \node[hmTeal] at (.03,2.13) {$-e_i\cdot{\color{hmDual}\xi_i}$};
  \node[hmTeal] at (-2.13,3.39) {$-e_N\cdot{\color{hmDual}\xi_N}$};
 \end{scope}
 \begin{scope}[shift={(9.04,.98)}]
  \coordinate (A) at (-3.57,-2.14);
  \coordinate (B) at (3.57,2.16);
  \coordinate (C) at (-3.36,2.25);
  \coordinate (D) at (3.40,-2.11);
  \coordinate (X) at (1.02,1.18);
  \coordinate (T) at (-1.13,1.26);
  \coordinate (Y) at (1.14,-1.24);
  \coordinate (U) at (-.98,-1.34);
  \path[fill=hmTeal!10,even odd rule] (A)--(B)--(X)--(0,1.06)--(T)--(C)
    --(D)--(Y)--(0,-1.16)--(U)--cycle;
  \draw[alg,forward=.68] (A)--(B) node[pos=.70,below right=1pt,hmNavy] {$p_1$};
  \draw[modedge,forward=.56] (B)--(X);
  \draw[rest] (X)--(0,1.06)--(T);
  \draw[modedge,forward=.56] (T)--(C);
  \draw[alg,forward=.68] (C)--(D) node[pos=.70,above right=1pt,hmNavy] {$p_2$};
  \draw[modedge,forward=.55] (D)--(Y);
  \draw[rest] (Y)--(0,-1.16)--(U);
  \draw[modedge,forward=.55] (U)--(A);
  \foreach \pt in {A,B,C,D,X,T,Y,U} \fill (\pt) circle(1.5pt);
  \node[hmTeal] at (1.96,2.37) {$-q_1\cdot{\color{hmDual}\xi_1}$};
  \node[hmTeal] at (-1.93,2.42) {$-q_k\cdot{\color{hmDual}\xi_k}$};
  \node[hmTeal] at (1.97,-2.32) {$-r_1\cdot{\color{hmDual}\eta_1}$};
  \node[hmTeal] at (-1.94,-2.36) {$-r_\ell\cdot{\color{hmDual}\eta_\ell}$};
 \end{scope}
\end{tikzpicture}%
}
\caption{Swallowtail (left) and butterfly (right). Black dots mark vertices.
Each module edge carries its term in the exponent, with the dual symbol
in purple. Dotted lines indicate omitted edges.}
\label{fig:hmD-domains}
\end{figure}

\paragraph{The swallowtail and the seed.} The swallowtail has three convex corners $a,b,c$
and $m$ reflex vertices $Z_i$ along the return chain from $c$ to $a$. Via triangulation, its signed indicator can be expressed in terms of $\Delta_R(a,b,c)$ as
\begin{equation}
 D_m(a,b,c;\boldsymbol Z)
 =\prod_{i=1}^{m}\Delta_{-Z_i}(Z_{i+1},b,Z_{i-1})\,,
 \qquad Z_0=c\,,\quad Z_{m+1}=a\,,\quad D_0=1\,.
 \label{eq:hmD-swallowtail}
\end{equation}
For adjacent algebra slots, we set $m=N-1$ and $(a,b,c)=(0,p_1,p_1+p_2)$.
The swallowtail is parametrized by the \emph{vertices} $Z_i$, whereas $\xi_i$
is dual to the \emph{edge} $e_i=Z_i-Z_{i-1}$. The seed symbol is given by
\begin{equation}
 S(p_1,p_2;\boldsymbol\xi)
 =(-1)^{N-1}\int\prod_{i=1}^{N-1}d^2Z_i\,
 D_{N-1}(0,p_1,p_1+p_2;\boldsymbol Z)\,
 e^{\lambda\mathcal A(\mathcal P)-\sum_{i=1}^N e_i\cdot\xi_i}\,,
 \label{eq:hmD-seed}
\end{equation}
where, in vertex coordinates,
\[
 \mathcal A(\mathcal P)=p_1\cdot p_2+\sum_{i=1}^N Z_{i-1}\cdot Z_i\,,
 \qquad
 -\sum_{i=1}^N e_i\cdot\xi_i
 =(p_1+p_2)\cdot\xi_1+\sum_{i=1}^{N-1}Z_i\cdot(\xi_{i+1}-\xi_i)\,.
\]
Here, $\mathcal A(\mathcal P)$ is twice the oriented area of the swallowtail (see Figure~\ref{fig:hmD-domains}). Choosing $p_1$ and $p_2$ as basis vectors for the swallowtail, the symbol of $m_{n+2}(a,b,\alpha_1,\dots,\alpha_n)$ reads
\begin{align}\label{besttree}
\begin{aligned}
      & (p_{12})^n \int_D \exp\Bigl[ \Bigl(1-\sum_i u_i\Bigr) p_{01} +\Bigl(1-\sum_i v_i\Bigr) p_{02} +\sum_i u_i p_{1,i+2}+\sum_i v_i p_{2,i+2} \\
     &\qquad \qquad \qquad \qquad +\hhbar\, \Bigl(1+\sum_i (u_i-v_i) +\sum_{i,j} u_iv_j \sign(j-i) \Bigr) p_{12} \Bigr]\,,
\end{aligned}
\end{align}
where the swallowtail domain $D$ is defined by $u_N=1-\sum_i u_i$, $v_N=1-\sum_i v_i$, $N=n+1$, and
\begin{align} \label{Dom3}
   0\leq  \frac{u_1}{v_1} \leq \frac{u_2}{v_2}\leq \dots \leq \frac{u_N}{v_N} \leq \infty\,, \qquad  u_i\geq 0\,, \quad \text{and}\quad v_i\geq 0\,,\qquad i=1,\dots,N\,.
\end{align}
The $D$-function, which serves as the indicator function of swallowtails, obeys a geometric analogue of the Maurer--Cartan equation,
\begin{align}
    d_{\mathrm{AS}} D_n&= -\sum_{i+j=n} D_i \diamond D_j && \Longleftrightarrow && \delta_H m_n=-\sum_{i+j=n} m_i \circ m_j\,,
\end{align}
where $\diamond$ denotes a suitable gluing operation; see \cite{Sharapov:2026dyk}.

\paragraph{The general butterfly.}
Let $k,\ell\geq0$ with $k+\ell=N$. The two blocks of module edges
define the cyclic boundary ordering $\mathcal P=(p_1,q_1,\dots,q_k,p_2,r_1,\dots,r_\ell)$.
Each shuffle $\pi=(t_1,\dots,t_N)$ of $(q_k,\dots,q_1)$ with
$(r_1,\dots,r_\ell)$ determines a swallowtail via partial sums,
\begin{equation}
 Z_i^\pi=p_1+p_2+\sum_{j=1}^i t_j\,,\qquad
 D(\mathcal P)=(-1)^k\sum_{\pi}D_{N-1}(0,p_1,p_1+p_2;Z_1^\pi,\dots,Z_{N-1}^\pi)\,.
 \label{eq:hmD-butterfly}
\end{equation}
Reversing the first list leaves the edge vectors unchanged. With $\xi_i,\eta_j$
dual to $q_i,r_j$, respectively, we obtain
\begin{equation}
 \begin{aligned}
 S(p_1,\boldsymbol\xi,p_2,\boldsymbol\eta)
 &=(-1)^{N-1}\int d\mu\,D(\mathcal P)\,
 e^{\lambda\mathcal A(\mathcal P)-\sum_i q_i\cdot\xi_i-\sum_j r_j\cdot\eta_j}\,,\\
 d\mu&=\delta^{(2)}\!\left(p_1+p_2+\sum_i q_i+\sum_j r_j\right)
 \prod_{i=1}^k d^2q_i\prod_{j=1}^{\ell}d^2r_j\,.
 \end{aligned}
 \label{eq:hmD-master}
\end{equation}
Only the indicator $D(\mathcal P)$ depends on the shuffle. The oriented area follows the original boundary ordering,
so the two wings in Figure~\ref{fig:hmD-domains} contribute with opposite signs.
For $k=0$, we recover \eqref{eq:hmD-seed}. 

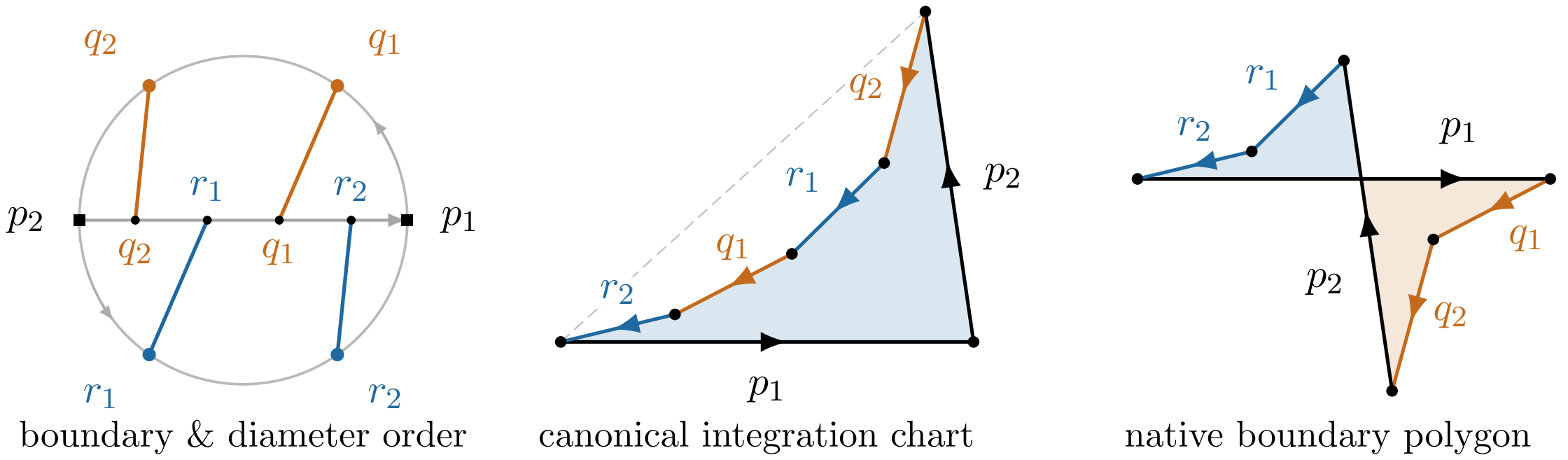
\begin{figure}[htbp]
\centering
\begin{tikzpicture}[font=\small,line cap=round,line join=round,
  directed/.style={line width=.95pt,postaction={decorate},
    decoration={markings,mark=at position .55 with {\arrow{Latex}}}},
  directed late/.style={line width=.95pt,postaction={decorate},
    decoration={markings,mark=at position .80 with {\arrow{Latex}}}},
  lab/.style={fill=white,fill opacity=.9,text opacity=1,inner sep=1pt}]
 \definecolor{Qorange}{RGB}{196,106,28}
 \definecolor{Rblue}{RGB}{31,105,160}
 \draw[gray!55,line width=.7pt] (0,0) circle (1.55);
 \draw[gray!65,-{Latex[length=1.5mm]}]
   (18:1.55) arc[start angle=18,end angle=38,radius=1.55];
 \draw[gray!65,-{Latex[length=1.5mm]}]
   (198:1.55) arc[start angle=198,end angle=218,radius=1.55];
 \draw[gray!70,-{Latex[length=1.8mm]},line width=.8pt] (-1.55,0)--(1.55,0);
 \coordinate (qa) at (55:1.55);
 \coordinate (qb) at (125:1.55);
 \coordinate (ra) at (235:1.55);
 \coordinate (rb) at (305:1.55);
 \draw[Qorange,line width=1pt] (qb)--(-1.02,0);
 \draw[Rblue,line width=1pt] (ra)--(-.34,0);
 \draw[Qorange,line width=1pt] (qa)--(.34,0);
 \draw[Rblue,line width=1pt] (rb)--(1.02,0);
 \foreach \x in {-1.02,-.34,.34,1.02}{\fill (\x,0) circle(1.2pt);}
 \node[below=4pt,lab,text=Qorange] at (-1.02,0) {$q_2$};
 \node[above=4pt,lab,text=Rblue] at (-.34,0) {$r_1$};
 \node[below=4pt,lab,text=Qorange] at (.34,0) {$q_1$};
 \node[above=4pt,lab,text=Rblue] at (1.02,0) {$r_2$};
 \fill (1.55,0) ++(-.055,-.055) rectangle ++(.11,.11);
 \fill (-1.55,0) ++(-.055,-.055) rectangle ++(.11,.11);
 \node[right=5pt] at (1.55,0) {$p_1$};
 \node[left=5pt] at (-1.55,0) {$p_2$};
 \fill[Qorange] (qa) circle(1.8pt) node[above right=4pt] {$q_1$};
 \fill[Qorange] (qb) circle(1.8pt) node[above left=4pt] {$q_2$};
 \fill[Rblue] (ra) circle(1.8pt) node[below left=4pt] {$r_1$};
 \fill[Rblue] (rb) circle(1.8pt) node[below right=4pt] {$r_2$};
 \node[font=\footnotesize] at (0,-2.05) {boundary \& diameter order};
 \begin{scope}[shift={(3.0,-1.15)},scale=1.3]
  \coordinate (a) at (0,0); \coordinate (b) at (3,0);
  \coordinate (c) at (2.65,2.4); \coordinate (z1) at (2.35,1.3);
  \coordinate (z2) at (1.68,.64); \coordinate (z3) at (.83,.20);
  \path[fill=Rblue!16] (a)--(b)--(c)--(z1)--(z2)--(z3)--cycle;
  \draw[gray!50,densely dashed] (a)--(c);
  \draw[directed] (a)--(b) node[midway,below=5pt] {$p_1$};
  \draw[directed] (b)--(c) node[midway,right=5pt] {$p_2$};
  \draw[directed,Qorange] (c)--(z1) node[midway,left=4pt,lab] {$q_2$};
  \draw[directed,Rblue] (z1)--(z2) node[midway,above left=3pt,lab] {$r_1$};
  \draw[directed,Qorange] (z2)--(z3) node[midway,above=5pt,lab] {$q_1$};
  \draw[directed,Rblue] (z3)--(a) node[midway,above=5pt,lab] {$r_2$};
  \foreach \p in {a,b,c,z1,z2,z3}{\fill (\p) circle(1.2pt);}
 \end{scope}
 \node[font=\footnotesize] at (4.85,-2.05) {canonical integration chart};
 \begin{scope}[shift={(8.45,.39)},scale=1.3]
  \coordinate (a) at (0,0); \coordinate (b) at (3,0);
  \coordinate (q) at (2.15,-.44); \coordinate (c) at (1.85,-1.54);
  \coordinate (d) at (1.5,.86); \coordinate (r) at (.83,.20);
  \coordinate (cross) at (1.625417,0);
  \path[fill=Qorange!16] (cross)--(b)--(q)--(c)--cycle;
  \path[fill=Rblue!16] (cross)--(d)--(r)--(a)--cycle;
  \draw[directed late] (a)--(b) node[pos=.78,above=5pt] {$p_1$};
  \draw[directed,Qorange] (b)--(q) node[midway,below right=3pt,lab] {$q_1$};
  \draw[directed,Qorange] (q)--(c) node[midway,right=4pt,lab] {$q_2$};
  \draw[directed] (c)--(d);
  \node[left=5pt] at (1.75,-.75) {$p_2$};
  \draw[directed,Rblue] (d)--(r) node[midway,above left=3pt,lab] {$r_1$};
  \draw[directed,Rblue] (r)--(a) node[midway,above=5pt,lab] {$r_2$};
  \foreach \p in {a,b,q,c,d,r}{\fill (\p) circle(1.2pt);}
 \end{scope}
 \node[font=\footnotesize] at (10.25,-2.05) {native boundary polygon};
\end{tikzpicture}
\caption{Three different diagrams with boundary word
 $(p_1,q_1,q_2,p_2,r_1,r_2)$ and diameter/bulk order
 $\pi=(q_2,r_1,q_1,r_2)$. Squares on the disk
 denote algebra slots and circles denote module slots.}
\label{fig:disk-and-domain-orders}
\end{figure}

To clarify the origin of the shuffles, let us examine Figure~\ref{fig:disk-and-domain-orders}, which illustrates the relation between the disk diagrams of \cite{Sharapov:2023erv}, swallowtails, and butterflies. In a disk diagram, the arguments of the master action are placed along the boundary (making cyclicity manifest), which fixes the boundary ordering. The diameter connects the two algebra arguments, while the module arguments are attached along this diameter, inducing a bulk (or diameter) ordering. The fundamental domain is always a swallowtail, whose concave chain of edges is partitioned according to the two hemispheres of the disk to which the module arguments belong. The butterfly is obtained by traversing the edges of the swallowtail in the boundary ordering, which induces a correlation between the directions of $r_i$ and $q_i$. The master action is constructed by summing over all disk diagrams sharing the same boundary ordering. With the boundary ordering fixed, this amounts to summing over all admissible permutations of the endpoints attached to the diameter. Planarity of the disk diagrams restricts the admissible permutations precisely to shuffles of $(q_k,\dots,q_1)$ with $(r_1,\dots,r_\ell)$. Summing over all such shuffles eliminates the directional correlation between $r_i$ and $q_i$, leaving two independent concave chains. The key significance of the butterfly is that twice its oriented area enters the exponent of the master action alongside $\lambda$.

\subsubsection{Locality}
\label{sec:chirallocality}
We begin with a few definitions. Consider a generic vertex represented in terms of the master action with symbol $S(p_1,\dots,p_{N+2})$, and suppose that $p_i$ and $p_j$ correspond to two module elements $f_i(y_i)$ and $f_j(y_j)$. The presence of $p_{ij}$ in $S$ then contracts a pair of spinor indices between these two module inputs. While a finite number of contractions is harmless, infinitely many would signal nonlocality. We therefore call a vertex \emph{local}  if its symbol $S$ is polynomial in $p_{ij}$ for every pair of module inputs, i.e., if only finitely many powers of $p_{ij}$ appear in its Taylor expansion. Furthermore, we call a vertex \emph{strictly local} if $p_{ij}$ is entirely absent from $S$. In this terminology, chiral vertices are strictly local. Of course, one should bear in mind that Fierz identities can be used to slightly rewrite the explicit form of a given vertex.

\paragraph{Locality of chiral vertices.} Locality follows directly from the affine covariance of the swallowtail
$D$-function. For simplicity, let us first consider the seed. Let $\xi_1,\dots,\xi_m$ label the module inputs and $\xi_N$,
with $N=m+1$, label the slot paired with the output. With $P=p_1+p_2$, $Z_0=P$, and $Z_N=0$, the
seed symbol reads
\begin{equation}\label{eq:B-seed-locality-integral}
 S(p_1,p_2;\boldsymbol\xi)
 =(-1)^m\!\int\prod_{i=1}^m d^2Z_i\,
 D_m(0,p_1,P;\boldsymbol Z)\,
 e^{\lambda\mathcal A(\mathcal P)+\sum_{i=1}^N(Z_{i-1}-Z_i)\cdot\xi_i}\,.
\end{equation}
For $p_{12}=p_1\cdot p_2\ne 0$, we expand the vertices in the basis
$p_1,p_2$ and denote their coordinates by $z_i$,
\begin{equation}\label{eq:B-seed-locality-coordinates}
 Z_i=\sum_{j=i+1}^N(u_jp_1+v_jp_2)\,,\qquad
 z_i=\sum_{j=i+1}^N(u_j,v_j)\,,\qquad
 \sum_{j=1}^N u_j=\sum_{j=1}^N v_j=1\,.
\end{equation}
Thus, $\xi_i$ is dual to the edge $Z_i-Z_{i-1}=-u_ip_1-v_ip_2$.
The linear map $z_i\mapsto Z_i$ has determinant $-p_{12}$, so each triangle
indicator in $D_m$ acquires a factor of $-\operatorname{sgn}(p_{12})$.
Passing from vertices to successive differences has unit absolute
Jacobian. Hence,
\[
 (-1)^m D_m(0,p_1,P;\boldsymbol Z)\prod_{i=1}^m d^2Z_i
 =p_{12}^m\,d\mu_m\,,\qquad
 d\mu_m=D_m\bigl(0,(1,0),(1,1);\boldsymbol z\bigr)
          \prod_{i=1}^m du_i\,dv_i\,.
\]
The normalized indicator $D_m$ equals unity on the fixed bounded domain
$u_i,v_i>0$, $u_i v_j-v_i u_j<0$ for $i<j$, and vanishes elsewhere.
Using $\mathcal A(\mathcal P)=p_{12}+\sum_{i<j}(Z_i-Z_{i-1})\cdot(Z_j-Z_{j-1})$
yields
\begin{equation}\label{eq:B-seed-locality-normalized}
 S(p_1,p_2;\boldsymbol\xi)
 =p_{12}^m\!\int d\mu_m\,
 \exp\!\left[\sum_{i=1}^N(u_i p_1+v_i p_2)\cdot\xi_i
 +\lambda p_{12}\Bigl(1+\sum_{i<j}(u_i v_j-v_i u_j)\Bigr)\right]\,.
\end{equation}
Since $d\mu_m$ has compact support, the series expansion is regular even at
$p_{12}=0$. No contractions $\xi_i\cdot\xi_j$ occur, so at fixed
degrees in $p_1$ and $p_2$ the symbol is polynomial in the $\xi_i$.
The same holds for each shuffle in the butterfly $D$-function: the shuffle
merely permutes the module labels, while the area in the original boundary
ordering remains $p_{12}$ times a polynomial in $u_i$ and $v_i$.

By contrast, a shift such as $p_1\mapsto p_1+\xi_1$ can spoil locality. For $N\geq3$,
it introduces $u_2\,\xi_1\cdot\xi_2$ into the exponent. Already at
bidegree $(0,m)$ in $(p_1,p_2)$, the shifted symbol contains
\[
 (\xi_1\cdot p_2)^m\,\frac{(\xi_1\cdot\xi_2)^s}{s!}
 \int u_2^s\,d\mu_m\,,\qquad s\geq0\,.
\]
All these moments are strictly positive, so arbitrarily high powers of
$\xi_1\cdot\xi_2$ survive integration.

\paragraph{Why the star-product can be problematic.} The opposite of a local vertex is the star-product itself. Indeed, let us consider the string $f_1\star \dots\star f_n$. Its symbol reads
\begin{align}
    \exp\left[ \sum_{0\leq i<j} p_{ij} \right] = \exp\left[ p_0\sum_{1\leq i} p_i +\sum_{1\leq i<j} p_{ij}\right]\,.
\end{align}
This symbol contains all $p_{ij}$; in particular, it generates $\exp[p_{ij}]$ contractions for every pair of module inputs. The difficulty posed by the star-product is twofold: (a) it determines the bilinear maps and hence enters the Stasheff relations, and (b) the most natural solutions to the Stasheff relations are those whose symbols are close to the star-product itself. Consequently, finding local solutions to the Stasheff relations is highly nontrivial.

\subsection{Uplift}
\label{sec:uplift}
\paragraph{Klein operator to unite them all.} There is a very useful trick to hide the twist automorphism \cite{Vasiliev:1986qx}: one extends the Weyl algebra $\hs=A^{\lambda=1}_1$ to the crossed product $\hsdouble=A_1^{\lambda}\ltimes \mathbb{Z}_2$, which incorporates the automorphism $\pi$ directly into the algebra. Specifically, one introduces the Klein operator $k$ satisfying $k^2=1$ and $k y^A=-y^A k$. Elements of the $\mathbb{Z}_2$-extended algebra $\hsdouble$ then take the form $f(y,k)=f_0(y) +f_1(y)k$, allowing us to work with $\hsdouble$ without keeping track of $\pi$ explicitly. The twisted action is recovered for module elements of the form $\alpha(y,k)=\alpha'(y)k$:
\begin{align}
    -m_2(\alpha,a)=\alpha'(y)k \star a(y)=[\alpha'(y) \star \pi(a)(y)]k=[\alpha'(y) \star a(-y)] k\,.
\end{align}

\paragraph{Extended $A_\infty$.} It is convenient to work with the crossed-product algebra $\hsdouble$ that absorbs the twist via the Klein operator $k$. So far, we have defined chiral vertices acting on functions $f(y)$, with the module action given by the twisted one at $\lambda=1$. It turns out that one can lift the $A_\infty$-algebra $\Ainf$ based on $\hs$ to an $A_\infty$-algebra $\Ainfdouble$ based on the crossed product $\hsdouble$. 

Let $i:\hs \rightarrow \hsdouble$ be the map defined by $i(a)=a$ and $i(\alpha)=\alpha k$. To avoid cumbersome notation, we simply write $ix$ instead of $i(x)$. The map $i$ naturally extends to $i:\hsdouble \rightarrow \hsdouble$ by the same formulas. Denote the structure maps of $\Ainfdouble$ by $\widehat m_n$. It is easy to verify that $\widehat m_2(x,y)= i m_2(ix,iy)$ undoes the twist. Indeed, $\widehat m_2(a,b)=a\star b$, $\widehat m_2(a,\alpha)=i( a\star \alpha k)=a\star \alpha$, and, crucially, $\widehat m_2(\alpha,a )=i(-\alpha k\star \pi(a))= -i ([\alpha\star a] k)=-\alpha\star a$. We therefore define
\begin{align}
    \widehat m_n (x_1,\dots,x_n)= i m_n(ix_1,\dots,ix_n)\,.
\end{align}
One minor technical point is in order: the right-hand side of the formula above requires extending $m_n$ from $\hs$ to $\hsdouble$, which at the level of symbols reads
\begin{align}
    m_n(f_1,\dots,f_n)&= m_n(y, \pl_1,\dots,\pl_n)\, f_1(y_1,k)\cdots f_n(y_n,k) \Big|_{y_i=0}\,,
\end{align}
meaning that the symbol of the poly-differential operator remains unchanged. In practice, once we construct the symbol (for instance, by composing two maps when checking a Stasheff relation), we may disregard any $k$-dependence in the arguments. 

It follows directly from $m\circ m =0$ that $\widehat m\circ \widehat m =0$. The only requirement is strict $\pi$-equivariance for every ordering,
\[
 \pi\bigl(m_n(x_1,\dots,x_n)\bigr)=m_n(\pi x_1,\dots,\pi x_n)\,.
\]
This property is an immediate consequence of the fact that the vertices depend solely on scalar products $p_{ij}$, including $p_0$ associated with the output argument. When composing two maps where the left map contains $k$ to the left of the right map, one must commute $k$ all the way to the right. In doing so, $k$ flips the sign of the output variable $y$ of the second map, while leaving the remaining $p_i$ and the auxiliary variables $y_i$ unaffected. Occasionally, however, it is useful to trade one sign flip for another. As an example, consider the symbol of the star-product,
\begin{align}
    a\star b =\exp[p_0\cdot (p_1+p_2)+\lambda p_{12}] \,a(y_1)b(y_2)\big|_{y_i=0}\,.
\end{align}
Suppose this expression is multiplied by $k$ on the left, $k(a\star b)$. We have two equivalent representations:
$k(a\star b)= \pi(a\star b) k = [\pi(a)\star \pi(b)] k$. The corresponding poly-differential operators read
\begin{align}
    \pi(a\star b) &=\exp[-p_0\cdot (p_1+p_2)+\lambda p_{12}] \,a(y_1)b(y_2)\big|_{y_i=0}\,,\\
     \pi(a)\star \pi(b) &=\exp[p_0\cdot (p_1+p_2)+\lambda p_{12}]\, a(-y_1)b(-y_2)\big|_{y_i=0}\,.   
\end{align}
It is convenient to bring all arguments of poly-differential operators to the canonical form $f_i(y_i)$. Using the identity $S(p_i) f_i(-y_i)\big|_{y_i=0}\equiv S(-p_i)f_i(y_i)\big|_{y_i=0}$, the two expressions above become manifestly identical. In summary, for any $\pi$-equivariant poly-differential operator, one can use either of the two forms
\begin{align}
   k\, m(f_1,\dots,f_n)&= m(-p_0,p_1,\dots,p_n) \prod_{i=1}^{n} f_i(y_i) \Big|_{y_i=0} \, k\,, \\
   k\, m(f_1,\dots,f_n)&= m(p_0,-p_1,\dots,-p_n) \prod_{i=1}^{n} f_i(y_i) \Big|_{y_i=0} \, k\,.
\end{align}
The same sign-flip rules apply to $\pi(m(f_1,\dots,f_n))$. This yields a simple mnemonic rule: commute all factors of $k$ to the right while inserting or removing the required twists $\pi$, and obtain the symbol acting on canonical arguments via
\begin{align}
\pi\bigl(m(f_1,\dots,f_n)\bigr)& \rightarrow m(-p_0,p_1,\dots,p_n)\,,\\
m\bigl(f_1,\dots,\pi(f_i),\dots,f_n\bigr) & \rightarrow m(p_0,p_1,\dots,-p_i,\dots,p_n)\,.
\end{align}

Applying the uplift map to inputs without explicit Klein factors yields, for instance, the six cubic components
\[
\begin{aligned}
 \widehat m_3(a,b,\alpha)&=m_3(a,b,\alpha)k\,, &
 \widehat m_3(a,\alpha,\beta)&=m_3(a,\alpha,\pi \beta)k\,,\\
 \widehat m_3(a,\alpha,b)&=m_3(a,\alpha,\pi b)k\,, &
 \widehat m_3(\alpha,a,\beta)&=m_3(\alpha,\pi a,\pi \beta)k\,,\\
 \widehat m_3(\alpha,a,b)&=m_3(\alpha,\pi a,\pi b)k\,, &
 \widehat m_3(\alpha,\beta,a)&=m_3(\alpha,\pi \beta,a)k\,.
\end{aligned}
\]
Conversely, given $\Ainfdouble$, one can always recover $\Ainf$ by restricting to $k$-independent algebra elements $a(y)$ and module elements linear in $k$, $\alpha(y)k$:
\begin{align}
    m_n(x_1,\dots,x_n)=i\widehat m_n (ix_1,\dots,ix_n)\,.
\end{align}
As a word of caution, this projection holds specifically for the maps $\widehat m_n$ constructed above; in principle, a general field redefinition could mix the two components $f_0$ and $f_1$ in $f_0(y)+f_1(y)k$.

In practice, we start from the chiral structure maps $m_n$ of $\Ainf$ and define the uplifted maps $\widehat m_n$ of $\Ainfdouble$ according to the rules above. When deriving the Stasheff relations, it is essential to keep the Klein operators $k$ in their prescribed positions and then commute them to the right, inserting or removing the twist $\pi$ whenever $k$ passes through an argument. Once this is done, one may ignore any residual $k$-dependence of generic arguments and treat them purely as functions of $y^A$. By construction, the resulting maps satisfy the Stasheff relations in $\hsdouble$.

\section{Double copy: a strange product of $A_\infty$-algebras}
\label{sec:doublecopy}
We have a well-defined minimal $A_\infty$-algebra that determines all chiral vertices. Now, we need to define a new type of tensor product. Two types of tensor products are already known in the context of $A_\infty$-algebras: (1) one can take the tensor product of two $A_\infty$-algebras such that the underlying graded vector space is the graded tensor product of the factor spaces; or (2) one can tensor an $A_\infty$-algebra $\Ainf$ with an associative algebra $B$. Neither construction suits our purposes. In case (1), the graded tensor product of spaces (in our setting, the algebra is concentrated in degrees $-1$ and $0$) generates additional degrees, which would correspond to differential forms beyond one-forms and zero-forms. In case (2), the structure maps take the form $m_n(\bullet,\dots,\bullet)\otimes b$, which does not allow us to combine two copies of the chiral $A_\infty$-algebra $\Ainf$. 

We therefore need a new notion of tensor product defined for minimal $A_\infty$-algebras concentrated in degrees $-1$ and $0$. 
Having a minimal $A_\infty$-algebra implies that $A_{-1}$ carries an associative algebra structure and $A_0$ is an $A_{-1}$-bimodule. We seek a ``tensor product'', denoted $\AAinf=\Ainf \boxtimes \Ainf$, such that $\AAinf_{-1}=A_{-1}\otimes A_{-1}$ and $\AAinf_{0}=A_{0}\otimes A_{0}$; that is, the degree-$(-1)$ algebra is the tensor product of the factor algebras and the degree-$0$ module is the tensor product of the factor modules (in principle, the two factors may differ, though they are isomorphic in our case). 

This new tensor product $\AAinf=\Ainf \boxtimes \Ainf$ is not uniquely determined by its factors alone and may not even exist in general. Whenever it does exist, it admits the decomposition
\begin{align}
    M_n&=\sum_{i+j=n-2} g^i \bar{g}^j M_n^{i,j}\,,
\end{align}
where the purely chiral components $M_n^{n-2,0}$ and $M_n^{0,n-2}$ reduce to the structure maps of the respective factors, while the mixed components $M_n^{i,j}$ with $ij\neq 0$ must be constructed separately.

\subsection{Bilinear maps}
\label{sec:ainfty-tensor-bilinear}
We consider two minimal two-term $A_\infty$-algebras
\[
 V=A_{-1}\oplus A_0\,,\qquad
 \bar V=\bar A_{-1}\oplus\bar A_0\,,
 \qquad m_1=\bar m_1=0\,,
 \qquad |m_n|=|\bar m_n|=1\,.
\]
Their homogeneous elements are denoted by
\[
 |a|=|b|=|c|=|\bar a|=|\bar b|=|\bar c|=-1\,,
 \qquad
 |\alpha|=|\beta|=|\gamma|=|\bar{\alpha}|=|\bar{\beta}|=|\bar{\gamma}|=0\,.
\]
For each factor, we adopt the same shifted sign convention:
\begin{align*}
 m_2(a,b)&=ab\,,& m_2(a,\alpha)&=a\alpha\,,&
 m_2(\alpha,a)&=-\alpha a\,,& m_2(\alpha,\beta)&=0\,,\\
 \bar m_2(\bar a,\bar b)&=\bar a\bar b\,,&
 \bar m_2(\bar a,\bar{\alpha})&=\bar a\bar{\alpha}\,,&
 \bar m_2(\bar{\alpha},\bar a)&=-\bar{\alpha}\bar a\,,&
 \bar m_2(\bar{\alpha},\bar{\beta})&=0\,.
\end{align*}
Here juxtaposition denotes the underlying ordinary associative product
or bimodule action. In particular, the minus sign in the right-action
component belongs to the shifted map, not to the ordinary action.
We work over a field of characteristic zero.
\paragraph{The underlying space and its grading.}
Define a new two-term graded vector space
\begin{equation}\label{eq:ainfty-tensor-space}
 W=W_{-1}\oplus W_0\,,\qquad
 W_{-1}=A_{-1}\otimes\bar A_{-1}\,,\qquad
 W_0=A_0\otimes\bar A_0\,.
\end{equation}
We denote its decomposable homogeneous elements by boldface letters:
\begin{align*}
 \mathbf{a}&=a\otimes\bar a\,,&
 \mathbf{b}&=b\otimes\bar b\,,&
 \mathbf{c}&=c\otimes\bar c\,,& 
 \boldsymbol{\alpha}&=\alpha\otimes\bar{\alpha}\,,&
 \boldsymbol{\beta}&=\beta\otimes\bar{\beta}\,,&
 \boldsymbol{\gamma}&=\gamma\otimes\bar{\gamma}\,.
\end{align*}
Their degrees are assigned as
$|\mathbf{a}|=|\mathbf{b}|=|\mathbf{c}|=-1$ and
$|\boldsymbol{\alpha}|=|\boldsymbol{\beta}|=|\boldsymbol{\gamma}|=0$. 
Thus, $W$ is the tensor product of the corresponding homogeneous components, with the displayed grading assigned afterwards. It is
\emph{not} the full graded tensor product $V\otimes\bar V$ equipped
with the additive grading: in particular, $a\otimes\bar a$ has degree
$-1$ in $W$, rather than $-2$, and the mixed spaces
$A_{-1}\otimes\bar A_0$ and $A_0\otimes\bar A_{-1}$ are omitted.
\paragraph{Definition of the bilinear maps.}
We denote the structure maps of the new algebra by $M_n$, with $M_1=0$ and
$|M_n|=1$. To define the bilinear map $M_2$, we take the tensor product of the ordinary associative products and the ordinary
left and right actions, and then apply the shifted sign convention
\emph{once}:
\begin{equation}\label{eq:ainfty-tensor-M2}
 \begin{aligned}
 M_2(\mathbf{a},\mathbf{b})
   &=ab\otimes\bar a\bar b\,, &\qquad
 M_2(\mathbf{a},\boldsymbol{\alpha})
   &=a\alpha\otimes\bar a\bar{\alpha}\,,\\
 M_2(\boldsymbol{\alpha},\mathbf{a})
   &=-\alpha a\otimes\bar{\alpha}\bar a\,,&\qquad
 M_2(\boldsymbol{\alpha},\boldsymbol{\beta})&=0\,.
 \end{aligned}
\end{equation}
These formulas extend by bilinearity to arbitrary elements of $W$.
All nonzero components have degree $+1$ with respect to the grading
in~\eqref{eq:ainfty-tensor-space}. Equivalently, defining the ordinary tensor-product multiplication and actions by
\[
 \mathbf{a}\mathbf{b}=ab\otimes\bar a\bar b\,,
 \qquad
 \mathbf{a}\boldsymbol{\alpha}=a\alpha\otimes\bar a\bar{\alpha}\,,
 \qquad
 \boldsymbol{\alpha}\mathbf{a}=\alpha a\otimes\bar{\alpha}\bar a\,,
\]
equation~\eqref{eq:ainfty-tensor-M2} takes precisely the original form:
\[
 M_2(\mathbf{a},\mathbf{b})=\mathbf{a}\mathbf{b}\,,
 \qquad
 M_2(\mathbf{a},\boldsymbol{\alpha})=\mathbf{a}\boldsymbol{\alpha}\,,
 \qquad
 M_2(\boldsymbol{\alpha},\mathbf{a})=-\boldsymbol{\alpha}\mathbf{a}\,,
 \qquad
 M_2(\boldsymbol{\alpha},\boldsymbol{\beta})=0\,.
\]
No additional graded interchange sign is inserted when forming these
ordinary tensor-product multiplications and actions. Since $|M_2|=1$, the condition $[M_2,M_2]=0$ is equivalent to
\begin{equation}\label{eq:ainfty-tensor-assoc}
 M_2(M_2(X,Y),Z)
 +(-1)^{|X|}M_2(X,M_2(Y,Z))=0\,.
\end{equation}
A straightforward verification shows that this identity is indeed satisfied.

\paragraph{Consequences for the cubic and quartic relations.} 
Define the differential for the new algebra by
\begin{equation}\label{eq:ainfty-tensor-differential}
 \delta_{\boxtimes}=[M_2,\cdot]\,.
\end{equation}
The graded Jacobi identity and~\eqref{eq:ainfty-tensor-assoc} imply
\[
 \delta_{\boxtimes}^{\,2}H
 =\frac12[[M_2,M_2],H]=0
\]
for every cochain $H$. The cubic and quartic maps, once specified,
must obey
\begin{equation}\label{eq:ainfty-tensor-higher-relations}
 \delta_{\boxtimes}M_3=0\,,
 \qquad
 \delta_{\boxtimes}M_4+\frac12[M_3,M_3]=0\,.
\end{equation}
Equivalently, the second relation reads
$\delta_{\boxtimes}M_4=-M_3\circ M_3$.
This bilinear construction relies solely on associativity and the bimodule
identities in the two factors; it does not yet determine $M_3$ or $M_4$
in terms of the higher maps of the factors.

\subsection{Tensor-product construction}
\label{sec:ainfty-tensor-cubic}
In order to proceed, we must impose an important restriction: we require the bimodules in $A_0$ and $\bar A_0$ to coincide with the algebras $A_{-1}$ and $\bar A_{-1}$ themselves, i.e., each bimodule is the regular bimodule over its algebra with respect to left and right multiplication. We will be able to slightly relax this assumption later. As already mentioned, the structure maps admit the decomposition
\begin{align}\label{Mdecomposition}
    M_n&=\sum_{i+j=n-2} g^i \bar{g}^j M_n^{i,j}\,.
\end{align}

\subsubsection{Chiral sectors}
Recall that the bilinear maps are given by
\begin{equation}\label{eq:ainfty-tc-M2}
 \begin{aligned}
 M_2(\mathbf{a},\mathbf{b})&=ab\otimes\bar a\bar b\,,&
 M_2(\mathbf{a},\boldsymbol{\alpha})&=a\alpha\otimes\bar a\bar{\alpha}\,,\\
 M_2(\boldsymbol{\alpha},\mathbf{a})&=-\alpha a\otimes\bar{\alpha}\bar a\,,&
 M_2(\boldsymbol{\alpha},\boldsymbol{\beta})&=0\,.
 \end{aligned}
\end{equation}
Here, $a\alpha$, $\alpha a$, etc., are simply products in the algebra, with the minus sign written out explicitly in $M_2(\boldsymbol{\alpha},\mathbf{a})$. 
Equivalently, for homogeneous $x_i\in V$ and
$\mathbf{x}_i=x_i\otimes\bar x_i$,
\[
 M_2(\mathbf{x}_1,\mathbf{x}_2)
 =m_2(x_1,x_2)\otimes\bar x_1\bar x_2 = x_1 x_2 \otimes \bar m_2(\bar x_1, \bar x_2)\,.
\]
The right-action minus sign appears in only one of the two factors ($m_2$ or $\bar m_2$). These bilinear maps define $M_2^{0,0}\equiv M_2$ in the notation of~\eqref{Mdecomposition}.

The purely chiral and anti-chiral maps are defined as\footnote{For this construction to work, we restrict to $\lambda=\bar\lambda=1$ from now on.}
\begin{align}
    M_{n}^{n-2,0}(\mathbf{x}_1,\dots,\mathbf{x}_n)&= m_n(x_1,\dots,x_n)\otimes (\bar x_1\star \dots\star\bar x_n)\,,\\[3mm]
    M_{n}^{0,n-2}(\mathbf{x}_1,\dots,\mathbf{x}_n)&= (x_1\star \dots \star x_n)\otimes
                  \bar m_n(\bar x_1, \dots ,\bar x_n)\,,
\end{align}
where we emphasize that the arguments in the spectator factor are multiplied via the product in $A_{-1}$ (or $\bar A_{-1}$), indicated explicitly by $\star$, though we will often omit the star symbol. For example, the chiral cubic map is
\begin{equation}\label{eq:ainfty-tc-M3-general}
 M_3^{1,0}(\mathbf{x}_1,\mathbf{x}_2,\mathbf{x}_3)
 =m_3(x_1,x_2,x_3)\otimes\bar x_1\bar x_2\bar x_3\,,
\end{equation}
and, taking into account the decomposition into algebra and module arguments, we find
\begin{equation}\label{eq:ainfty-tc-M3-components}
 \begin{aligned}
 M_3^{1,0}(\mathbf{a},\mathbf{b},\boldsymbol{\alpha})
   &=m_3(a,b,\alpha)\otimes\bar a\bar b\bar{\alpha}\,,&
 M_3^{1,0}(\mathbf{a},\boldsymbol{\alpha},\mathbf{b})
   &=m_3(a,\alpha,b)\otimes\bar a\bar{\alpha}\bar b\,,\\
 M_3^{1,0}(\boldsymbol{\alpha},\mathbf{a},\mathbf{b})
   &=m_3(\alpha,a,b)\otimes\bar{\alpha}\bar a\bar b\,,&
 M_3^{1,0}(\mathbf{a},\boldsymbol{\alpha},\boldsymbol{\beta})
   &=m_3(a,\alpha,\beta)\otimes\bar a\bar{\alpha}\bar{\beta}\,,\\
 M_3^{1,0}(\boldsymbol{\alpha},\mathbf{a},\boldsymbol{\beta})
   &=m_3(\alpha,a,\beta)\otimes\bar{\alpha}\bar a\bar{\beta}\,, &
 M_3^{1,0}(\boldsymbol{\alpha},\boldsymbol{\beta},\mathbf{a})
   &=m_3(\alpha,\beta,a)\otimes\bar{\alpha}\bar{\beta}\bar a\,.
 \end{aligned}
\end{equation}
As usual, degree counting yields
\[
 M_3(\mathbf{a},\mathbf{b},\mathbf{c})=0\,,
 \qquad M_3(\boldsymbol{\alpha},\boldsymbol{\beta},\boldsymbol{\gamma})=0\,.
\]

\paragraph{Consistency in the chiral sectors.} For a homogeneous $r$-linear cochain $h$ on $V$, we define its coefficient
extension by
\begin{equation}\label{eq:ainfty-tc-T}
 \mathcal{T}(h)(\mathbf{x}_1,\dots,\mathbf{x}_r)
 :=h(x_1,\dots,x_r)\otimes\bar x_1\cdots\bar x_r\,,
\end{equation}
where the barred elements $\bar{x}_i$ all belong to an associative algebra $B$. Its degree equals $|h|$. Associativity in $B$ implies, term by term in the insertion product,
\begin{equation}\label{eq:ainfty-tc-T-bracket}
 \mathcal{T}(h)\circ\mathcal{T}(k)=\mathcal{T}(h\circ k)\,,
 \qquad
 [\mathcal{T}(h),\mathcal{T}(k)]=\mathcal{T}([h,k])\,.
\end{equation}
Indeed, every insertion carries the original Koszul sign and the ordered
coefficient
\[
 \bar x_1\cdots\bar x_i
 (\bar x_{i+1}\cdots\bar x_{i+s})
 \bar x_{i+s+1}\cdots\bar x_{r+s-1}
 =\bar x_1\cdots\bar x_{r+s-1}\,,
\]
where $s$ is the arity of $k$. For example,
\begin{align*}
&M_2(M_3(\mathbf{x}_1,\mathbf{x}_2,\mathbf{x}_3),\mathbf{x}_4)=m_2(m_3(x_1,x_2,x_3),x_4)
       \otimes(\bar x_1\bar x_2\bar x_3)\bar x_4\,,\\[2pt]
 &M_3(\mathbf{x}_1,M_2(\mathbf{x}_2,\mathbf{x}_3),\mathbf{x}_4)=m_3(x_1,m_2(x_2,x_3),x_4)
       \otimes\bar x_1(\bar x_2\bar x_3)\bar x_4\,.
\end{align*}
Consequently, the chiral maps $M^{n-2,0}_{n}$ and $M^{0,n-2}_{n}$ satisfy the Stasheff relations once the mixed terms are dropped:
\begin{align}
    \sum_{i+j=n} M_i^{i-2,0}\circ M^{j-2,0}_j =0\,.
\end{align}
Equivalently,
\begin{align}
    \sum_{i+j=n} M_i\circ M_j =0 \qquad \text{at } g\bar{g}=0\,.
\end{align}

\subsubsection{Mixed sectors}
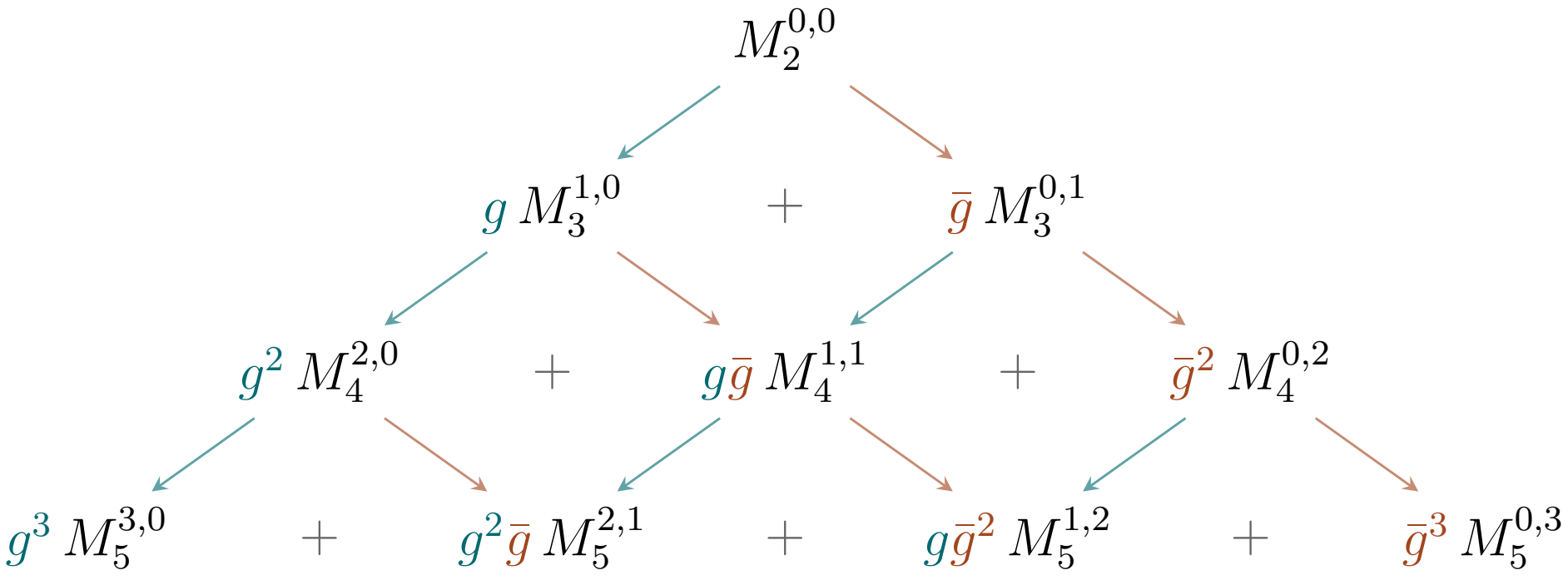
\begin{figure}
    \centering
\begin{tikzpicture}[x=1.85cm,y=1.32cm,
  every node/.style={inner sep=2pt,outer sep=1.6pt},
  left step/.style={->,>=stealth,draw=mpLeft!62,line width=.55pt},
  right step/.style={->,>=stealth,draw=mpRight!62,line width=.55pt}]
 \definecolor{mpLeft}{RGB}{0,105,112}
 \definecolor{mpRight}{RGB}{162,70,30}
 \node (m00) at ( 0, 0) {\(M_2^{0,0}\)};
 \node (m10) at (-1,-1) {\({\color{mpLeft}g}\,M_3^{1,0}\)};
 \node (m01) at ( 1,-1) {\({\color{mpRight}\bar g}\,M_3^{0,1}\)};
 \node (m20) at (-2,-2) {\({\color{mpLeft}g^2}\,M_4^{2,0}\)};
 \node (m11) at ( 0,-2) {\({\color{mpLeft}g}{\color{mpRight}\bar g}\,M_4^{1,1}\)};
 \node (m02) at ( 2,-2) {\({\color{mpRight}\bar g^2}\,M_4^{0,2}\)};
 \node (m30) at (-3,-3) {\({\color{mpLeft}g^3}\,M_5^{3,0}\)};
 \node (m21) at (-1,-3) {\({\color{mpLeft}g^2}{\color{mpRight}\bar g}\,M_5^{2,1}\)};
 \node (m12) at ( 1,-3) {\({\color{mpLeft}g}{\color{mpRight}\bar g^2}\,M_5^{1,2}\)};
 \node (m03) at ( 3,-3) {\({\color{mpRight}\bar g^3}\,M_5^{0,3}\)};
 \foreach \x/\y in {0/-1,-1/-2,1/-2,-2/-3,0/-3,2/-3}
   \node[text=black!60] at (\x,\y) {$+$};
 \foreach \parentnode/\leftnode/\rightnode in
   {00/10/01,10/20/11,01/11/02,20/30/21,11/21/12,02/12/03}{
   \draw[left step]  (m\parentnode) -- (m\leftnode);
   \draw[right step] (m\parentnode) -- (m\rightnode);
 }
\end{tikzpicture}
\caption{The row with $i+j=n-2$ gives $M_n$. A step to the left increases $i$
by one, and a step to the right increases $j$ by one. The first mixed
term is $g\bar g\,M_4^{1,1}$.}
\label{fig:pyramid}
\end{figure}

As is readily seen, the Stasheff relations in the mixed sectors, i.e., at $g \bar{g}\neq0$, are not satisfied automatically, and one must construct mixed maps $M_n^{i,j}$ with $ij\neq0$ to obtain a consistent $A_\infty$-algebra. Finding these mixed maps is the central problem. The first mixed map appears at quartic order, namely $M_4^{1,1}$; see Figure~\ref{fig:pyramid}.

Within the setup of this section, it is clear which Hochschild cohomology groups govern first-order deformations and which ones encode obstructions. For the algebra of interest---the Weyl algebra---a nontrivial deformation does exist and is unobstructed. However, the module we require is not the canonical bimodule, but rather the dual (or twisted-adjoint) module, which coincides with it at $\lambda=1$. 

From a physical standpoint, it is the first mixed map $M^{1,1}_4$ that could potentially harbor an inadmissible nonlocality. With all $M_3$ and $M_4$ maps in hand, one can, in principle, compute all three- and four-point correlation functions. However, most four-point functions would then have to be extracted from the $dC=\dots$ equation of motion via the boundary behavior of the Weyl tensors. A more canonical approach is to extract them from the $d\omega=\dots$ equation, which contains the Fronsdal equations for $s>0$. The point is that the equations of motion are overdetermined, so the same correlation functions can be extracted in more than one way.\footnote{It serves as a nontrivial consistency check that the two prescriptions agree.} To proceed canonically, one also needs certain components of $M_5$, namely those of the type $\omega^2C^3$.

\subsubsection{Extension by discrete symmetries}
\paragraph{$\boxtimes$-product: option 1.} Let us set $\lambda=1$, as otherwise the construction is inconsistent. (At $\lambda=1$, the module coincides with the algebra itself equipped with the left regular and twisted right actions, which is isomorphic to the dual bimodule.) For the single copy, we have
\begin{equation}
 m_2(a,b)=a\star b\,,\qquad m_2(a,\alpha)=a\star \alpha\,,\qquad
 m_2(\alpha,a)=-\alpha\star \pi(a)\,,\qquad m_2(\alpha,\beta)=0\,,
\end{equation}
where $\star$ denotes the star-product at $\lambda=1$ (the standard algebra product in $\hs$ at $\lambda=1$). Analogously, for the barred copy,
\begin{equation}
 \bar m_2(\bar a,\bar b)=\bar a\star \bar b\,,\qquad \bar m_2(\bar a,\bar{\alpha})=\bar a\star \bar{\alpha}\,,\qquad
 \bar m_2(\bar{\alpha},\bar a)=-\bar{\alpha}\star \bar \pi(\bar a)\,,\qquad \bar m_2(\bar{\alpha},\bar{\beta})=0\,.
\end{equation}
For the two definitions above to be consistent, we must restrict to the subspace of elements satisfying $\pi(a\otimes \bar{a})=\pi(a)\otimes \bar{a}=\bar\pi(a\otimes \bar{a})=a\otimes \bar{\pi}(\bar{a})$, and similarly for algebra--module pairs. In other words, all admissible elements must obey $\pi \bar \pi(\bullet)=\bullet$. Let $W^+$ denote this invariant subspace where $\pi \bar \pi(\bullet)=\bullet$. Working directly with the original algebra, we obtain
\begin{equation}
 \begin{aligned}
 M_2(\mathbf{a},\mathbf{b})
   &=a\star b\otimes\bar a\star \bar b\,,& 
 M_2(\mathbf{a},\boldsymbol{\alpha})
   &=a\star \alpha\otimes\bar a\star \bar{\alpha}\,,\\
 M_2(\boldsymbol{\alpha},\mathbf{a})
   &=-\alpha\star \pi(a)\otimes\bar{\alpha}\star \bar a=-\alpha\star a\otimes\bar{\alpha}\star \bar\pi(\bar a)\,,&
 M_2(\boldsymbol{\alpha},\boldsymbol{\beta})&=0\,,
 \end{aligned}
\end{equation}
where the underlying space is $W^+$, defined by $\pi\bar\pi(\bullet)=\bullet$ for both the module and the algebra.

\paragraph{$\boxtimes$-product: option 2.} As pointed out in Section~\ref{sec:singlecopy}, a straightforward way to avoid this restriction is to work with the crossed-product algebra $\hsdouble=A_1^{\lambda=1}\ltimes \mathbb{Z}_2$. In the tensor-product algebra $\hsdouble\otimes \hsdouble$, the Klein operators $k$ and $\bar k$ satisfy
\begin{equation}
 k^2=\bar k^2=1\,,\qquad k\bar k=\bar k k\,,\qquad
 kF=\pi(F)k\,,\qquad \bar kF=\bar\pi(F)\bar k\,.
\end{equation}
Consequently, once $\pi$ and $\bar\pi$ are absorbed into the algebra via $k$ and $\bar k$, the bilinear maps take the untwisted form
\begin{equation}
 \begin{aligned}
 M_2(\mathbf{a},\mathbf{b})
   &=a\star b\otimes\bar a\star \bar b\,, &
 M_2(\mathbf{a},\boldsymbol{\alpha})
   &=a\star \alpha\otimes\bar a\star \bar{\alpha}\,,\\
 M_2(\boldsymbol{\alpha},\mathbf{a})
   &=-\alpha\star a\otimes\bar{\alpha}\star \bar a\,, &
 M_2(\boldsymbol{\alpha},\boldsymbol{\beta})&=0\,.
 \end{aligned}
\end{equation}
We will adopt Option~2 shortly.

\subsubsection{Two options}
Let us introduce a more compact notation at cubic order,
\begin{align}
    M_3&=gL_3+\bar{g} R_3\,,
\end{align}
where we again have two options in accordance with the discussion above. 

\paragraph{Option 1.} The first option is to work with $\hs$. Taking $x_i\in \hs$ and $\bar x_i\in \hs$, we define
\begin{equation}
\begin{aligned}
 L_3(\mathbf x_1,\mathbf x_2,\mathbf x_3)
 &=m_3(x_1,x_2,x_3)\otimes
                 (\bar x_1\star\bar x_2\star\bar x_3)\,,\\
 R_3(\mathbf x_1,\mathbf x_2,\mathbf x_3)
 &=(x_1\star x_2\star x_3)\otimes
                  \bar m_3(\bar x_1,\bar x_2,\bar x_3)\,,
 \qquad \mathbf x_i=x_i\otimes\bar x_i\,.
\end{aligned}
\label{eq:aaamm-triangle:lifts}
\end{equation}
The mixed quartic equation appears at order $g\bar g$:
\begin{equation}
[M_2,M_4^{1,1}]+[L_3,R_3]=0\,.
\label{eq:tt-mixed-four-bracket}
\end{equation}
For example, the $AAAMM$
equation reads
\begin{equation}
\begin{aligned}
0={}&-\mathbf a\star M_4^{1,1}(\mathbf b,\mathbf c,\boldsymbol{\alpha},\boldsymbol{\beta})
 +M_4^{1,1}(\mathbf a\star\mathbf b,\mathbf c,\boldsymbol{\alpha},\boldsymbol{\beta})\\
 &-M_4^{1,1}(\mathbf a,\mathbf b\star\mathbf c,\boldsymbol{\alpha},\boldsymbol{\beta})
 +M_4^{1,1}(\mathbf a,\mathbf b,\mathbf c\star\boldsymbol{\alpha},\boldsymbol{\beta})\\
 &-L_3(\mathbf a,R_3(\mathbf b,\mathbf c,\boldsymbol{\alpha}),\boldsymbol{\beta})
 +L_3(\mathbf a,\mathbf b,R_3(\mathbf c,\boldsymbol{\alpha},\boldsymbol{\beta}))\\
 &-R_3(\mathbf a,L_3(\mathbf b,\mathbf c,\boldsymbol{\alpha}),\boldsymbol{\beta})
 +R_3(\mathbf a,\mathbf b,L_3(\mathbf c,\boldsymbol{\alpha},\boldsymbol{\beta}))\,.
\end{aligned}
\label{eq:tt-mixed-AAAMM}
\end{equation}
The $AAMAM$ equation reads
\begin{equation}
\begin{aligned}
0={}&-\mathbf a\star M_4^{1,1}(\mathbf b,\boldsymbol{\alpha},\mathbf c,\boldsymbol{\beta})
 +M_4^{1,1}(\mathbf a\star\mathbf b,\boldsymbol{\alpha},\mathbf c,\boldsymbol{\beta})\\
 &-M_4^{1,1}(\mathbf a,\mathbf b\star\boldsymbol{\alpha},\mathbf c,\boldsymbol{\beta})
 -M_4^{1,1}(\mathbf a,\mathbf b,\boldsymbol{\alpha}\star\pi(\mathbf c),\boldsymbol{\beta})
 +M_4^{1,1}(\mathbf a,\mathbf b,\boldsymbol{\alpha},\mathbf c\star\boldsymbol{\beta})\\
 &+L_3(R_3(\mathbf a,\mathbf b,\boldsymbol{\alpha}),\mathbf c,\boldsymbol{\beta})
 -L_3(\mathbf a,R_3(\mathbf b,\boldsymbol{\alpha},\mathbf c),\boldsymbol{\beta})
 +L_3(\mathbf a,\mathbf b,R_3(\boldsymbol{\alpha},\mathbf c,\boldsymbol{\beta}))\\
 &+R_3(L_3(\mathbf a,\mathbf b,\boldsymbol{\alpha}),\mathbf c,\boldsymbol{\beta})
 -R_3(\mathbf a,L_3(\mathbf b,\boldsymbol{\alpha},\mathbf c),\boldsymbol{\beta})
 +R_3(\mathbf a,\mathbf b,L_3(\boldsymbol{\alpha},\mathbf c,\boldsymbol{\beta}))\,.
\end{aligned}
\label{eq:tt-mixed-AAMAM}
\end{equation}
The right action in its second line is written explicitly; on
$W^+$ one may equivalently use $\bar\pi(\mathbf c)$. All Stasheff relations must be solved on $W^+$, which imposes an additional projection that must always be kept in mind.

\paragraph{Option 2.} The second option is to work with $\hsdouble$, taking $x_i\in \hsdouble$ and $\bar x_i\in \hsdouble$, for which
\begin{align}
 L_3(\mathbf x_1,\mathbf x_2,\mathbf x_3)
 &=\widehat m_3(x_1,x_2,x_3)\otimes
              (\bar x_1\star\bar x_2\star\bar x_3)\,,\\
 R_3(\mathbf x_1,\mathbf x_2,\mathbf x_3)
 &=(x_1\star x_2\star x_3)\otimes
              \widehat{\bar m}_3(\bar x_1,\bar x_2,\bar x_3)\,.
\end{align}
The uplift of the structure maps $m_n$ from $\hs$ to $\widehat m_n$ on $\hsdouble$ was given in Section~\ref{sec:uplift}. All spectator products now include their Klein factors. To see the issue with projecting
back down, set $K=k\bar k$ and attempt to retain only $a(y)$ in the algebra and
$\alpha(y)k$ in the module. For coefficients without Klein factors,
\[
\begin{aligned}
 L_3(\mathbf a,\mathbf b,\boldsymbol{\alpha} k)
   &=m_3(a,b,\alpha)\otimes(\bar a\star\bar b\star\bar{\alpha})\,,\\
 R_3(\mathbf a,\mathbf b,\boldsymbol{\alpha} k)
   &=\bigl((a\star b\star \alpha)\otimes\bar m_3(\bar a,\bar b,\bar{\alpha})\bigr)K\,.
\end{aligned}
\]
The right vertex lands in $\bullet K$. Dropping $K$ by hand would lose the relation $KX=\pi\bar\pi(X)K$ in subsequent insertions. However, on the subalgebra of elements $X=x\otimes \bar x$ satisfying $KX=XK$, i.e., $\pi\bar \pi(X)=X$---which is precisely $W^+$---we can consistently restrict all the maps. Formally, this is implemented by applying the projector $\Pi=(1+K)/2$. 

We apply the uplift construction to both factors. The purely
left and right $n$-ary maps carry intrinsic Klein degrees
$(n-2,0)$ and $(0,n-2)$, respectively. A mixed map
$M_n^{i,j}$ is assigned intrinsic degree $(i,j)$: evaluated on
Klein-independent inputs, its normal-ordered output
contains the factor
\begin{equation}
 k^i\bar k^j\,,\qquad i+j=n-2\,.
 \label{eq:tt-klein-bidegree}
\end{equation}
In essence, the degrees in $g$ and $\bar{g}$ match the degrees in $k$ and $\bar{k}$. In particular, the two cubic contributions carry $k$ and $\bar k$;
the purely quartic contributions carry $k^2=1$ and $\bar k^2=1$;
and the mixed quartic contribution carries $k\bar k$.
Insertions add these intrinsic degrees. Consequently, the source term
$[L_3,R_3]$ and the differential of the mixed quartic map share the
same $k\bar k$ degree. All compositions must be evaluated in the
crossed product, retaining the induced $\pi$ and $\bar\pi$ actions.

The first mixed vertex is $M_{4}^{1,1}$, which satisfies
\[
 \delta_{\boxtimes}M_4^{1,1}=-[L_3,R_3]
 =-L_3\circ R_3-R_3\circ L_3\,,\qquad
 \delta_{\boxtimes}[L_3,R_3]=0\,.
\]
For example, consider a single insertion on inputs without explicit Klein
factors. In the barred spectator product, the $\bar k$ coming from
$R_3$ passes through the last factor $\bar{\beta}$. Consequently,
\[
\begin{aligned}
 &L_3(\mathbf a,R_3(\mathbf b,\mathbf c,\boldsymbol{\alpha}),\boldsymbol{\beta})
=\bigl[m_3(a,b\star c\star \alpha,\beta)\otimes
   \bigl(\bar a\star\bar m_3(\bar b,\bar c,\bar{\alpha})
                   \star\bar\pi(\bar{\beta})\bigr)\bigr]K\,.
\end{aligned}
\]
The inner output serves as an algebra input for $L_3$, so its $\bar k$ factor has no
effect on the unbarred $m_3$. Merely appending $K$ to the result obtained from
the original maps would miss the twist $\bar\pi(\bar{\beta})$. Accordingly, we will adopt Option~2 in what follows.

\section{Mixed maps}
\label{sec:mixedmaps}

\subsection{General comments}
To begin with, let us make a few general remarks on the structure of the vertices and establish the rules we will follow in searching for mixed vertices. It is helpful to keep the chiral vertices in mind, as the mixed vertices share many of their structural features. 

The symbols of the $A_\infty$ structure maps take the following general form. First, there are two spinor planes---the $y^A$ plane and the $\bry^{A'}$ plane---which never mix due to Lorentz invariance. Second, the symbols always have the form
\begin{align}
    M_n^{\bullet,\bullet}= \sum_\alpha I_\alpha \otimes \bar{I}_\alpha\,, && I_\alpha= \int_{D_\alpha} P_\alpha(D_\alpha; p_{ij}) \exp\left[ \sum_{0\leq i<j\leq n} A_{ij}^\alpha(D_\alpha) p_{ij}\right]\,.
\end{align}
Here, $M_n$ denotes a generic vertex at order $n$ (the number of inputs); $\sum_\alpha$ is a finite sum of factorized terms (one factor for each spinor plane); each factor $I_\alpha$ is an integral over a compact domain $D_\alpha$ of dimension $2(n-1)$; the integrand consists of a prefactor multiplying an exponential; the prefactor $P_\alpha(D_\alpha; p_{ij})$ is polynomial in $p_{ij}$ with coefficients that may depend on $D_\alpha$; the exponent is a linear form in $p_{ij}$ whose coefficients may likewise depend on $D_\alpha$; and the factor $\bar{I}_\alpha$ need not be the literal complex conjugate of $I_\alpha$. 

All chiral vertices manifestly have this form, where the prefactor $P_\alpha(D_\alpha; p_{ij})$ can be interpreted as a Jacobian associated with a compact domain bounded by the algebra arguments. In dual space, each factor $I_\alpha$ closely resembles the master action introduced in the chiral case. Schematically, we have
\begin{equation}
 I_\alpha(p_1,p_2;\boldsymbol\xi)
 =\int\prod_{i=1}^{N}d^2Z_i\,
 D_{\alpha}(p_1,p_2;\boldsymbol Z)\,
 e^{\mathcal A_\alpha(p_1,p_2;\boldsymbol Z)-\sum_{i=1}^N e_i\cdot\xi_i}\,.
 \label{eq:hmD-seed-mixed}
\end{equation}
Here, we have singled out the arguments $\boldsymbol\xi=(\xi_1,\dots,\xi_N)$ corresponding to the module (including the output argument, with $I_\alpha$ written for simplicity with both algebra arguments on the left); $D_\alpha$ is the indicator function of a compact domain, which may also contain ``momentum-conserving'' delta functions for $Z_i$; the variables $Z_i$ are dual to the module arguments $\xi_i$; and the exponent also contains an ``area term'' $\mathcal A_\alpha$.  

\paragraph{Different shades of (non)locality.} The structural form of the vertices sketched above does not by itself guarantee locality without further inspection. We refer the reader to Appendix~\ref{app:NoetherFDA} for a general discussion of the relation between the Noether procedure, FDAs, and locality and to Appendix \ref{app:clones} for the discussion of the clone problem. As is well known, the module arguments correspond to the zero-form $C$ in the equations of motion, whose general form we recall:
\besubeqs\label{eq:FDA}
\begin{align} 
    d\omega&= \VV(\omega, \omega) +\VV(\omega,\omega,C)+\VV(\omega,\omega,C,C)+\VV(\omega,\omega,C,C,C)+\dots\,,\\
    dC&= \UU(\omega,C)+ \UU(\omega,C,C)+\UU(\omega,C,C,C)+\dots \,.
\end{align}
\esubeqs
At the free level, $C$ encodes the scalar field $\Phi\equiv W_0$ and the (higher-spin) Weyl tensors $W_s=W_{A_1\dots A_{2s}}\oplus W_{A'_1\dots A'_{2s}}$. Each power of $y^A \bry^{A'}$ corresponds to a covariant derivative $\nabla^{AA'}$ acting on the components of $C(y,\bry|x)$. Let us examine the clone problem for the interaction vertices $\VV(\omega,\omega,C_1,\dots,C_N)$ and $\UU(\omega,C_1,\dots,C_{N+1})$.

Suppose that the pair $(ij)$ labels two module arguments. Clearly, any contribution to $I_\alpha \otimes \bar{I}_\alpha$ of the form $\exp[\bullet\, p_{ij} +\bullet\, \bar{p}_{ij}]$, where the bullets represent coordinates on the compact domain $D_\alpha$, generates an infinite series of contracted derivatives of the form
\begin{align}
    \sum_k a_k\nabla_{\mu(k)} W_{s_i}\nabla^{\mu(k)} W_{s_j}\,.
\end{align}
Both the $d\omega=\dots$ and $dC=\dots$ equations imply Klein--Gordon-type equations for the physical fields, $(\square +\bullet\,\Lambda) \Phi_s=\dots$, where $\Phi_s$ denotes either the Fronsdal field $\Phi_{\mu_1\dots\mu_s}$ (including $s=0$) or the Weyl tensor $W_s$. Let us denote a generic physical field by $\Phi$. The most general right-hand side of the equations of motion induced by the vertices reads
\begin{align}
    (\square +\bullet\,\Lambda) \Phi= \dots +\sum_{d_{ij}} a(d_{ij})\prod_{i<j} (\nabla_{ij})^{d_{ij}} \Phi \otimes\dots\otimes \Phi\,,
\end{align}
where $\nabla_{ij}$ denotes a pair of contracted derivatives $1\otimes \dots\otimes \nabla_\mu \otimes \dots\otimes \nabla^\mu \otimes \dots\otimes 1$ acting on slots $i$ and $j$, and the fields $\Phi$ on the right-hand side may differ from the field $\Phi$ on the left-hand side. An infinite series in $\nabla_{ij}$ arises whenever both $p_{ij}$ and $\bar{p}_{ij}$ appear simultaneously in the exponent of at least one term $I_\alpha \otimes \bar{I}_\alpha$ contributing a vertex to a given equation. 

Recall also that $\omega$ contains only finitely many derivatives per spin (specifically, it comprises the Fronsdal fields $\Phi_s$ together with $\nabla^k\Phi_s$ for $k=1,\dots,s-1$). In practice, the presence of $\omega$ does not affect locality at all: one may replace it by its $(A)dS$ background value, which for $n\geq3$ amounts to substituting $\omega$ with the vierbein $e^{AA'}y_A \bry_{A'}$. 

Consequently, $\VV(\omega, \omega)$, $\UU(\omega,C)$, and $\VV(\omega,\omega,C)$ are always local. These correspond to $M_2^{0,0}(a,b)$, $M_2^{0,0}(a,\alpha)$, $M_2^{0,0}(\alpha,a)$, and the various components of $M_3^{1,0}$ and $M_3^{0,1}$ with a single module input. Clone nonlocality can first occur at the level of $\UU(\omega,C,C)$, and indeed does so in the vertices of \cite{Vasiliev:1988sa}, leading to divergent correlators. In general, the clone problem affects all vertices containing more than one $C$.

How severe can the nonlocality induced by the clone problem be? To see this, let us restrict ourselves to AdS/CFT correlators, see also Appendix \ref{app:clones}. For a contact vertex, one replaces the dynamical fields by bulk-to-boundary propagators and integrates over AdS space. In doing so, all clones contribute to the exact same kinematical structure on the CFT side. For instance, every term $a_k \int \Phi (\nabla^k\Phi)^2$ contributes to the unique kinematical structure of the scalar three-point correlator $\langle OOO\rangle$. While any numerical sequence $a_k$ yields a Lagrangian or equations of motion that appear well behaved at first sight, the physical observable depends on a weighted sum of the $a_k$ and can diverge. In practice, it is convenient to Fourier transform along the boundary coordinates, leaving a single integral over the $AdS_4$ radial coordinate $z$.

It appears that one can engineer an arbitrary degree of divergence by tuning the coefficients $a_k$. A simple illustration is the higher-spin invariant \cite{Sezgin:2011hq,Colombo:2010fu,Didenko:2012tv,Bonezzi:2017vha} $\mathrm{Tr}(C_1(x)\star \dots\star C_n(x))$, where all fields $C_i$ are evaluated at the same bulk point $x$ while anchored at distinct boundary points. This expression is completely independent of the bulk point $x$, so the integral over $AdS_4$ diverges proportionally to the AdS volume. This example also illustrates how pathological vertices become when their symbols resemble star-products.   

To eliminate the clone problem---that is, to fix field redefinitions---one can forbid infinitely many derivatives for a specific pair $i_*j_*$, requiring the sum over $d_{i_*j_*}$ to be finite or trivial.\footnote{One may still allow a finite sum over $d_{i_*j_*}$, which leaves a mildly overcomplete basis of interactions; what matters is that the basis is not infinitely overcomplete.} Kinematically, as shown in Appendix~\ref{app:clones}, one can eliminate precisely one type of contraction. Accordingly, we call a vertex with $n$ fields $C$ \emph{clone-free} if, for every summand $I_\alpha \otimes \bar{I}_\alpha$, there exists at least one pair $i_*j_*$ of module arguments for which $p_{i_*j_*}$ and $\bar{p}_{i_*j_*}$ do not appear simultaneously in the exponent of $I_\alpha \otimes \bar{I}_\alpha$. We adopt this as our working definition of locality, which we refer to as \emph{clone-free}. Note that the omitted pair $i_*j_*$ need not be the same across all summands in a given structure map $M_n$.

Finally, let us consider the master action, obtained by contracting an algebra-valued vertex $\VV(\omega,\omega,C_1,\dots,C_N)$ or a module-valued vertex $\UU(\omega,C_1,\dots,C_{N+1})$ with an additional module or algebra element:
\begin{align}
    S(\omega,\omega,C_1,\dots,C_{N+1})= \langle \VV(\omega,\omega,C_1,\dots,C_N)| C_{N+1} \rangle \quad \text{or} \quad \langle \omega | \UU(\omega,C_1,\dots,C_{N+1}) \rangle\,.
\end{align}
For simplicity, all algebra elements are placed on the left. For chiral vertices, the master action is local in every pair $(ij)$ corresponding to module arguments, which is far stronger than necessary. Moreover, the master action enjoys a cyclic symmetry that allows one to extract both $\VV$- and $\UU$-vertices from a single object. It remains natural to pair mixed vertices with an additional module or algebra element to form a master-action-like object, and one may even attempt to impose cyclicity. An important caveat, however, is that imposing cyclicity does not always preserve locality, as we shall see. Nevertheless, it can still be informative to examine the locality properties of a given master action, as it may or may not exhibit nonlocality in pairs $(ij)$ where one slot corresponds to the output argument of $\VV(\omega,\omega,C_1,\dots,C_N)$.

\subsection{Guiding principles}
\label{sec:guidingprinciples}
When bootstrapping mixed vertices, the crucial first step is to map the equations into the Alexander--Spanier (AS) frame by performing a Fourier transform $\mathcal{F}$ with respect to the module arguments. In the AS frame, the equations take the schematic form
\begin{align}\label{schematicJ}
    d_{\mathrm{AS}} \mathcal{F}(M_n)&= - \mathcal J_n \,,&& \mathcal J_n=\sum_{i+j=n} \mathcal{F}(M_i\circ M_j) \,.
\end{align}
The Fourier transform intertwines the Hochschild differential $\delta_H$ with the Alexander--Spanier differential $d_{\mathrm{AS}}$, i.e., $d_{\mathrm{AS}} \mathcal{F}=\mathcal{F} \delta_H$. Moreover, $\mathcal{F}(M_i\circ M_j)$ corresponds to a form of ``geometric gluing'' of the indicators underlying the vertices \cite{Sharapov:2026dyk}. 

\paragraph{Swallowtail indicator basis.} The functional basis consists of linear combinations of products of swallowtail indicator functions whose arguments are linear combinations, with coefficients $\pm 1$, of the vectors corresponding to the module and algebra arguments of the Stasheff identity in question. In fact, the expansion coefficients in this basis are also simple: $\pm1$, or $\pm1$ and $\pm\tfrac12$ if we impose manifest local Lorentz invariance. Clearly, for quartic mixed vertices, i.e., for $M^{1,1}_4$, the basis consists of linear combinations of $\Delta \otimes \bar \Delta$.

\paragraph{Clone-free locality and $\boldsymbol{(ij)}$-locality.} As explained above, to fix field redefinitions, we require that every term in an algebra-valued vertex $M(\bullet, \dots,\bullet, \mathbf a,\bullet, \dots,\bullet, \mathbf b, \bullet, \dots,\bullet)$ or a module-valued vertex $M(\bullet, \dots,\bullet, \mathbf a,\bullet, \dots,\bullet)$ possess at least one pair $(i_*j_*)$ of module arguments for which $p_{i_*j_*}$ and $\bar{p}_{i_*j_*}$ do not appear simultaneously in the exponent. 

Occasionally, locality can be achieved simultaneously for more than one pair, meaning that such a vertex does not require all available elements of the basis. It would be interesting to understand the underlying reason for this simplification. If a given vertex (or a specific term in a vertex) is local in $(ij)$, we call it $(ij)$-local.

\paragraph{Reflection.} Let $A$ and $M$ denote algebra and module arguments, respectively. It is natural to relate vertices under reflections; e.g., an $AAMM$ vertex should be the reflection of $MMAA$, an $MAMA$ vertex should be the reflection of $AMAM$, and so on. This greatly reduces the number of independent terms in an ansatz. 

\paragraph{Reality.} Whenever the source has the form $X+ c.c.$ (where $c.c.$ denotes complex conjugation in the sense of swapping barred and unbarred variables $p_{ij}$ and $\bar{p}_{ij}$), as is the case for $M_4^{1,1}$, it is also natural to require the vertex itself to be real, i.e., of the form $V+c.c.$. More generally, the vertices $M_n^{i,j}$ and $M_n^{j,i}$ should be complex conjugates of each other. 

\paragraph{Discrete symmetries, shuffles, and dualities.} Different vertices can be related to one another either by a simple relabeling of arguments (dualities) or by expressing one vertex as a sum over permutations of arguments in another. Chiral vertices provide a prime example: all of them are generated from a single seed vertex of type $AAM^n$ via shuffles in the AS frame. In addition, vertices fall into orbits under various dualities (corresponding to cyclic symmetry from the $A_\infty$ perspective). In the standard Hochschild--Gerstenhaber frame, they remain related, though the shuffles take a more intricate form (braided shuffles) \cite{Sharapov:2026dyk}. In \cite{Sharapov:2026dyk}, it was proposed that there should be only a single independent vertex at each order---a property termed the \emph{single vertex principle}---with all remaining vertices generated via duality-like and shuffle-like relations. 

\paragraph{Local Lorentz invariance.} The structure maps are globally Lorentz-invariant by construction, as they are expressed entirely in terms of the Lorentz scalars $p_{ij}$. A stronger requirement that can be imposed is that the spin connection enter only through the Lorentz-covariant derivative or the Riemann two-form:
\begin{align}
    & d-\tfrac14\omega^{AB}y_Ay_B 
       -\tfrac14\bar\omega^{A'B'}\bar y_{A'}\bar y_{B'}\,, && R^{AB}\equiv d\omega^{AB}+\omega\fud{A}{C} \wedge \omega^{AC}\,.
\end{align}
In other words, the spin connection should drop out of all interaction vertices $\VV(\omega,\omega,C^{n})$ ($n\geq 1$) and $\UU(\omega,C^{n})$. At the level of the $A_\infty$-algebra, this requires that for $n>2$,
\begin{align*}
   \text{module-valued } M_n:& & \sum_i M_n(\mathbf x_1, \dots, \mathbf x_{i-1}, \mathbf{a}_{AB},\mathbf x_{i}, \dots, \mathbf x_{n-1} )&=0\,,\\
   \text{algebra-valued } M_n:& &
   \begin{aligned}
        &\sum_i M_n(\mathbf x_1, \dots, \mathbf x_{i-1}, \mathbf{a}_{AB},\mathbf x_{i},\dots, \mathbf x_{k-1},\mathbf{a}, \dots, \mathbf x_{n-2} )\\
        -&\sum_i M_n(\mathbf x_1, \dots,\mathbf x_{k-1},\mathbf{a},\dots, \mathbf x_{i-1}, \mathbf{a}_{AB},\mathbf x_{i}, \dots, \mathbf x_{n-2} )&=0\,,
   \end{aligned}
\end{align*}
where the additional algebra slot is occupied by $\mathbf a_{AB}=y_A y_B \otimes 1$ and $\mathbf a$ is an arbitrary algebra element; the analogous condition must hold for $\mathbf{\bar{a}}_{A'B'}=1\otimes \bry_{A'} \bry_{B'}$. For algebra-valued maps, the ordering of all arguments except $\mathbf a_{AB}$ is kept fixed as $\mathbf x_1, \dots,\mathbf x_{k-1},\mathbf{a},\mathbf x_{k},\dots, \mathbf x_{n-2}$. An element $\mathbf a_{AB}$ of the $\mathfrak{sp}(2)$ subalgebra can be inserted at any position to the left or to the right of $\mathbf{a}$, with opposite relative signs: this reflects the behavior of the spin connection, which is a one-form and therefore anticommutes with another one-form $\omega$. The covariant derivative and the Riemann two-form are then generated solely by the bilinear maps. 

\paragraph{Physical locality.} This property will be discussed further in Section~\ref{sec:contact}. Briefly, we require contact vertices to yield finite contributions to the contact parts of AdS/CFT correlators. 

\paragraph{Comments.} Let us examine the necessity of manifest local Lorentz invariance. While it is certainly reassuring that it can be achieved in principle, there is little doubt on this point thanks to the AdS/CFT correspondence. The presence of the spin connection in higher-order vertices is harmless because in any perturbative AdS/CFT computation one expands $\omega\rightarrow \Omega +\omega$, where $\Omega$ is the $AdS_4$ background connection,
\begin{align}\label{adsbackground}
    \Omega=\tfrac14\omega^{AB}y_Ay_B
       +\tfrac12 e^{AA'}y_A\bar y_{A'}
       +\tfrac14\bar\omega^{A'B'}\bar y_{A'}\bar y_{B'}\,.
\end{align}
Even if the spin connection contributes to higher-order vertices, $AdS_4$ remains an exact solution, $d\Omega=\VV(\Omega,\Omega)$. The linearized equations for free fields read
\begin{align}
d\omega&=\VV(\Omega,\omega)+\VV(\omega,\Omega)+\VV(\Omega,\Omega,C)\,,&& dC=\UU(\Omega,C)+\UU(C,\Omega)\,.
\end{align}
Because the cubic vertices are purely chiral, they automatically satisfy local Lorentz invariance. Consequently, the free field equations are unaffected even if mixed higher-order vertices violate manifest local Lorentz invariance. To compute correlation functions, one expands the equations around $\omega\rightarrow \Omega +\omega$, and it makes little difference whether only the vierbein or the full background connection $\Omega$ enters the vertices. We therefore choose not to impose manifest local Lorentz invariance from the outset (though we will verify that it can be restored). Moreover, there appears to be a simple procedure for rendering any solution manifestly locally Lorentz-invariant. 

Several additional observations specific to particular solutions will be presented in due course.

\subsection{Quartic maps: a sketch}
Let us recall the shorthand notation for the cubic maps
\begin{align}
    M_3&=gL_3+\bar{g} R_3\,, &
    \begin{aligned}
 L_3(\mathbf x_1,\mathbf x_2,\mathbf x_3)
 &=\widehat m_3(x_1,x_2,x_3)\otimes
              (\bar x_1\star\bar x_2\star\bar x_3)\,,\\
 R_3(\mathbf x_1,\mathbf x_2,\mathbf x_3)
 &=(x_1\star x_2\star x_3)\otimes
              \widehat{\bar m}_3(\bar x_1,\bar x_2,\bar x_3)
\end{aligned}
\end{align}
and recall that we are constructing the tensor product of $\hsdouble$ with itself; hence, we work with the uplifted chiral vertices in accordance with the rules of Section~\ref{sec:uplift}. Writing $M_4=g^2M_4^{2,0}+g\bar g M_4^{1,1}+\bar g^2M_4^{0,2}$,
the coefficient of $g\bar g$ in the five-input Stasheff identity yields
\[
 [M_2,M_4^{1,1}]+[L_3,R_3]
 =M_2\circ M_4^{1,1}+M_4^{1,1}\circ M_2+L_3\circ R_3+R_3\circ L_3=0\,.
\]
The mixed vertex $M^{1,1}_4$ consists of ten maps: $6$ algebra-valued and $4$ module-valued. The corresponding Stasheff identities are straightforward to write down, though numerous. Let us give two examples:
\begingroup\thinmuskip=1mu
\begin{align*}
     \mathrm{AAAMM}\quad 0={}&-\mathbf{a}M_4^{1,1}(\mathbf{b},\mathbf{c},\boldsymbol{\alpha},\boldsymbol{\beta})+M_4^{1,1}(\mathbf{ab},\mathbf{c},\boldsymbol{\alpha},\boldsymbol{\beta})-M_4^{1,1}(\mathbf{a},\mathbf{bc},\boldsymbol{\alpha},\boldsymbol{\beta})+M_4^{1,1}(\mathbf{a},\mathbf{b},\mathbf{c}\boldsymbol{\alpha},\boldsymbol{\beta})\\*
 &{}-L_3(\mathbf{a},R_3(\mathbf{b},\mathbf{c},\boldsymbol{\alpha}),\boldsymbol{\beta})+L_3(\mathbf{a},\mathbf{b},R_3(\mathbf{c},\boldsymbol{\alpha},\boldsymbol{\beta}))\\*
 &{}-R_3(\mathbf{a},L_3(\mathbf{b},\mathbf{c},\boldsymbol{\alpha}),\boldsymbol{\beta})+R_3(\mathbf{a},\mathbf{b},L_3(\mathbf{c},\boldsymbol{\alpha},\boldsymbol{\beta}))
\end{align*}
and
\begin{align*}
 \mathrm{AAMAM}\quad 0={}&-\mathbf{a}M_4^{1,1}(\mathbf{b},\boldsymbol{\alpha},\mathbf{c},\boldsymbol{\beta})+M_4^{1,1}(\mathbf{ab},\boldsymbol{\alpha},\mathbf{c},\boldsymbol{\beta})-M_4^{1,1}(\mathbf{a},\mathbf{b}\boldsymbol{\alpha},\mathbf{c},\boldsymbol{\beta})\\*
 &{}-M_4^{1,1}(\mathbf{a},\mathbf{b},\boldsymbol{\alpha}\mathbf{c},\boldsymbol{\beta})+M_4^{1,1}(\mathbf{a},\mathbf{b},\boldsymbol{\alpha},\mathbf{c}\boldsymbol{\beta})\\*
 &{}+L_3(R_3(\mathbf{a},\mathbf{b},\boldsymbol{\alpha}),\mathbf{c},\boldsymbol{\beta})-L_3(\mathbf{a},R_3(\mathbf{b},\boldsymbol{\alpha},\mathbf{c}),\boldsymbol{\beta})+L_3(\mathbf{a},\mathbf{b},R_3(\boldsymbol{\alpha},\mathbf{c},\boldsymbol{\beta}))\\*
 &{}+R_3(L_3(\mathbf{a},\mathbf{b},\boldsymbol{\alpha}),\mathbf{c},\boldsymbol{\beta})-R_3(\mathbf{a},L_3(\mathbf{b},\boldsymbol{\alpha},\mathbf{c}),\boldsymbol{\beta})+R_3(\mathbf{a},\mathbf{b},L_3(\boldsymbol{\alpha},\mathbf{c},\boldsymbol{\beta}))\,.
\end{align*}
\endgroup
This compact form obscures what happens at the level of the factorized arguments. Every term in these identities carries an overall factor of $K=k\bar{k}$ on the right, which we suppress. For each ordering, we expand
\[
 M_4^{1,1}(\mathbf x_1,\dots,\mathbf x_4)
 =\Bigl(\sum_\rho F_\rho(x_1,\dots,x_4)\otimes
              \bar F_\rho(\bar x_1,\dots,\bar x_4)\Bigr)K\,.
\]
Each $F\otimes\bar F$ below implicitly includes this summation over $\rho$, understood coefficientwise. Written out in terms of the individual factors, the first identity above takes the explicit form
\begin{align*}
     \mathrm{AAAMM}\quad 0={}&-aF(b,c,\alpha,\beta)\otimes \bar a\bar F(\bar b,\bar c,\bar{\alpha},\bar{\beta}) &\quad&{}+F(ab,c,\alpha,\beta)\otimes \bar F(\bar a\bar b,\bar c,\bar{\alpha},\bar{\beta})\\*
 &{}-F(a,bc,\alpha,\beta)\otimes \bar F(\bar a,\bar b\bar c,\bar{\alpha},\bar{\beta}) &\quad&{}+F(a,b,c\alpha,\beta)\otimes \bar F(\bar a,\bar b,\bar c\bar{\alpha},\bar{\beta})\\*
 &{}-m_3(a,bc\alpha,\beta)\otimes \bar a\bar m_3(\bar b,\bar c,\bar{\alpha})\tilde{\bar{\beta}} &\quad&{}-am_3(b,c,\alpha)\tilde{\beta}\otimes \bar m_3(\bar a,\bar b\bar c\bar{\alpha},\bar{\beta})\\*
 &{}+m_3(a,b,c\alpha\beta)\otimes \bar a\bar b\bar m_3(\bar c,\bar{\alpha},\tilde{\bar{\beta}}) &\quad&{}+abm_3(c,\alpha,\tilde{\beta})\otimes \bar m_3(\bar a,\bar b,\bar c\bar{\alpha}\bar{\beta})\,.
\end{align*}
Similarly, one can write down all $20$ Stasheff identities for the $10$ maps. 
Below we present a brief sketch of their solution, delegating the detailed derivation to Appendix~\ref{app:boring}. Some condensed notation is useful. Since we work at quartic order in the mixed sector, the source $\mathcal J$ in~\eqref{schematicJ} is built out of $\Delta \otimes \bar{\Delta}$, as it originates from chiral and anti-chiral vertices, each of which is expressed in terms of the $D$-function with a single reflex vertex. The latter coincides with the triangle containment function $D_1$:
\[
D_1(a,b,c;Z)
=\Delta_{-Z}(a,b,c)
=\Delta(a-Z,b-Z,c-Z)
=\Delta_0(a-Z,b-Z,c-Z)\,.
\]
Let us introduce the shorthand \([x,y,z]=\Delta_0(x,y,z)\). The alternation and AS-cocycle identities then read
\begin{equation}\label{eq:mix-cocycle}
 [x,y,z]=-[y,x,z]\,,\qquad [x,y,z]-[x,y,d]+[x,z,d]-[y,z,d]=0\,.
\end{equation}
In the AS frame, the vertices and Stasheff identities can be written in the integral representation
\begin{align}
 F_w(p,\bar p)&=\int d\mu_w\,d\bar\mu_w\,
       e^{\Phi_w+\bar\Phi_w}K_w(q,\bar q)\,,\label{eq:mix-transformA}
\end{align}
where $\Phi_w$ is a bilinear form in the vectors and $d\mu_w$ is an integration measure. A quartic vertex depends on $p=(p_0,\dots,p_4)$, whereas a five-input Stasheff identity involves one additional variable. Here, the word $w=w_1\cdots w_n$, with $w_i\in\{A,M\}$, specifies the
ordering of the algebra and module inputs. Accordingly, $\mathcal A$ and $\mathcal M$ denote the corresponding sets
of slot indices, including the paired output slot $0$.
Thus, extending $w$ by the type $w_0$ of the paired slot,
we have
\[
 \mathcal A=\{i\mid w_i=A\}\,,\qquad
 \mathcal M=\{i\mid w_i=M\}\,,\qquad
 \mathcal A\sqcup\mathcal M=\{0,\dots,n\}\,.
\]
Take \(q_0,\dots,q_n\) in one spinor plane and set \(q_{-1}=q_n\). The measure imposes the constraints
\[
 p_i=q_i-q_{i-1}\quad(i\in\mathcal A)\,,\qquad
 q_i=Y_i-q_{i-1}\quad(i\in\mathcal M)\,.
\]
Here, the algebra vectors are differences of adjacent points, while the variables $Y_i$ are Fourier dual to the module momenta $p_i$. The exponent $\Phi_w$ contains the phase $\sum_{i\in\mathcal M}Y_i\cdot p_i$. A solid step corresponds to an algebra slot with prescribed
difference $q_i-q_{i-1}=p_i$. 

We denote by $F_w(p,\bar p)$
the oscillator symbol of the corresponding structure map,
with the overall Klein operators suppressed, and by
$K_w(q,\bar q)$ its kernel in the AS frame. In particular,
for the mixed quartic vertices we write
\[
 K_w=
 \begin{cases}
 H_w & \text{for algebra-valued maps}\,,\\
 G_w & \text{for module-valued maps}\,.
 \end{cases}
\]
For example, $F_{\rm AAMM}$ is the symbol of
$M_4^{1,1}(\mathbf a_1,\mathbf a_2,\boldsymbol{\alpha}_1,\boldsymbol{\alpha}_2)$,
and its AS kernel is $H_{\rm AAMM}$.

The two examples of Stasheff identities below illustrate why the slot paired with the output plays a distinct role. In the diagrams that follow, a solid arrow indicates a fixed difference
\(p_i\), whereas a dashed segment corresponds to
a module slot with $q_i+q_{i-1}=Y_i$, where $Y_i$ is an
integration variable dual to the module momentum $p_i$
and contributes $Y_i\cdot p_i$ to the phase.
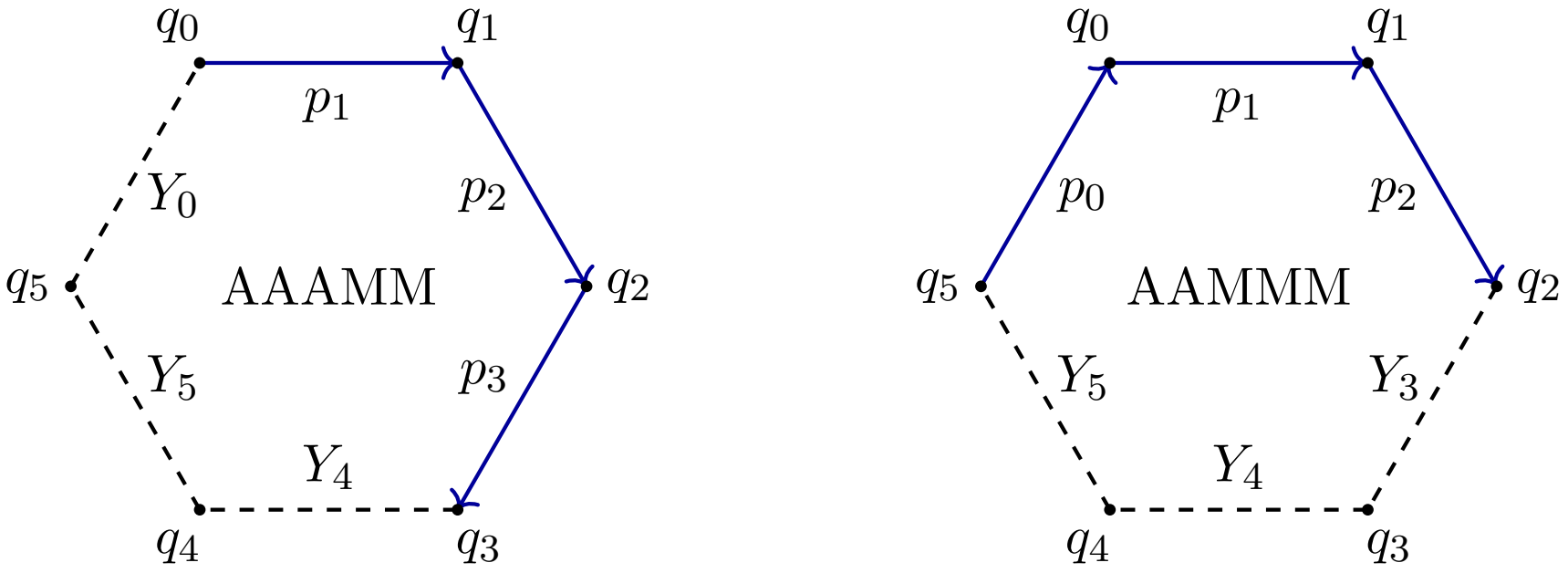
\begin{center}
\begin{tikzpicture}[font=\small]
 \foreach \h/\w/\n in {0/AAAMM/0,6.6/AAMMM/1}{
  \begin{scope}[shift={(\h,0)}]
   \foreach \i in {0,...,5}{
    \coordinate (P\i) at ({120-60*\i}:1.87);
    \node at ({120-60*\i}:2.18) {\(q_{\i}\)};
   }
   \node at (0,0) {\(\mathrm{\w}\)};
   \foreach \i/\j in {0/1,1/2}
     \draw[->,thick,blue!60!black] (P\i)--(P\j);
   \foreach \i/\j in {3/4,4/5}
     \draw[dashed,thick] (P\i)--(P\j);
   \node at (0,1.31) {\(p_1\)};
   \node at (1.13,.66) {\(p_2\)};
   \node at (0,-1.31) {\(Y_4\)};
   \node at (-1.13,-.66) {\(Y_5\)};
   \ifnum\n=0
     \draw[->,thick,blue!60!black] (P2)--(P3);
     \draw[dashed,thick] (P5)--(P0);
     \node at (1.13,-.66) {\(p_3\)};
     \node at (-1.13,.66) {\(Y_0\)};
   \else
     \draw[dashed,thick] (P2)--(P3);
     \draw[->,thick,blue!60!black] (P5)--(P0);
     \node at (1.13,-.66) {\(Y_3\)};
     \node at (-1.13,.66) {\(p_0\)};
   \fi
   \foreach \i in {0,...,5}{\fill (P\i) circle (1.2pt);}
  \end{scope}
 }
\end{tikzpicture}
\end{center}
When the arguments are
sums of two points, we write
\[
 ij=q_i+q_j\,,\qquad [ij,kl,mn]=\Delta_0(q_i+q_j,q_k+q_l,q_m+q_n)\,.
\]
The label \(ij\) inside a bracket is symmetric, whereas the contraction
\(p_{ij}\) is antisymmetric. With this notation, in the AS frame, the chiral vertex $AAM$, i.e., $m_3(a,b,\alpha)$, reads $-[03,13,23]$. For the two independent spinor planes, we set
\[
 U\odot V=U\bar V+V\bar U\,,\qquad Q(U)=U\bar U\,,\qquad
 Q(x,y,z)=Q([x,y,z])\,.
\]
The Stasheff identities (which at this stage serve as Stasheff equations to be solved) take the form
\[
 0=\int d\mu_w\,d\bar\mu_w\,e^{\Phi_w+\bar\Phi_w}
 \begin{cases}
 \mathcal J_w-(dH)_w & (0\in\mathcal M)\,,\\
 \mathcal J_w-(dG)_w+(\partial H)_w & (0\in\mathcal A)\,.
 \end{cases}
\]
Here, $d$ and $\partial$ originate from the AS differential. Because the AS differential acts on algebra arguments and a vertex or Stasheff identity may involve multiple algebra arguments separated by module ones, $d$ and $\pl$ generally split into several components depending on the word $w=w_1\cdots w_n$ over the alphabet $\{A,M\}$ specifying the input types.

The Stasheff equations exhibit a triangular hierarchy: some equations involve a single unknown vertex, while others involve two or three vertices and serve as compatibility conditions. For example, the simplest Stasheff equation in the AS frame is of type $AAAMM$ and features two cubic vertices in the source, of types $AAM$ and $AMM$. It reads
\begin{align}
    {\rm AAAMM}:& &d_xH_{\rm AAMM}&=\mathcal J_{\rm AAAMM}\,.
\end{align}
The source is readily computed to be
\begin{align}
    \mathcal J_{\rm AAAMM}&=-[05,15,45]\odot [14,24,34]+[05,15,25]\odot [45,24,34]\,.
\end{align}
We again refer to Appendix~\ref{app:boring} for further details, as the remaining sources are more involved. 

The key advantage of the AS frame is that solutions to the Stasheff equations can be found straightforwardly because the ansatz is always finite-dimensional: it involves only $D$-functions whose arguments are necessarily of the form $q_i+q_j$. One solution, referred to as $\mathbf{88}$ since it contains $88$ $\Delta\bar\Delta$-products in total, reads
\begin{align}
\begin{aligned}
    H_{\rm AAMM}&=[04,14,34]\odot[13,23,34]\,,\\
    G^{88}_{\rm AMMM}&=Q(02,12,23)-[02,12,23]\odot[03,12,23]-Q(02,12,34)\\*
 &\quad{}+[02,12,23]\odot[03,12,34]+[02,12,34]\odot[02,23,34]\,.
\end{aligned}
\end{align}
There is another solution, referred to as $\mathbf{76}$, which takes an even simpler form: it shares the same $H_{\rm AAMM}$ and has
\begin{align}
    G^{76}_{\rm AMMM}&=[02,12,23]\odot[03,23,34]\,.
\end{align}
The remaining vertices are more complicated; see Appendix~\ref{app:boring}. Both solutions enjoy numerous symmetries and relations. Moreover, they obey the \emph{single vertex principle}, i.e., all $10$ maps can be generated from a single one by simple operations. Note that although the algebra-valued vertices can be solved for first, not every such solution extends to a solution of the full system, because $H$ enters as a source for $G$. It is the module-valued vertices $G$ that are potentially problematic, as they contribute contact terms to the four-point correlator $\langle J_0J_0J_0J_0\rangle$ and, more generally, to all $\langle J_{s_1}J_{s_2}J_{s_3}J_{s_4}\rangle$. Modifying the locality properties of $G$ also affects $H$. One could also add a coboundary term to restore manifest local Lorentz invariance, but we refrain from doing so as it would only complicate the vertices. Aside from manifest local Lorentz invariance, both solutions satisfy all the guiding principles formulated in Section~\ref{sec:guidingprinciples}.

Most importantly for our purposes, we claim that every $\Delta\bar\Delta$-term in these solutions is free from the clone problem: for each summand, there exists at least one pair $(i_*j_*)$ of module inputs for which $p_{ij}$ and $\bar{p}_{ij}$ do not appear simultaneously in the exponent. To make this manifest at a glance, the following observation is useful.

\subsubsection*{Clone-free locality and $\boldsymbol{(ij)}$-locality}

Let us state a simple criterion that allows one to immediately identify the pairs $(ij)$ of module arguments in which a given vertex (or a term in a vertex) is local. Note that for algebra-valued vertices, the output slot is included in the list of module arguments. 

\paragraph{Cuts.} Consider a kernel $K_w(q,\bar{q})$. We focus on checking $(ij)$-locality in the $y$-plane. Place \(q_0,\dots,q_n\) in cyclic order around a circle; this circle encodes
only the cyclic ordering of the points, independently of their values as spinors.
Slot \(i\) corresponds to the \emph{step} from \(q_{i-1}\) to \(q_i\), with
\(q_{-1}=q_n\). Cut the circle across the two steps carrying the
module slots \(i<j\). This divides the points into two chains:
\[
 \underbrace{q_i,\dots,q_{j-1}}_{\text{from slot }i\text{ to slot }j}\,,
 \qquad
 \underbrace{q_j,\dots,q_n,q_0,\dots,q_{i-1}}_{\text{from slot }j\text{ back to slot }i}\,.
\]
For \(i=0\), the second chain ends at \(q_n\).
Recall that a label \(kl\) in a bracket $[ij,kl,mn]$ denotes the spinor sum \(q_k+q_l\). 
Represent it on the circle by a chord connecting \(q_k\) and \(q_l\).
We say that \(kl\) \emph{joins the two chains} if exactly one
of \(k,l\) belongs to \(\{i,\dots,j-1\}\).
For example, the three chords of \([02,04,34]\) represent the
three \emph{vertices} \(q_0+q_2\), \(q_0+q_4\), and \(q_3+q_4\) of the triangle
in spinor space (the chords on the circle themselves need not form a triangle).

\paragraph{Locality criterion.}
Suppose there are three module slots in total, counting slot zero when it is
a module slot; this covers all ten quartic maps and all twenty Stasheff identities.
In a single spinor plane, the exponential associated with a triangle is
independent of \(p_{ij}\) if and only if \emph{all three} labels
join the two chains. For a product of two triangles (one in each plane),
it is necessary and sufficient that \emph{at least one complete triangle}
satisfy this condition, since the two planes carry independent simplex variables.

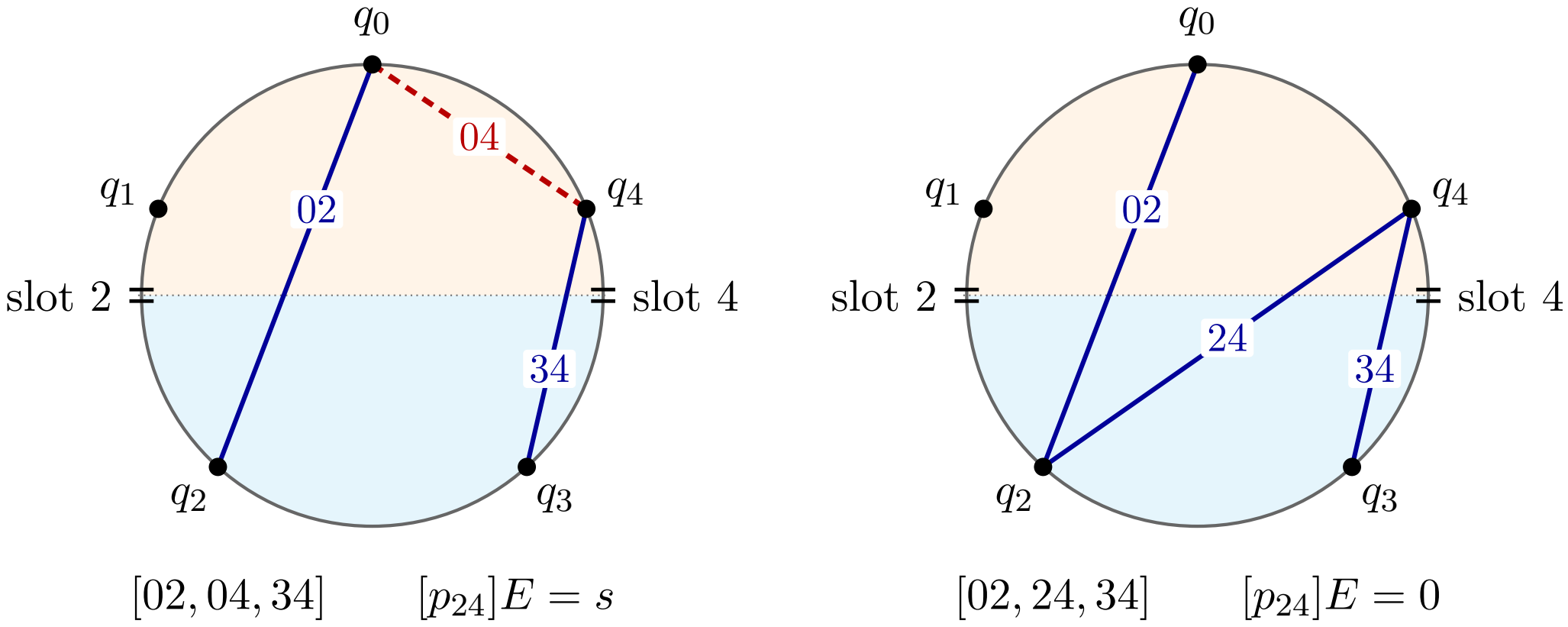
\begin{figure}[htbp]
\centering
\begin{tikzpicture}[font=\small,
  link/.style={line width=1.15pt,blue!60!black,line cap=round},
  wrong/.style={line width=1.35pt,red!72!black,densely dashed},
  tag/.style={fill=white,inner sep=1.5pt,rounded corners=1pt,font=\footnotesize},
  cutpoint/.style={circle,inner sep=0pt,minimum size=4.5pt,fill=black}]
 \foreach \dx/\pass in {0/0,7.15/1}{
  \begin{scope}[shift={(\dx,0)}]
   \fill[orange!9] (0:2) arc (0:180:2) -- cycle;
   \fill[cyan!9] (180:2) arc (180:360:2) -- cycle;
   \draw[black!60,thick] (0,0) circle (2);
   \draw[black!55,densely dotted] (-2.03,0)--(2.03,0);
   \foreach \x in {-2,2}{
    \draw[black,line width=.9pt] (\x-.105,-.05)--(\x+.105,-.05)
                                (\x-.105,.05)--(\x+.105,.05);
   }
   \node[left] at (-2.11,0) {slot \(2\)};
   \node[right] at (2.11,0) {slot \(4\)};
   \foreach \k/\angle in {0/90,1/158,2/228,3/312,4/22}{
    \coordinate (P\k) at (\angle:2);
    \node at (\angle:2.37) {\(q_{\k}\)};
   }
   \draw[link] (P0)--node[tag,pos=.36] {\(02\)} (P2);
   \draw[link] (P3)--node[tag,pos=.38] {\(34\)} (P4);
   \ifnum\pass=0
    \draw[wrong] (P0)--node[tag,text=red!72!black] {\(04\)} (P4);
    \node at (0,-2.62) {\([02,04,34]\qquad [p_{24}]E=s\)};
   \else
    \draw[link] (P2)--node[tag,pos=.50] {\(24\)} (P4);
    \node at (0,-2.62) {\([02,24,34]\qquad [p_{24}]E=0\)};
   \fi
   \foreach \k in {0,1,2,3,4}{\node[cutpoint] at (P\k) {};}
  \end{scope}
 }
\end{tikzpicture}
\caption{Testing locality in \((24)\) for \(AMAM\).
The double marks cut the boundary into two arcs. A solid chord
has one end on each arc. The dashed chord \(04\) has both ends
on the upper arc. Replacing it by \(24\) removes the only
contribution to the coefficient of \(p_{24}\).}
\label{fig:as-locality-cut}
\end{figure}

\paragraph{Example.}
The first term of \(H_{\rm AMAM}\) is
\(-[02,04,34]\odot[02,24,34]\). Here, the module inputs occupy slots
\(2\) and \(4\). Cutting the steps \(q_1\to q_2\) and \(q_3\to q_4\)
yields the two chains \((q_2,q_3)\) and \((q_4,q_0,q_1)\).
Figure~\ref{fig:as-locality-cut} illustrates the two triangles.
On the left, \(02\) and \(34\) join the two chains, whereas both endpoints
of \(04\) belong to the second chain. One finds that its barycentric weight is \(s\),
so the exponent contains \(s\,p_{24}\).\footnote{Specifically, one uses the barycentric representation~\eqref{eq:hmD-triangle-barycentric} for the $\Delta$-function with weights $(1-s-t,s,t)$, where \(s,t\geq0\) and
\(s+t\leq1\). Writing \([p_{ij}]E\) for the coefficient of \(p_{ij}\) in the exponent, $(ij)$-locality means that $[p_{ij}]E=0$.} On the right, \(24\)
stands for \(q_2+q_4\), which joins the two chains just as \(02\) and
\(34\) do, so the coefficient vanishes. Notably, the label \(24\) itself
can appear inside the very triangle that eliminates the contraction
\(p_{24}\). In the first ordered term of the $\odot$-product, the barred triangle removes
\(\bar p_{24}\), while in the swapped term, the unbarred triangle
removes \(p_{24}\).

\paragraph{Geometric explanation.}
Shift all points on the first chain by a spinor \(a\) and all
points on the second chain by \(-a\). Each prescribed algebra difference
remains unchanged, since the cuts were made across module slots. The two
module sums \(Y_i=q_{i-1}+q_i\) and \(Y_j=q_{j-1}+q_j\) are
likewise invariant. Only the dual variable of the third module shifts, by
\(2a\) or \(-2a\). A sum \(q_k+q_l\) is invariant under this shift
precisely when its endpoints lie on different chains.

Thus, if all three chords join the two chains, the triangle is independent
of the third dual variable. Its Fourier integral then imposes a delta-function constraint
on \(Y_i-Y_j\) involving only the remaining momenta. To see why this prevents a contraction, write
\[
 X\cdot p_i+Y\cdot p_j=Y\cdot(p_i+p_j)+(X-Y)\cdot p_i\,,
 \qquad X=Y_i\,,\quad Y=Y_j\,.
\]
Once \(X-Y\) is fixed, the remaining integration variable couples only to \(p_i+p_j\), so
\(p_i\) and \(p_j\) cannot contract with each other in the
exponential.

\section{Contact terms}
\label{sec:contact}
Let us summarize the results obtained so far, most of which can be found in Appendix \ref{app:boring} with the tip of the iceberg in the main text above. We have found the complete mixed quartic vertex $M^{1,1}_4$, which has $10$ structure maps when unpacked. The vertex obeys all the guiding principles (apart from manifest Lorentz invariance). Most importantly, it is clone-free, i.e., we have solved the \emph{clone problem}. This means that the redefinition freedom is fixed and we have found an actual vertex: one and the same interaction is not represented by infinitely many clones with growing number of derivatives that can potentially yield an infinite coefficient for a physical observable. Since the redefinition freedom is fixed and all vertices are represented as integrals over compact domains, the coefficient of each independent vertex is well-defined. 

Now it is time to address the \emph{physical nonlocality} problem. The idea is to check the contribution of the just found vertex to correlation functions. This is the first principle check since the equations of motion/Lagrangian is just a gadget to generate amplitudes/correlators in the first approximation.

\subsection{Finiteness of contact contributions}
\label{sec:contacts}

First, let us note that the FDA and Noether perturbative orders are counted slightly differently. Within the Noether procedure, the expansion parameter is simply the order in the fields, whereas within the FDA approach each vertex can contribute to $2$ or $3$ orders simultaneously. Suppose $\Omega$, $C=0$ represents the $(A)dS_4$ background. Expanding the equations around this background via $\omega \rightarrow \Omega+\omega$, we find at order $n$ the following vertices that contribute as contact terms to $(n+1)$-point correlators:
\begin{align}
\begin{aligned}
    &\mathcal{V}(\Omega,\Omega,C^n)\,, &&
    \mathcal{V}(\Omega,\omega,C^{n-1})\,,&&
    \mathcal{V}(\omega,\omega,C^{n-2})\,, \\
    &\mathcal{U}(\Omega,C^{n})\,,  &&\mathcal{U}(\omega,C^{n-1})\,.
\end{aligned}
\end{align}
In particular, four-point correlators receive contributions from
\begin{align}
\begin{aligned}
    &\mathcal{V}(\Omega,\Omega,C^3)\,, &&
    \mathcal{V}(\Omega,\omega,C^2)\,,&&
    \mathcal{V}(\omega,\omega,C)\,, \\
    &\mathcal{U}(\Omega,C^{3})\,,  &&\mathcal{U}(\omega,C^{2})\,.
\end{aligned}
\end{align}
Since we are working with field equations rather than an action and the equations are subject to the Noether identities, the full system is overdetermined, so that a given correlator can be extracted in more than one way. It serves as a nontrivial consistency check that all such prescriptions yield the same correlator. 

Within the FDA approach, each physical field is accompanied by infinitely many auxiliary fields whose near-boundary behavior can also be used to extract correlators. As pointed out in \cite{Giombi:2009wh}, a correlator involving a spin-$s$ leg can be computed either directly from the Fronsdal field $\Phi_s$, which resides in $\omega$, or from the near-boundary behavior of its Weyl tensor $W_s$, which resides in $C$. Consequently, all four-point functions can be extracted once a well-defined vertex $\mathcal{U}(\Omega,C^{3})$ is available,\footnote{Recall that the cubic vertex $\mathcal{U}(\omega,C^{2})$ consists purely of (anti-)chiral components, which are local.} which is the focus of the present paper. Nevertheless, our formalism is efficient enough to solve for quintic vertices as well; see Appendix~\ref{app:Quintic} for $\mathcal{V}(\omega,\omega,C^3)$.

The simplest four-point correlator is $\langle J_0J_0J_0J_0\rangle$ for $J_0=\phi^2$. This correlator was analyzed via holographic reconstruction in \cite{Bekaert:2015tva} with the discouraging conclusion that the required bulk quartic vertex must be too nonlocal. If true, this would imply that the Noether procedure cannot be applied, leaving no standard field-theoretic tools to construct a higher-spin theory. Therefore, the crucial test is whether $\mathcal{U}(\Omega,C^{3})$ yields a well-defined contribution to the contact part of the four-point correlator, which is what we are going to verify. 

\paragraph{Scalar field equations with a source.} The simplest test of \emph{physical locality} is to compute the contact contribution to a four-point function in which one of the external legs is the scalar field $\Phi=C(y=0,\bry=0|x)$. As we will see, it is easier to keep the remaining spins arbitrary and work directly with the master fields $\omega$ and $C$ entering the source as a whole. 

As is well known, the Klein--Gordon equation is encoded in the lowest components of the linearized equation $dC=\UU(\Omega,C)$. Letting $P=e^{AA'} P_{AA'}(y,\bry|x)$ denote the full source,
\begin{align}
   dC=\UU(\Omega,C)+ e^{AA'}P_{AA'}\,,
\end{align}
one readily finds that
\begin{equation}\label{eq:sourced-kg-spinor}
 (\nabla^{AA'}\nabla_{AA'}-4)\Phi
=\nabla^{AA'}P^{(0)}_{AA'}+T_{\rm tr}\,,
\end{equation}
where only two components of the source are needed:
\[
 P^{(0)}_{AA'}=P_{AA'}\big|_{y=\bry=0}\,,\qquad
 T_{\rm tr}=\partial^A\bar\partial^B P_{AB}\big|_{y=\bry=0}\,.
\]

\paragraph{AdS background.} We identify primed and unprimed spinors along the Euclidean boundary.
In the Poincar\'e patch with unit AdS radius, we take
\[
 e^{AB}=\frac{dx^{AB}+i\epsilon^{AB}dz}{2z}\,,\qquad
 \omega^{AB}=-i e^{(AB)}\,,\qquad \bar\omega^{AB}=i e^{(AB)}\,,\qquad
 ds^2=-2e^{AB}e_{AB}\,.
\]
In particular, \(e^{(AB)}=dx^{AB}/(2z)\). The full background connection
can then be written in the vierbein basis as
\[
 \Omega=e^{AB}\left(\tfrac12 y_A\bar y_B
                  -\tfrac i4 y_Ay_B+\tfrac i4\bar y_A\bar y_B\right)\,.
\]

\paragraph{Kinematics.} We choose to work in the hybrid $3+1$ momentum--position representation, where the boundary coordinates are Fourier transformed while the radial coordinate $z$ is retained. The main advantage is that bulk integrals reduce to one-dimensional integrals over $z$. Accordingly, bulk points are labeled by $(\mathbf k_i,z)$ and boundary insertions by their $3d$ boundary momenta $\mathbf k_i$. It is convenient to introduce the AdS/CFT analogue of spinor-helicity variables \cite{Maldacena:2011nz}. Each $3d$ momentum $\mathbf k$ is represented by a symmetric bispinor $k^{AB}=k^{BA}$. For a real Euclidean momentum $k^{AB}$, we uplift it to a $4d$ null momentum via
\begin{align}
     k^{AB}+E\epsilon^{AB}=k^A\bar k^{B}\,, && \bar k^B=(k_{B})^*\,,
\end{align}
which implies, as usual for massless $4d$ momenta, that it factorizes as $k_i^A\bar k_i^{B}$. Here, \(E=|\mathbf k|>0\) and \(-\tfrac12 k^{AB}k_{AB}=E^2\).

For an $n$-point process ($n=4$), we introduce \(E_i=|\mathbf k_i|>0\), \(E_T=\sum_{i=1}^4 E_i\), and
\(q_{ij}=|\mathbf k_i+\mathbf k_j|\). Throughout this section, \(q_{ij}\)
denotes the magnitude of a momentum sum. We assume \(\sum_{i=1}^4\mathbf k_i=0\) and
\(q_{ij}>0\) and define
\[
 k_i^A\bar k_i^{B}=k_i^{AB}+E_i\epsilon^{AB}\,,\qquad
 \bar k_i^B=(k_{iB})^*\,,\qquad w_i^A=e^{i\theta_i}k_i^A\,.
\]
Here \(k_i^{AB}\) is the symmetric boundary momentum, satisfying
\(-\tfrac12 k_i^{AB}k_{iAB}=E_i^2\). 

\paragraph{Boundary-to-bulk propagator.} Higher-spin propagators have been extensively discussed in the literature \cite{Mikhailov:2002bp,Giombi:2009wh,Giombi:2010vg,Colombo:2012jx,Didenko:2012tv,Bekaert:2014cea}. The boundary-to-bulk propagator in the hybrid $3+1$ representation was derived in \cite{VanDongen} and reads
\begin{equation}\label{eq:ads-zero-form-plane-waveA}
 C_{\rm AdS}(x,z;y,\bar y)
 =z\exp\!\left[-ik_mx^m-kz+i(y\cdot \bar y)
       +\sqrt{z}\bigl(\alpha (k\cdot y)+\beta (\bar k\cdot \bar y)\bigr)\right]\,,
\end{equation}
where $\alpha\beta=i$; for instance, one may set $\alpha=\beta=\sqrt{i}$. It is also instructive to introduce an auxiliary parameter $a$:
\begin{equation}\label{eq:ads-zero-form-plane-waveB}
 C_{\rm AdS}(x,z;y,\bar y)
 =z\exp\!\left[-ik_mx^m-kz+ia (y\cdot \bar y)
       +\sqrt{z}\bigl(\alpha (k\cdot y)+\beta (\bar k\cdot \bar y)\bigr)\right]\,.
\end{equation}
Gaussians in the star-product algebra need not have a well-defined product, so the term $i(y\cdot \bar y)$ in the exponent requires care. Setting $f(a)=\exp(ia\, y\cdot\bar y)$, the star-product yields
\begin{equation}\label{eq:ads-gaussian-star-product}
 f(a)\star f(b)
 =\frac{1}{(1+ab)^2}\exp\!\left[i\,\frac{a+b}{1+ab}\,(y\cdot\bar y)\right]\,.
\end{equation} 
For $a=1$, the Gaussian acts as a projector, $f(1)\star f(1)\sim f(1)$, whereas $f(1)\star f(-1)=\infty$. The full vertex evaluated on the propagators corresponds to $a=1$, and we are not permitted to regularize the integrals over the compact domains entering the vertex.\footnote{This remark is prompted by the fact that at three-point level the kinematics is highly restrictive, so one can in principle take the ill-defined vertex of \cite{Vasiliev:1988sa} and employ regularizations of the radial $z$-integral that simultaneously cut off the compact domain. Such a combined regularization can produce finite answers for cubic correlators (owing to the restrictive three-point kinematics) even though the underlying vertices suffer from the clone problem and have divergent coefficients in any basis; see \cite{Giombi:2009wh,Giombi:2010vg}. From a field-theoretic standpoint, the integrals over the compact domains fix the coupling constants.}

In practice, the $d^3x$ integration simply enforces total $3d$-momentum conservation. Therefore, the contact contribution is evaluated on
\begin{equation}\label{eq:ads-zero-form-plane-waveC}
 C_\alpha(x,z;y,\bar y)
 =z\exp\!\left[-E_\alpha z+i (y\cdot \bar y)
       +\sqrt{z}\bigl(\alpha (k_\alpha \cdot y)+\beta (\bar k_\alpha\cdot \bar y)\bigr)\right]\,.
\end{equation}
Here, the index $\alpha$ labels the external fields (momenta) entering the vertex. To avoid any confusion between the momentum bispinor $k^{AB}$, its magnitude $k=|k|$, and the spinors $k^A$, $\brk^{A'}$, we denote the energy by $E_\alpha=|k_\alpha|$. 

The master field $C$ encapsulates propagators for all spins---more precisely, for all helicities. The ``physical'' fields inside $C$ are $C(y,\bry=0|x)$ and $C(y=0,\bry|x)$, which serve as generating functions for the (anti-)self-dual Weyl spin-tensors $W_{A_1\dots A_{2s}}$ and $\bar{W}_{A'_1\dots A'_{2s}}$. In addition to these physical fields, the master field $C$ contains their spacetime derivatives, which appear accompanied by powers of $y^A\bry^{A'}\nabla_{AA'}$, as follows from the free equations. To project $C$ onto a definite helicity, one introduces the phase-rotated spinors $w_i^A=e^{i\theta_i}k_i^A$ and
$\bar w_i^{A'}=e^{-i\theta_i}\bar k_i^{A'}$, which factorize the same momentum ($w_i^A\bar w_i^{A'}=k_i^A\bar k_i^{A'}$, $\bar w_i^B=(w_{iB})^*$) while allowing us to keep track of helicities. The component of helicity $h_i$ is then isolated via the Fourier projection
\[
 C_i^{(h_i)}=\int_0^{2\pi}\frac{d\theta_i}{2\pi}\,
 e^{-2ih_i\theta_i}C_i\,.
\]
Accordingly, the boundary-to-bulk propagator takes the form
\begin{align}
C_i=z\exp\!\left[-E_i z+i(y\cdot\bar y)
+\sqrt z\bigl(w_i\cdot y+i\bar w_i\cdot\bar y\bigr)\right]\,.
\end{align}
The same master field $C$ also contains the Dirichlet boundary-to-bulk propagator for the scalar $\Phi$, namely $\Phi=z\exp[-kz]$. The Dirichlet and Neumann propagators differ only by a factor of $k$, which has no bearing on the convergence of the radial $z$-integral.

\subsubsection*{Contact diagram}

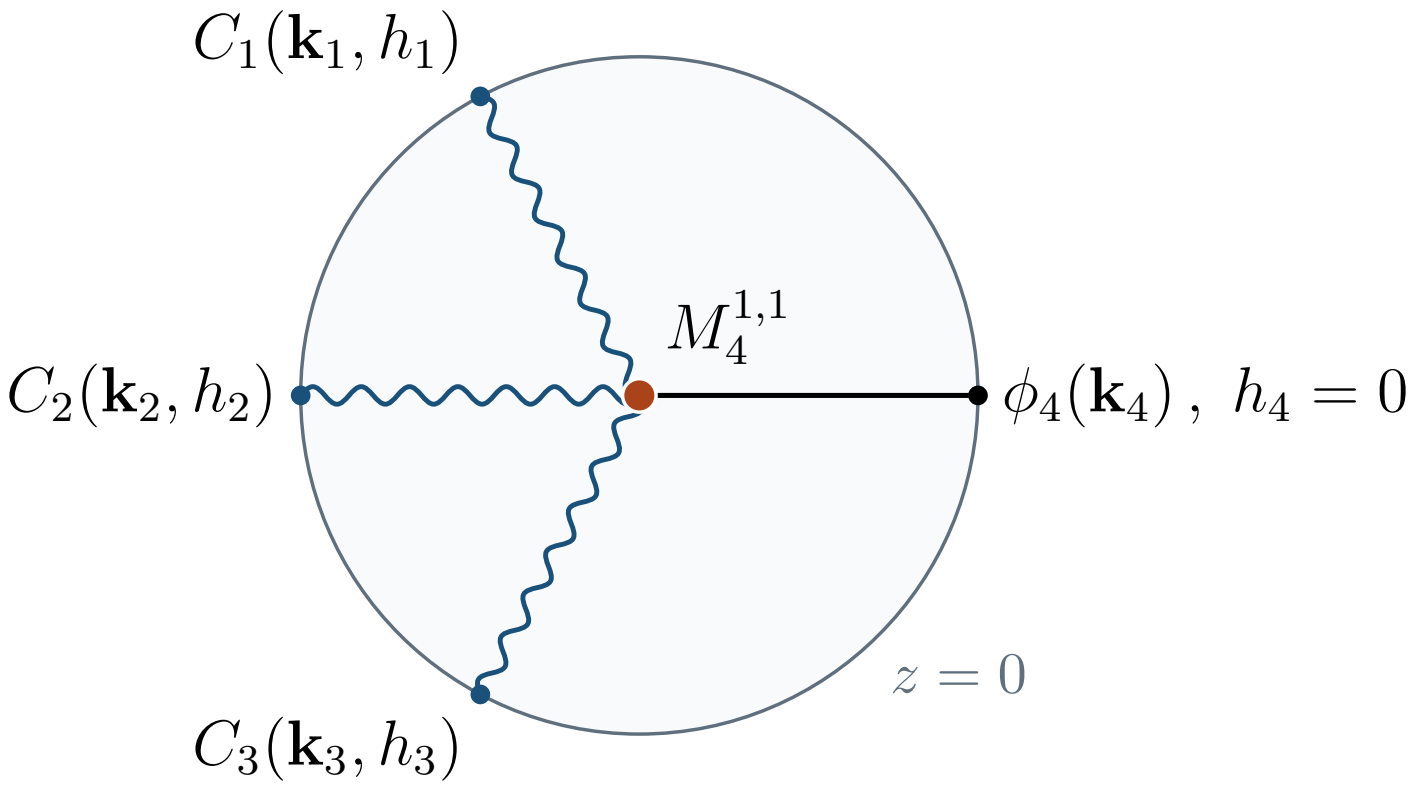
\begin{figure}[htbp]
\centering
\begin{tikzpicture}[x=1cm,y=1cm,line cap=round,line join=round,
                    every node/.style={inner sep=2pt}]
  \definecolor{waveink}{RGB}{25,81,123}
  \definecolor{rimink}{RGB}{96,111,125}
  \definecolor{vertexink}{RGB}{171,67,26}
  \draw[draw=rimink,fill=waveink!3,line width=.65pt] (0,0) circle (2.24);
  \node[anchor=north west,text=rimink,font=\small] at (-46:2.28) {$z=0$};

  \foreach \j/\ang/\where in {1/118/south east,2/180/east,3/242/north east}{
    \begin{scope}[rotate=\ang]
      \draw[waveink,line width=.92pt] (0,0)
        foreach \period in {1,...,7} {
          sin ++(.08,.058) cos ++(.08,-.058)
          sin ++(.08,-.058) cos ++(.08,.058)
        };
    \end{scope}
    \fill[waveink] (\ang:2.24) circle (1.85pt);
    \node[anchor=\where] at (\ang:2.32) {$C_{\j}(\mathbf{k}_{\j},h_{\j})$};
  }

  \draw[black,line width=.95pt] (0,0) -- (2.24,0);
  \fill[black] (2.24,0) circle (1.85pt);
  \node[anchor=west] at (2.32,0) {$\phi_4(\mathbf{k}_4)\,,\; h_4=0$};

  \filldraw[fill=vertexink,draw=white,line width=.65pt] (0,0) circle (3.15pt);
  \node[anchor=south west] at (.09,.13) {$M_4^{1,1}$};
\end{tikzpicture}
\caption{The ordered quartic contact contribution.
The three wavy legs carry the master fields \(\mathcal C_i=C_i k\)
projected onto helicities \(h_i\). The bulk vertex sums the four
positions of the AdS background \(\Omega\) at fixed order \(1,2,3\).
The solid leg pairs the resulting Klein--Gordon source with
\(\phi_4=ze^{-|\mathbf k_4|z}\). All boundary momenta are incoming,
\(\mathbf k_1+\mathbf k_2+\mathbf k_3+\mathbf k_4=0\).}
\label{fig:rad76-witten}
\end{figure}

We now compute the Witten diagram shown in Figure~\ref{fig:rad76-witten}, which represents the contribution of the source $\UU(\Omega,C_1k,C_2k,C_3k)$ to the Klein--Gordon equation~\eqref{eq:sourced-kg-spinor} for $\Phi$. Specifically, we integrate this source against the boundary-to-bulk propagator for $\Phi$. Several technical points are worth noting: (a) since the mixed vertices are constructed for the crossed-product algebra $\hsdouble$ (with Klein operators), the actual module inputs are $\mathcal C_i=C_i k$; (b) since we do not impose manifest local Lorentz invariance, the vertices must be evaluated on the full background connection $\Omega$; and (c) one can take advantage of the $A_\infty$-algebra structure and assume that the bulk theory carries color (i.e., all matter fields are matrix-valued), which in practice allows us to keep the ordering of the plane waves $C_{1,2,3}$ fixed without summing over permutations.

Next, we extract the complete source in a compact form. It is convenient not to project onto specific helicities too early. Define the ordered source by
\begin{equation}\label{rad76:ordered}
 e^{AB}P_{AB}\bar k
 =\sum_{j=0}^3 M_4^{1,1}(\mathcal C_1,\dots,\mathcal C_j,
                         \Omega,\mathcal C_{j+1},\dots,\mathcal C_3)\,.
\end{equation}
Commuting the external Klein operators to the right leaves \(C_1,\pi C_2,C_3\)
together with the overall factor \(k^3 k\bar k=\bar k\). The insertion after
\(j\) module inputs is consequently
\[
 \frac{(-1)^j}{2}y_A\bar y_B-\frac i4 y_Ay_B+\frac i4\bar y_A\bar y_B\,.
\]
In particular, all four insertions of the spin connections in either plane carry the same sign. 
For the remainder of this calculation, we label the three module inputs
\(1,2,3\) independently of the position of the algebra argument.

One part of the source in~\eqref{eq:sourced-kg-spinor} enters via the divergence $\nabla^{AA'}P^{(0)}_{AA'}$, which is tedious to evaluate directly. Instead, using
\(\nabla^{AB}\phi_4=(izk_4^A\bar k_4^B-i\epsilon^{AB})\phi_4\),
we integrate by parts to transfer the derivative onto the fourth leg. Up to suppressed
couplings, external normalizations, and the momentum-conserving delta function, the ordered
contact integral reads
\begin{align}
 \mathcal I(\delta,R_{\rm IR})&=[\mathcal B(z)]_\delta^{R_{\rm IR}}+
               \int_\delta^{R_{\rm IR}}\mathcal K(z)\,dz\,,\qquad
 \mathcal B(z)=\frac{i e^{-E_4z}}{2z^2}\epsilon^{AB}P^{(0)}_{AB}\,,
 \notag\\
 \mathcal K(z)&=\frac{e^{-E_4z}}{2z^3}
 \left[(izk_4^A\bar k_4^B-i\epsilon^{AB})P^{(0)}_{AB}-T_{\rm tr}\right]\,.
 \label{rad76:density}
\end{align}
Only the vierbein contributes to the boundary term \(\mathcal B\), specifically through its $dz\,\epsilon^{AA'}$ component. We must carefully analyze the behavior of both the bulk integral and the boundary term near $z=0$. To this end, we introduce a UV cutoff $\delta$. In principle, an IR cutoff $R_{\rm IR}$ might also be required, but here the integral converges at infinity and we may set $R_{\rm IR}=\infty$. In what follows, we focus on the $\mathbf{76}$ solution, as it is simpler.  

\subsubsection*{Contact diagram: results}

The boundary term carries one extra factor of $z$. If
\(\mathcal K_\epsilon\) denotes the piece multiplying
\(-i\epsilon^{AB}\) in the integrand density, then
$\mathcal B(z)=-z\mathcal K_\epsilon(z)$, so the boundary term vanishes as long as the bulk contribution is integrable at $z=0$, which is indeed the case. Accordingly, we disregard the boundary term from now on.

The integrand $\mathcal K(z)$ could potentially be singular at $z=0$. Naively, one might expect a $1/z$ singularity, which turns out to be absent. However, a $1/z$ singularity does appear if the background connection $\Omega$ is split into the vierbein $e$ and the spin connections $\omega$ and their contributions are evaluated separately. One can verify that most $\Delta\bar\Delta$-terms in the vertices exhibit no $1/z$ divergence even for $e$ and $\omega$ individually, while for the remaining terms the $1/z$ poles cancel once the full background $\Omega$ is combined. 

Next, the integrand still exhibits a singularity at $z=0$, but it is integrable, behaving as
\[
 \mathcal K_{76}(z;\boldsymbol\theta)=\log(z_*/z)+O(1)\,,
\]
where $\boldsymbol\theta$ denotes the set of phases $\theta_i$. Consequently, every $\Delta\bar\Delta$-term in the vertices yields a finite contribution to the contact diagram, confirming that the vertices are well defined. 

We could stop at this point, yet it is instructive to extract the explicit contact contribution to the scalar four-point function $\langle J_0J_0J_0J_0 \rangle$, where further cancellations take place. The module-valued vertices contain \(2+12+12+2=28\) products of triangle indicators.
For a fixed ordering of the three incoming scalars, twenty of these products cancel in ten pairs, leaving eight surviving terms to be evaluated. These cancellations are particularly transparent in the AS frame (see Appendix~\ref{app:contact} for further details). Furthermore, we sum over cyclic permutations of the four external scalars, as required if the theory admits an action. Restricting to cyclic permutations implies that the dual CFT carries additional global symmetry indices $i,j$ on the higher-spin currents $J\fud{i}{j; a_1\dots a_s}$, e.g., of $U(M)$. 

\paragraph{Explicit four-scalar contact term.} Initially, the contact term involves a $4$-dimensional integral over the compact domain, a radial integral over $z$, and three $d\theta_i$ integrals projecting onto the scalar components by averaging over the phases. This entire integral can be reduced to a two-dimensional one. While any higher-spin invariant observable should ultimately admit a compact expression, the contact contribution alone does not constitute the full four-point function (which was determined in \cite{Anninos:2017eib} and recently analyzed in \cite{DeLee}), so one should not expect it to be overly simple.   

Set \(\sum_i\mathbf k_i=0\) and suppress the coupling constants, external
normalizations, and the momentum-conserving delta function. Define \(E=\sum_i E_i\),
\(\chi_{ij}=(E_i+E_j)^2-|\mathbf k_i+\mathbf k_j|^2\),
\(X=2(E_2+E_3)-E\), \(Y=2(E_2+E_4)-E\), and \(C=E-2E_3\). Choose \(c\in\mathbb C\)
with nonnegative imaginary part satisfying
\[
 |c|^2=4E_1E_2-\chi_{12}\,,\qquad
 \sqrt{\chi_{23}\chi_{13}}\,\operatorname{Re}c
 =E_3\chi_{12}-E_1\chi_{23}-E_2\chi_{13}\,.
\]
Here \(\bar c\) denotes complex conjugation, and we set \(c=|c|\) when \(\chi_{23}\chi_{13}=0\). For \(0<t<1\),
\(\zeta=e^{i\varphi}\), and real auxiliary variables \(\xi,\eta\), define
\(\rho=1+\xi+(1+t)\eta\), \(f=1+\xi+(1-t)\eta\),
\(g=(1+t)(2t\eta-\xi)-t^2\xi\eta\), and the quadratic polynomial in \(r\)
\begin{align*}
 R(r)&=\rho E+(1-t)(1-r)X+trY-(1-t)C\eta
       +\sqrt{\chi_{23}}\big[(1-t)\zeta+\rho(1-r)/\zeta\big]\,,\\
 P(r)&=R(r)^2+4tr\big[\sqrt{\chi_{13}}-(1-r)\bar c/\zeta\big]
                       \big[\rho\sqrt{\chi_{13}}-(1-t)c\zeta\big]\,.
\end{align*}
Write \(s_j=\sqrt{P(j)}\) for \(j=0,1\), \(a=[r^2]P(r)\), and
\(T(a,b)=a^{-1/2}\log[(b+\sqrt a)/(b-\sqrt a)]\), with \(T(0,b)=2/b\),
using principal branches for the square roots and the logarithm. Square brackets
extract the indicated Taylor coefficient at the origin, so \([\xi\eta]=\partial_\xi\partial_\eta|_{\xi=\eta=0}\). Then
\begin{align}
 \mathcal I_{\rm cyc}
 &=\tfrac12\sum_{\rm cyc}\big(\mathcal J_{1234}+\mathcal J_{3214}\big)\,,
 \label{eq:ct76-main}\\
 \mathcal J_{1234}
 &=\int_0^1dt\int_0^{2\pi}\frac{d\varphi}{2\pi}\,
 \operatorname{Re}[\xi\eta]\left\{
 f\,T(a,s_0+s_1)+g\,T\big(P(-t),(1+t)s_0+t s_1\big)\right\}\,.\notag
\end{align}
Here, a subscript specifies the ordering of the four external momenta in the same integrand, and
the sum runs over the four cyclic shifts of \(1234\) with unit weights.

To improve the conformal covariance properties of this contact contribution, one should employ a manifestly locally Lorentz-invariant form of the quartic interactions. As this expression is somewhat more involved, we do not present it explicitly here; instead, we simply state the final result for the four-scalar contact term. Set \(E=\sum_i E_i\), \(p=|\mathbf k_1+\mathbf k_2|\),
\(q=|\mathbf k_2+\mathbf k_3|\), \(r=|\mathbf k_1+\mathbf k_3|\), and
\(H=\sqrt{p^2+q^2+2(E_1E_3+E_2E_4)}\), and define
\[
 s=E_2+E_3\,,\qquad u=E_1+E_4\,,\qquad m=(E_2-E_3)/q\,,\qquad n=(E_1-E_4)/q\,.
\]
Let \(\mathcal P_{13}\) exchange the kinematic data of legs \(1\) and \(3\) everywhere
in its argument. Summing over the four cyclic placements at fixed trace yields
\begin{equation}\label{eq:both-real}
 \mathcal I^{\rm cyc}_{\text{Lorentz}}
 =\frac4r\operatorname{arctanh}\frac{r}{E+H}-\frac1H
 -(1+\mathcal P_{13})\left[\frac{1+mn}{2q}+2\mathcal R_{1234}\right]\,.
\end{equation}
At \(r=0\), the first term reduces to \(4/(E+H)\). Both adjacent-channel poles
are manifest, while the remainder is given by the same real integral. With \(X=s-u\) and \(Y=q(m-n)\), define
\begin{align*}
 2\ell(a)&=4q^2(1-mn)+(4p^2-X^2-Y^2)(1-a)\,,\\
 f(a,b)&=\big[4q^2a+(1-a)(E^2-aX^2)+2\ell(a)b+Y^2 b^2\big]^{-1/2}\,.
\end{align*}
For \(0\le a,v\le1\), set \(h=1-(1-a)v^2\), \(x=a/h\), and \(b=x-a\). Then
\begin{equation}\label{eq:both-square}
 \mathcal R_{1234}=\int_0^1\!\!\int_0^1
 \frac{da\,dv}{h}\,\big[c_0 f+c_1 x f_b+c_2 x^2 f_{bb}\big]\,,
\end{equation}
where
\[
 c_0=a+\tfrac14-(\tfrac54-a)v^2\,,\qquad
 c_1=av^2-v-2a-1\,,\qquad c_2=(4a^2-2a-1)v^2\,.
\]
Here, the partial derivatives \(f_b=-(\ell+Y^2 b)f^3\) and \(f_{bb}=3(\ell+Y^2 b)^2 f^5-Y^2 f^3\)
are evaluated at fixed \(a\) prior to substituting \(b=x-a\).

\subsection{Other approaches}
\label{sec:}
Having obtained the main results of this paper, we are now in a position to compare them with the existing literature. We begin by reviewing the current status of the relevant approaches. 

\paragraph{Reconstruction arguments.} The main idea of holographic reconstruction is to determine the bulk interactions directly from CFT correlators \cite{Diaz:2006nm,Bekaert:2015tva}. In practice, one writes down the most general ansatz for the interaction vertices, computes the corresponding Witten diagrams, and fixes the coupling coefficients so that the expected CFT correlators are reproduced. This poses no difficulty at the three-point level, since there are only finitely many free coefficients in the ansatz once the external legs are fixed. Naturally, one must choose a basis of independent interactions by modding out field redefinitions, in which case the \emph{clone problem} is absent. 

In principle, one could retain infinitely many clones, e.g., $a_k \phi (\nabla^k \phi)^2$ instead of a single $a_0 \phi^3$ vertex; matching the CFT correlator then fixes only an appropriately weighted sum of the couplings $a_k$. Unless there are compelling reasons to keep clones (such as achieving a simpler form of the interactions based on symmetry principles), they should be avoided. 

At the quartic level, the simplest four-point function $\langle J_0J_0J_0J_0\rangle$ was reconstructed in \cite{Bekaert:2015tva}, leading to the conclusion that the required quartic vertex is too nonlocal \cite{Sleight:2017pcz}. More precisely, the sum over exchange diagrams yields $2\langle J_0J_0J_0J_0\rangle$, so the quartic contact vertex must contribute $-\langle J_0J_0J_0J_0\rangle$, rendering it as nonlocal as the exchanges themselves. At quartic order, the basis of interactions is a doubly infinite sum unbounded in derivatives. A crucial assumption (labeled A1 and A2 in \cite{Sleight:2017pcz}) underlying this conclusion was that neither the sum over derivatives nor the sum over spins can generate exchange-type singularities in crossed channels. 

These conclusions were challenged in \cite{Neiman:2023orj}, where it was shown that for suitable choices of cubic vertices, the sum over double-trace operators does generate singularities in crossed channels. Roughly speaking, the ambiguity in the choice of cubic interactions can produce a contribution in a crossed channel that mimics an exchange in that same channel. Consequently, the crossed-channel double-trace contributions cancel precisely the extraneous single-trace singularity responsible for the factor-of-two discrepancy. This mechanism was also noted in \cite{Ponomarev:2017qab}; see also \cite{Jain:2023juk}.

Note that the reconstruction of $\langle J_0J_0J_0J_0\rangle$ relied on a specific basis of cubic interactions to evaluate the exchange diagrams. A key subtlety is that different cubic bases yield the same pole parts for the exchanges, but different contact pieces. Therefore, the choice of cubic interactions directly affects the quartic contact vertex, which governs the double-trace part of the correlators. Because there is an infinite sum over exchanged spins, it is difficult to ensure that the change in the quartic vertex induced by a cubic field redefinition is always benign. A more definitive analysis would retain an arbitrary cubic field redefinition when deriving the quartic vertex and determine its net effect after summing over spins. 

Overall, the various reconstruction results are mutually consistent, and the (non)locality of the quartic vertex depends crucially on the choice of cubic vertices and field redefinitions. In particular, an exchange-type nonlocality in the quartic vertex is not mandatory. This restores the viability of the Noether procedure: one can write down the most general ansatz for interactions (still nonlocal in derivatives, yet free from the clone problem) and fix the vertices by gauge invariance. It appears that the coefficient of the exchange-type nonlocality in the quartic vertex can vary at least between $0$ and $-1$ (and may be spin-dependent). One should also bear in mind that certain summations over spins and derivatives in \cite{Bekaert:2015tva} involve subtle convergence issues that merit further investigation. 

\paragraph{Collective dipole.} A completely different approach to bulk reconstruction is the collective dipole method; see, e.g., \cite{deMelloKoch:2018ivk,Aharony:2020omh}. The idea is to start from the partition function of the vector model (free or critical) and perform a change of variables from the fundamental CFT field $\phi^i(x)$ to the bilocal field $B(r,y)=\phi^i(r+y)\phi^j(r-y)\delta_{ij}$. This change of variables is well defined in the large-$N$ limit (at finite $N$, additional trace relations arise among the $B$ variables), and the bilocal field $B$ is interpreted directly as a bulk field. By construction, this approach guarantees that the exact AdS/CFT correlators are reproduced.

Several aspects of this framework remain unclear: (a) even the free kinetic term is nonstandard, involving fourth-order derivatives, and additional bulk modes appear that do not readily fit into the standard AdS/CFT dictionary; moreover, the interactions are expected to be highly nonlocal, so even the cubic vertices are unlikely to match those known from the Noether or FDA approaches; and (b) extending these results to Chern--Simons vector models is difficult, as it essentially requires solving the boundary theory first. 

There is no contradiction with other approaches: (i) the bulk theory is obtained directly by a change of variables, so the Noether procedure is neither used nor needed; and (ii) both the bulk spectrum and the free approximation differ from the standard Fronsdal formulation. Consequently, comparing the collective dipole approach directly with the Noether or FDA frameworks is nontrivial, and finding a direct dictionary between them would be very interesting.

\paragraph{FDA vs.\ Vasiliev's equations.} The clone problem was present in the FDA approach from the very beginning \cite{Vasiliev:1988sa}, where the primary goal was to construct a formally consistent solution---in modern terms, an $L_\infty$-algebra obtained via symmetrization of an $A_\infty$-algebra---before imposing physical locality criteria. Using the tools developed above, one can readily verify that the cubic vertex $\UU(\omega,C,C)$ of \cite{Vasiliev:1988sa} exhibits the clone problem. This issue came to light in \cite{Boulanger:2015ova}, following the mixed results of \cite{Giombi:2009wh,Giombi:2010vg,Giombi:2011kc} (where certain correlators were successfully reproduced, while others turned out to diverge). Similarly, the quartic vertices constructed in \cite{Vasiliev:1989yr} share this feature and lead to divergent contributions to correlators, indicating that they require further refinement before defining a standard local field theory.\footnote{Strictly speaking, formally consistent interactions that yield divergent correlators do not by themselves establish the existence of a physically well-defined higher-spin gravity.} Based on these low-order vertices, it was shown in \cite{Vasiliev:1990cm,Vasiliev:1992av} how to generate them systematically by solving differential equations in auxiliary spinor coordinates $z^A$. Treated perturbatively, Vasiliev's equations take the schematic form
\begin{align}
    d_z \text{vertex}_n = \sum_{i+j=n}\mathcal{O}(\text{vertex}_i, \text{vertex}_j)\,,
\end{align}
where all objects live on the doubled $y$--$z$ space and $\mathcal{O}$ denotes a bilinear operation on the vertices. The spacetime vertices are then extracted by solving these equations and projecting to $z=0$. Mathematically, Vasiliev's equations provide a generating framework akin to homological perturbation theory (HPT). An important distinction, however, is that standard HPT comes equipped with a specific contracting homotopy $h$ (a prescription for inverting $d_z$), whereas Vasiliev's equations leave the choice of $h$ unfixed;\footnote{Historically, the standard de Rham contracting homotopy was assumed by default---see, e.g., \cite{Vasiliev:1999ba,Sezgin:2002ru,Giombi:2009wh,Didenko:2014dwa}---until it was recognized in \cite{Boulanger:2015ova} that this choice leads to nonlocal vertices afflicted by the clone problem.} that is, the system is formulated as $d_z \bullet= \text{source}$ rather than $\bullet= h(\text{source})$. Similarly, the projection $p$, conventionally chosen as evaluation at $z=0$, can also be generalized. In this sense, the homotopy $h$ plays the role of a free parameter not specified by the equations themselves: two different choices of $h$ yield vertices differing by a $z$-independent term, which corresponds precisely to a field redefinition (or a quasi-isomorphism at the level of the underlying $L_\infty$- or $A_\infty$-algebra). 

Following the observation in \cite{Boulanger:2015ova} that Vasiliev's equations need to be supplemented with a suitable choice of homotopy $h$ and projection $p$ to select physically local interactions, a major line of research has focused on tuning $h$ and $p$ to bring the vertices into a maximally local form. At low orders, notable progress has been achieved vertex by vertex; see, e.g., \cite{Didenko:2018fgx,Didenko:2020bxd,Didenko:2019xzz}.\footnote{A substantial effort spanning roughly a decade was devoted to localizing five low-order vertices across several papers per vertex: four of these belong to the chiral sector ($\omega^2 C$, $\omega C^2$, $\omega^2 C^2$, $\omega C^3$), where locality is already manifest in the light-cone approach, alongside the mixed vertex $\omega^2C^2$ \cite{Didenko:2019xzz}, whose locality is also expected since it involves stress tensors with finitely many derivatives. This highlights the technical difficulty of controlling locality directly within the $z$-space formulation. A form of the mixed $\omega C^3$ vertex was obtained in~\cite{Gelfond:2023fwe}, though it is not clear whether it is an improvement over that of~\cite{Vasiliev:1989yr} in terms of locality.} Since all of these low-order vertices are expected to be local, these efforts primarily address the clone problem rather than physical nonlocality. 

By contrast, relatively simple modifications of the star-product underlying Vasiliev's equations and of the resolution lead to an HPT that directly yields the local vertices of chiral higher-spin gravity \cite{Sharapov:2022faa,Sharapov:2022awp}. Two closely related HPT constructions of this type were developed in \cite{Sharapov:2022faa,Sharapov:2022awp} and subsequently in \cite{Didenko:2022qga}. Nevertheless, subtleties remain in both approaches: while the algebra-valued vertices emerge straightforwardly, regularizations or dualities were required in \cite{Sharapov:2022faa,Sharapov:2022awp} for the module-valued maps (a proof free of this issue was later given in \cite{Sharapov:2023erv}), whereas the Leibniz rule is violated in \cite{Didenko:2022qga}. All of these subtleties reside exclusively in the module-valued sector, as the algebra-valued vertices are generated without additional prescriptions. Moreover, the vertices turn out to be related by numerous dualities proposed in \cite{Sharapov:2022faa,Sharapov:2022awp} and proved in \cite{Sharapov:2023erv,Sharapov:2022nps}, so the module-valued vertices are not independent. 

In summary, the framework based on FDAs and $L_\infty$-/$A_\infty$-algebras remains a highly effective tool for analyzing interactions---including questions of (non)locality---in higher-spin theories, even though the standard $z$-space formulation of Vasiliev's equations requires additional input to control locality.

\section{Conclusion}
\label{sec:conclusions}
Let us first summarize our main results. First, we have developed a systematic method to resolve the clone problem, i.e., to impose higher-spin gauge invariance while working within a genuine basis of independent interactions. Concretely, we have constructed the mixed quartic vertices $M^{1,1}_4$ (as well as certain quintic ones), among which the four components entering $\UU(\omega,C^3)$ are potentially susceptible to both the clone problem and physical nonlocality. Furthermore, we have demonstrated that the resulting contact contribution to the four-point AdS/CFT correlator is finite.

Higher-spin gauge symmetry is straightforward to control within the FDA/$L_\infty$/$A_\infty$ framework. However, beyond the issue of physical nonlocality, this approach can introduce additional complications, the most severe of which is the clone problem: perturbatively, any gauge symmetry can be imposed on arbitrary interactions once locality is abandoned. Our resolution of the clone problem is to ensure that, for every term in a vertex, there exists at least one pair of zero-forms $C$ for which no infinite series of contracted derivatives is generated.    

An important direction for future work is to compute the complete four-point correlation functions, and in particular $\langle J_0J_0J_0J_0\rangle$, which originally sparked the nonlocality debate. Specifically, one should quantify the ``amount of exchange'' that may still reside in the contact contribution computed here, and determine whether the interactions can be further refined to reduce the degree of physical nonlocality. Notably, $\langle J_0J_0J_0J_0\rangle$ was recently presented and analyzed in momentum space in \cite{Anninos:2017eib,DeLee}. In principle, our framework should allow one to compute all three- and four-point correlators in large-$N$ Chern--Simons vector models. 

At the technical level, the key simplification is that the Hochschild differential and the Gerstenhaber bracket map to two elementary geometric operations in dual space. Specifically, the Hochschild differential becomes the Alexander--Spanier (AS) differential, which omits arguments associated with the algebra, while the Gerstenhaber bracket translates into a gluing operation on polygons. Moreover, the AS differential admits a simple contracting homotopy that ``freezes'' a single argument by replacing an algebra input with a fixed reference vector. 

It is now clear that maximally local vertices can be represented in dual space as products of swallowtail indicator functions originating from chiral higher-spin gravity. The general all-order formula requires a somewhat different language and will be presented separately. This structural property reduces the ansatz at each order to finitely many terms, since only specific combinations of polygon vertices can appear; moreover, as is often the case in the setting of strong homotopy algebras, all expansion coefficients are simply $\pm 1$.  

We have found two admissible solutions for $M_4^{1,1}$, denoted by $\mathbf{88}$ and $\mathbf{76}$. Both solutions share the same physical properties at the orders accessible so far, whereas the analysis of higher perturbative orders is expected to impose further constraints on the lower-order maps.  

On the mathematical side, a notable outcome is a new type of ``tensor product'' of $A_\infty$-algebras, whose underlying graded space is formed by taking the tensor product of the associative algebras and bimodules of the respective factors. The expansion of the resulting structure maps begins with
\begin{align*}
   M=M_2+\sum_{n\geq3} g^{n-2} m_n(x_1,\dots,x_n)\otimes \bar x_1\cdots\bar x_n + \bar{g}^{n-2} x_1\cdots x_n \otimes \bar m _n(\bar x_1,\dots,\bar x_n) +\mathcal{O}(g\bar{g})\,,
\end{align*}
where the mixed vertices (at $g\bar{g}\neq0$) must be determined independently and do not follow automatically from the individual factors.

\section*{Acknowledgments}
E.S. would like to thank CERN Theory Division for hospitality and, especially, Monica Guica, Kyriakos Papadodimas and Sasha Zhiboedov for very useful discussions that inspired this work. E.S. is also grateful to Sasha Zhiboedov for sharing his notes on locality and to Mitya Ponomarev for numerous discussions of (non)locality in higher-spin theories. E.S. is also grateful to Shounak De and Hayden Lee for useful discussions and correspondence. We are grateful to Richard van Dongen for sharing a draft of his upcoming paper. The work of E. S. was partially supported by the European Research Council (ERC) under the European Union’s Horizon 2020 research and innovation programme (grant agreement No 101002551). 
During the preparation of this work, the authors used ChatGPT to assist with language editing, drafting pictures and testing some ideas. The authors take full responsibility for the content of the manuscript.

\appendix

\section{Notation}
\label{app:notation}
\paragraph{Derivatives and indices.}
Unprimed indices $A,B,\dots$ and primed indices $A',B',\dots$ take
the values $1,2$. The same rules for raising and lowering indices apply
in both sectors; for unprimed spinors, they read
\begin{align}
    y^A&=\epsilon^{AB}y_B\,, && y^A\epsilon_{AB}=y_B\,,\\
    \epsilon^{AB}&=-\epsilon^{BA}=\begin{pmatrix}
        0 & 1 \\ -1 &0
    \end{pmatrix}=\epsilon_{AB}=-\epsilon_{BA}\,.
\end{align}
In particular, $\epsilon_{AB}\epsilon^{CB}=\epsilon\fdu{A}{C}
\equiv\delta_A^C=-\epsilon\fud{C}{A}$. The derivative
$\pl_A\equiv\pl/\pl y^A$ carries a lower index, so that
$\pl^A=\epsilon^{AB}\pl_B$. The chain rule yields
$\pl/\pl y_A=\epsilon^{BA}\pl_B=-\pl^A$. Acting on the coordinates,
we therefore find
\begin{align}
    \pl^A y^B&= \epsilon^{AB}\,, &\pl_A y_B&= \epsilon_{AB}\,, & \pl_A y^B&= \epsilon\fdu{A}{B}\equiv \delta_A^B\,, & \pl^A y_B&=\epsilon\fud{A}{B}=-\epsilon\fdu{B}{A}=-\delta_B^A\,.
\end{align}
The Euler operator $N_y=y^C\pl_C$ counts the homogeneity degree in $y$, with
$[N_y,y_A]=y_A$ and $[N_y,\pl_A]=-\pl_A$. We write
$u\cdot v\equiv u^A v_A$ for the invariant contraction. In this
notation, $a\cdot\pl^y\equiv a^A\pl^y_A$ generates translations,
$\exp[a\cdot\pl^y]f(y)=f(y+a)$. All of these identities carry over verbatim to the
primed variables $\bry^{A'}$.

We write $A(k)$ for a block of $k$ symmetric indices $A_1\dots A_k$.
More generally, free indices denoted by the same letter are understood
to be symmetrized.

\paragraph{Poly-differential operators.}
We initially define the $A_\infty$ structure maps $m_n$ on polynomials $f_i(y)$
and require the output to be polynomial as well; a suitable completion may be
chosen when needed.
We suppress the dependence on $\bry^{A'}$ whenever the primed
variables play no role in the calculation. Each term in $m_n$ contracts
pairs of indices belonging to different arguments, while the remaining
indices are symmetrized by contraction with copies of $y^A$.
Schematically,
\begin{align}
    m_n(f_1,f_2,\dots,f_n)= \sum y_A\cdots y_A \,f_1\fud{A\cdots}{B\cdots M \cdots}\wedge f_2\fud{A\cdots B\cdots}{N\cdots} f_3^{A\cdots M\cdots N\cdots} \cdots\,.
\end{align}
Introducing a separate variable $y_i$ for each input, the same map takes
the poly-differential form
\begin{align}
    m_n(f_1,\dots,f_n)&= m_n(y, \pl_1,\dots,\pl_n)\, f_1(y_1)\cdots f_n(y_n) \Big|_{y_i=0}\,.
\end{align}
We usually leave the factors $f_i(y_i)$ and the final evaluation at
$y_i=0$ implicit. In the symbol of the operator, the label $0$ refers
to the output and the labels $1,\dots,n$ to the inputs.

We set $p^i_A\equiv\pl^{y_i}_A$ and $p_0^A\equiv y^A$;
this choice avoids explicit factors of $i$. Lorentz invariance restricts
the dependence on the symbol variables to the contractions
$p_{ij}\equiv p_i\cdot p_j\equiv-\epsilon_{AB}p_i^A p_j^B
=p_i^A p_{jA}$. In particular,
$\exp[p_0\cdot p_i]f(y_i)=f(y_i+y)$.
The Moyal--Weyl star-product takes the form
\begin{align}\label{WMPA}
    (f\star g)(y)&= \exp[y^A(\pl^1_A+\pl^2_A) -\hhbar \,\epsilon^{AB} \pl^1_A\pl^2_B] \, f(y_1) g(y_2) \Big|_{y_{1,2}=0}\,.
\end{align}
Performing the common translation of $y_1$ and $y_2$ first gives
the equivalent expression
\begin{equation}\label{sp}
a\star b=\exp\big[\hhbar \, \pl_{y_1}\cdot \pl_{y_2}\big] a(y_1) \,b(y_2)\,\Big|_{\substack{\displaystyle{}y_{1,2}=y }}\,.
\end{equation}
This product has symbol $\exp[p_{01}+p_{02}+\hhbar p_{12}]$.
For a generator $y_A$, the left and right multiplication rules are
\begin{align*}
    y_{A}\star f &=(y_{A}  -\hhbar\, \pl^y_{A})f\,,  &
    f \star y_{A} &=(y_{A}  +\hhbar\, \pl^y_{A})f\,.
\end{align*}
When both spinor sectors are present, bars distinguish the symbols
associated with the primed variables. Thus,
$\bar p_0^{A'}\equiv\bry^{A'}$ and
$\bar p_{A'}^i\equiv\pl^{\bry_i}_{A'}$.

\section[A-infinity algebras]{$A_\infty$-algebras}
\label{app:Ainfinity}
To describe a strong homotopy associative ($A_\infty$) algebra
\cite{Stasheff,Kajiura:2003ax} on a graded vector space $V$, we work
with $W=\mathrm{Hom}(TV,V)$, the graded space of multilinear maps from the tensor
algebra of $V$ to $V$. For homogeneous $f\in\mathrm{Hom}(T^nV,V)$
and $g\in\mathrm{Hom}(T^mV,V)$, the Gerstenhaber composition is the
sum over all insertions of $g$ into $f$,
\begin{align}\label{comp-prod}
    \begin{aligned}
    (f\circ g)&(a_1,a_2,\dots,a_{m+n-1})\\
    &=\sum_{i=0}^{n-1}(-1)^{|g|\sum_{j=1}^i|a_j|}
    f(a_1,\dots,a_i,g(a_{i+1},\dots,a_{i+m}),\dots,a_{m+n-1})\,.
    \end{aligned}
\end{align}
For homogeneous inputs $a_j\in V$, the sign in each term arises from moving
$g$ past the first $i$ inputs. Vertical bars denote degrees.
The graded commutator of this generally nonassociative composition
\begin{align}
    \gers{f,g}=f\circ g-(-1)^{|f||g|}g\circ f
\end{align}
defines a graded Lie bracket on $W$. Graded antisymmetry and the
graded Jacobi identity read
\begin{align}\label{JI}
    \gers{f,g}&=-(-1)^{|f||g|}\gers{g,f}\,,
    &
    \gers{\gers{f,g},h}
    &=\gers{f,\gers{g,h}}-(-1)^{|f||g|}\gers{g,\gers{f,h}}\,.
\end{align}
An $A_\infty$-structure on $V$ is an element $m\in W$ of degree $+1$
satisfying the Maurer--Cartan equation\footnote{We absorb the degree shift
usually implemented by the suspension $V[1]$ directly into the grading of $V$.}
\begin{align}\label{mm}
    \gers{m,m}=0\,.
\end{align}
Expanding $m$ by arity,
\begin{align}
    m=\sum_{n\geq 1}m_n\,,
    \qquad m_n\in\mathrm{Hom}(T^nV,V)\,,
\end{align}
we recover the quadratic Stasheff identities \cite{Stasheff} by grouping
terms of equal arity in~\eqref{mm}.

\subsection{Symbols}
\label{app:symbols}
We now summarize the rules for composing a vertex with each of the three
nonzero components of $m_2$.

\paragraph{Star-product formulas.}
The product $a\star b$ has symbol
$e^{p_{01}+p_{02}+\lambda p_{12}}$. The involution
$\pi(a)(y)\equiv\widetilde a(y)=a(-y)$ reverses the sign of the
corresponding input vector; thus, twisted right multiplication
$\alpha\star\pi(a)$ has symbol $e^{p_{01}-p_{02}-\lambda p_{12}}$.
The symbol $V$ of an $n$-linear map $\VV$ is defined by
\begin{equation}\label{eq:lambda-symbol-definition}
 \VV(a_1,\dots,a_n)(y)=
 \left.V(p_0,p_1,\dots,p_n)
 a_1(y_1)\cdots a_n(y_n)\right|_{y_i=0}\,.
\end{equation}
Multiplying the output shifts the first argument of $V$, whereas inserting a
product combines two adjacent input vectors. A tilde on $\VV$ reflects
the output variable $y$. Explicitly,
\begin{align}
 a_1\star \VV(a_2,\dots,a_{n+1})
 &\longleftrightarrow
 e^{p_{01}}V(p_0+\lambda p_1,p_2,\dots,p_{n+1})\,,
 \label{eq:lambda-dictionary-left}\\
 \VV(a_1,\dots,a_n)\star a_{n+1}
 &\longleftrightarrow
 e^{p_{0,n+1}}V(p_0-\lambda p_{n+1},p_1,\dots,p_n)\,,
 \label{eq:lambda-dictionary-right}\\
 \VV(a_1,\dots,a_n)\star\widetilde a_{n+1}
 &\longleftrightarrow
 e^{-p_{0,n+1}}V(p_0+\lambda p_{n+1},p_1,\dots,p_n)\,,
 \label{eq:lambda-dictionary-twisted-right}\\
 \VV(\dots,a_k\star a_{k+1},\dots)
 &\longleftrightarrow
 e^{\lambda p_{k,k+1}}
 V(p_0,\dots,p_k+p_{k+1},\dots)\,,
 \label{eq:lambda-dictionary-internal}\\
 \VV(\dots,a_k\star\widetilde a_{k+1},\dots)
 &\longleftrightarrow
 e^{-\lambda p_{k,k+1}}
 V(p_0,\dots,p_k-p_{k+1},\dots)\,,
 \label{eq:lambda-dictionary-internal-twist}\\
 a_1\star\widetilde{\VV}(a_2,\dots,a_{n+1})
 &\longleftrightarrow
 e^{p_{01}}V(-p_0-\lambda p_1,p_2,\dots,p_{n+1})\,.
 \label{eq:lambda-dictionary-output-twist}
\end{align}

\paragraph{Left and right module actions.}
We write $m_2(a,\alpha)=a\cdot\alpha$ and
$m_2(\alpha,a)=-\alpha\cdot a$. For general $\lambda$, the two
module actions differ from ordinary left and twisted right star
multiplication. For a module-valued map $\mathcal U$ with symbol
$U$ and an algebra-valued map $\VV$ with symbol $V$, we obtain
\begin{align}
 a_1\cdot\mathcal U(x_2,\dots,x_{n+1})
 &\ \longleftrightarrow\
 e^{\lambda p_{01}}
 U(p_0+p_1,p_2,\dots,p_{n+1})\,,
 \label{eq:dual-dict-left-U}\\
 \mathcal U(x_1,\dots,x_n)\cdot a_{n+1}
 &\ \longleftrightarrow\
 e^{-\lambda p_{0,n+1}}
 U(p_0+p_{n+1},p_1,\dots,p_n)\,,
 \label{eq:dual-dict-right-U}\\
 \mathcal V(x_1,\dots,x_n)\cdot \alpha_{n+1}
 &\ \longleftrightarrow\
 e^{p_{0,n+1}}
 V(\lambda p_0-p_{n+1},p_1,\dots,p_n)\,,
 \label{eq:dual-dict-V-on-M}\\
 \alpha_1\cdot\mathcal V(x_2,\dots,x_{n+1})
 &\ \longleftrightarrow\
 e^{p_{01}}
 V(-\lambda p_0-p_1,p_2,\dots,p_{n+1})\,.
 \label{eq:dual-dict-M-on-V}
\end{align}
For an action inserted into a module slot of $\mathcal W$, the rules
for its symbol $W$ are
\begin{align}
 \mathcal W(\dots,a_k\cdot \alpha_{k+1},\dots)
 &\ \longleftrightarrow\
 e^{p_{k,k+1}}
 W(p_0,\dots,p_{k+1}+\lambda p_k,\dots)\,,
 \label{eq:dual-dict-internal-AM}\\
 \mathcal W(\dots,\alpha_k\cdot a_{k+1},\dots)
 &\ \longleftrightarrow\
 e^{-p_{k,k+1}}
 W(p_0,\dots,p_k-\lambda p_{k+1},\dots)\,.
 \label{eq:dual-dict-internal-MA}
\end{align}

\section{Quartic maps: details}
\label{app:boring}
In this appendix, we provide further details on solving for the mixed quartic vertices and collect various properties and representations thereof. The main equation reads
\begin{equation}\label{eq:mix-stasheff}
 M_2\circ M_4^{1,1}+M_4^{1,1}\circ M_2+L_3\circ R_3+R_3\circ L_3=0\,.
\end{equation}

\subsection{One phase to rule them all}
For two symbols $f$ and $g$, define
\[
 B(f,g)=(f\star g)(0,0)
 =\left.e^{p_{12}+\bar p_{12}}\,
 f(y_1,\bar y_1)g(y_2,\bar y_2)\right|_{y_i=\bar y_i=0}\,.
\]
In a single spinor plane, this coincides with the original chiral pairing with the algebra
argument placed first. In two planes, antisymmetry of the contractions yields
\(B(f,g)=B(g,\pi\bar\pi f)\). In the crossed product, write \(X=\sum_{r,s=0}^1 X_{rs}(y,\bar y)k^r\bar k^s\), with all
Klein operators placed on the right, and set
\[
 \operatorname{Tr}_{k\bar k}X=X_{11}(0,0)\,,\qquad
 \langle\mathbf a\mid\boldsymbol{\alpha}\rangle
 =-\langle\boldsymbol{\alpha}\mid\mathbf a\rangle
 =\operatorname{Tr}_{k\bar k}(\mathbf a\star\boldsymbol{\alpha})\,.
\]
This pairing vanishes on two arguments of the same type, and the functional defines a trace on the crossed product. Indeed, only
complementary Klein powers contribute, and
\[
 B(f,\pi^r\bar\pi^s g)=B(g,\pi^{1-r}\bar\pi^{1-s}f)\,.
\]
The pairing is nondegenerate on
polynomial coefficients.

For the mixed vertex $M^{1,1}_4$, evaluated on inputs without external Klein factors, the output takes the form
\(F(y,\bar y)k\bar k\) in either degree. We place the algebra argument
first in both cases: for an algebra output, we insert a test module element
\(\alpha_0\), whereas for a module output, we insert a test algebra element \(a_0\).
Thus,
\begin{align*}
 \langle Fk\bar k\mid \alpha_0\rangle
 &=B(F,\pi\bar\pi \alpha_0)=B(\alpha_0,F)\,, &
 \langle a_0\mid Fk\bar k\rangle
 &=B(a_0,F)\,.
\end{align*}
The first relation uses \(k\bar k\,\alpha_0=(\pi\bar\pi \alpha_0)k\bar k\).
With the module output written first, the second relation acquires
an overall minus sign by the definition of the pairing.

Let \(\mathcal A\) and \(\mathcal M\) denote the sets of algebra and module
slots, including this test argument. Each quartic map and each
five-input equation then contains three module slots: for \(AAMM\)
they are \(0,3,4\), while for \(MAMM\) they are \(1,3,4\).
Note that the pairing merely places the output and the inputs on a single list; it does not imply cyclicity of the maps (unlike in the chiral case). Any dualities must be checked or imposed separately. 

Take \(q_0,\dots,q_n\) in one plane and set \(q_{-1}=q_n\).
The step at an algebra slot is an edge of prescribed momentum, whereas
the step at a module slot couples the original momentum to a new
integration variable \(Y_i\), one for each such slot. Specifically,
\[
 q_i=q_{i-1}+p_i\quad(i\in\mathcal A)\,,\qquad
 q_i=Y_i-q_{i-1}\quad(i\in\mathcal M)\,.
\]
A module step reverses the sign of the preceding point. In a
coordinate system whose sign is flipped after each module slot, these
steps become differences of the signed points. The resulting signed
path reverses its sign upon traversing the full cycle because there are three
module steps, so it is the original \(q\)-path that closes.

We use $A$ and $M$ to denote the types of arguments, and
$\mathcal A$ and $\mathcal M$ to denote the corresponding sets
of slot indices, including the paired output slot $0$.
Thus, extending $w$ by the type $w_0$ of the paired slot,
we have
\[
 \mathcal A=\{i\mid w_i=A\}\,,\qquad
 \mathcal M=\{i\mid w_i=M\}\,,\qquad
 \mathcal A\sqcup\mathcal M=\{0,\dots,n\}\,.
\]

For \(n=4\) (i.e., for quartic vertices), set \(K_w=H_w\) for algebra outputs and \(K_w=G_w\)
for module outputs. The integral transform and its measure in one plane are
\begin{align}
 F_w(p,\bar p)&=\int d\mu_w\,d\bar\mu_w\,
       e^{\Phi_w+\bar\Phi_w}K_w(q,\bar q)\,,\label{eq:mix-transform}\\
 \Phi_w&=\sum_{i\in\mathcal A}q_{i-1}\cdot q_i
        -\sum_{i\in\mathcal M}q_{i-1}\cdot q_i
        +\sum_{i\in\mathcal M}Y_i\cdot p_i\,,\notag\\
 d\mu_w&=\frac{1}{\pi^2}\prod_{i=0}^n d^2q_i
 \prod_{i\in\mathcal A}\delta^{(2)}(q_i-q_{i-1}-p_i)
 \prod_{i\in\mathcal M}d^2Y_i\,\delta^{(2)}(Y_i-q_{i-1}-q_i)\,.
 \notag
\end{align}
The barred sector imposes identical constraints on independent variables.
After one full circuit, the starting point returns with coefficient
\(-1\); closure therefore fixes twice this point, yielding a Jacobian of \(4\) in
two dimensions. Eliminating the points \(q_i\) thus gives
\[
 d\mu_w=\frac{1}{(2\pi)^2}\prod_{i\in\mathcal M}d^2Y_i\,.
\]
The same formulas with \(n=5\) apply to the entire left-hand side
of~\eqref{eq:mix-stasheff}. In particular, the algebra momenta,
module momenta, and three independent dual variables are common to all
terms. 

Let $w=w_1\cdots w_n$, with $w_i\in\{A,M\}$, specify the
ordering of the algebra and module inputs, with the paired output
slot $0$ excluded from $w$. We denote by $F_w(p,\bar p)$
the oscillator symbol of the corresponding structure map
(with overall Klein operators suppressed) and by
$K_w(q,\bar q)$ its kernel in the AS frame. In particular,
for the mixed quartic vertices we write
\[
 K_w=
 \begin{cases}
 H_w & \text{for algebra-valued maps}\,,\\
 G_w & \text{for module-valued maps}\,.
 \end{cases}
\]
For example, $F_{\rm AAMM}$ is the symbol of
$M_4^{1,1}(\mathbf a_1,\mathbf a_2,\boldsymbol{\alpha}_1,\boldsymbol{\alpha}_2)$,
and its AS kernel is $H_{\rm AAMM}$.

Throughout the symbol calculus, we suppress explicit factors of \(i\) in the Fourier transform.
Integrals over unconstrained spinors then represent Fourier identities
in this convention, such as
\[
 \int\frac{d^2R}{(2\pi)^2}\,e^{R\cdot L}=\delta^{(2)}(L)\,.
\]
In principle, one can restore $i$ in all exponents throughout the paper, and all formulas and relations remain valid. Note that under \(d^2R\,e^{R\cdot L}\), a common shift of all
arguments by \(cL\) is permitted whenever \(c\) and \(L\) are independent of \(R\),
since \(L\cdot L=0\). 

\subsection{Why the bilinear action deletes a point}
Let us examine the first two terms in~\eqref{eq:mix-stasheff} involving $M_2$. Consider two consecutive steps passing through \(q_i\).
For \(1\le i<n\), the pair \(AA\) contracts to \(A\), the pairs
\(AM\) and \(MA\) contract to \(M\), and \(MM\) vanishes. The surviving points
are precisely those of the shortened word. If \(w_iw_{i+1}=AM\),
write \(q_{i-1}=x\), \(q_i=x+a\), \(q_{i+1}=y\), and set
\(p_i=a\), \(p_{i+1}=u\). These two steps contribute
\[
 x\cdot a-(x+a)\cdot y+(x+a+y)\cdot u
 =-x\cdot y+(x+y)\cdot(a+u)+a\cdot u\,.
\]
The first two terms reproduce the shortened module step, while the last
term gives precisely the star-product contraction. Shifting the dual variable
from \(x+a+y\) to \(x+y\) is a translation with unit Jacobian.
Performing the same analysis for the remaining step combinations, including the edge
across slot zero, yields the table below, where
\(\Phi^{(i)}\) denotes the phase of the shortened word after the indicated
substitution:
\[
 \begin{array}{c|c|c}
 \text{deleted point}&\text{momenta of the shortened word}
            &\Phi_w-\Phi^{(i)}\\ \hline
 q_0 &p_0\mapsto p_0+p_1&p_{01}\\
 q_i,\ 1\le i<n &(p_i,p_{i+1})\mapsto p_i+p_{i+1}&p_{i,i+1}\\
 q_n &p_0\mapsto p_0+p_n&-p_{0n}
 \end{array}
\]
At the last point, the shorter output carries \(k\bar k\).
Right multiplication by a function of momentum \(-p_n\) produces
the shift \(p_0+p_n\) and the phase \(-p_{0n}\) in this plane. 
When a module element at either end multiplies an algebra-valued map, the
shorter word acquires a module entry at slot zero in place of the deleted
module input; this accounts for the two boundary terms below.

Cut the cyclic list of points between \(q_{i-1}\) and \(q_i\) at every
positive module slot \(i\). For an algebra output with
\(w=A^r M A^s M A^h\), the three resulting chains are
\((x_0,\dots,x_r)\), \((y_0,\dots,y_s)\), and \((z_0,\dots,z_h)\).
Thus, setting \(i=r+1\) and \(j=r+s+2\), we have
\[
 Y_i=x_r+y_0\,,\qquad Y_j=y_s+z_0\,,\qquad Y_0=z_h+x_0\,.
\]
For a module output with \(w=A^r M A^s M A^h M A^\ell\), we append a fourth chain
\((t_0,\dots,t_\ell)\); the third input module then sits in slot
\(r+s+h+3\) with dual \(z_h+t_0\), and \(p_0=x_0-t_\ell\).
These chain labels refer exclusively to AS points. Note that
\[
 r+s+h+\ell=
 \begin{cases}
 1 & \text{for a module-valued quartic vertex}\,,\\
 2 & \text{for a module-valued Stasheff identity}\,.
 \end{cases}
\]

The Alexander--Spanier differential on a chain acts by alternating
omission of its points, with the corresponding barred point omitted
simultaneously; for example,
\[
 d_x K(x_0,\dots,x_r;\dots)=
 \sum_{a=0}^r(-1)^a K(x_0,\dots,\widehat{x_a},\dots,x_r;\dots)
 \qquad(r>0)\,.
\]
In general, we have sequences of algebra elements separated by module elements. The total differential \(d\)
sums the individual chain differentials with signs
\(1,(-1)^r,(-1)^{r+s},(-1)^{r+s+h}\), terminating at the last
available chain. Thus, the sign associated with deleting \(q_i\) is
\((-1)^{N_i}\). Indeed, an internal insertion in
\(M_4^{1,1}\circ M_2\) carries the sign
\((-1)^{N_{i-1}}(-1)^{\mathbf1_{w_i=M}}=-(-1)^{N_i}\),
and the same overall minus sign arises at the two algebra ends.

\paragraph{Omission of a point and the two module ends.}
Let \(w=w_1\cdots w_n\) be the ordering of the algebra and module arguments of the Stasheff identity, and let
\(v\) be a word of length \(n-1\). For any kernel \(K_v\), we write
\[
 K_v^{\widehat i}(q_0,\dots,q_n)
 :=K_v(q_0,\dots,\widehat{q_i},\dots,q_n)\,,
 \qquad 0\le i\le n\,.
\]
We omit \(q_i\) and \(\bar q_i\) simultaneously while preserving the
original order of the remaining points. The subscript specifies
the inputs of the shorter map, whereas the superscript indicates the omitted point
and carries no sign.

\paragraph{The operator $\partial$.}
Besides the AS differential $d$, we require an operator $\partial$
that maps algebra-valued potentials to contributions in the
module-valued Stasheff identities. It is defined by
\begin{align}
 (\partial H)_w(q_0,\dots,q_5)
 &=
 \mathbf1_{w_5=M}\,
 H_{w_1w_2w_3w_4}(q_0,q_1,q_2,q_3,q_4)
 -
 \mathbf1_{w_1=M}\,
 H_{w_2w_3w_4w_5}(q_1,q_2,q_3,q_4,q_5)\,.
\end{align}
Again, the barred arguments are omitted simultaneously.
The two terms originate from the left and right module actions
of the algebra-valued quartic vertex. For example,
\begin{align*}
 (\partial H)_{\rm AAMMM}&=H_{\rm AAMM}^{\widehat5}\,,\\
 (\partial H)_{\rm MAAMM}&=H_{\rm MAAM}^{\widehat5}
                         -H_{\rm AAMM}^{\widehat0}\,,\\
 (\partial H)_{\rm AMMMA}&=0\,.
\end{align*}
Thus, $d$ preserves the output type, whereas $\partial$
couples the algebra-valued and module-valued sectors.

\subsection{The twenty mixed Stasheff identities in the AS frame}
\label{sec:mix-equations}
One can verify that the contributions of the sources and of the mixed vertices $H_w$ and $G_w$ to the Stasheff equations can be arranged to share the same phase $\Phi_w+\bar{\Phi}_w$ given in~\eqref{eq:mix-transform} at \(n=5\). 
Explicitly, the identity at the level of symbols reads
\[
 0=\int d\mu_w\,d\bar\mu_w\,e^{\Phi_w+\bar\Phi_w}
 \begin{cases}
 \mathcal J_w-(dH)_w & (0\in\mathcal M)\,,\\
 \mathcal J_w-(dG)_w+(\partial H)_w & (0\in\mathcal A)\,.
 \end{cases}
\]
For fixed algebra momenta, the three module momenta in each
plane are independent Fourier variables, while the part of the phase
independent of these momenta is common to the entire identity.
We therefore solve the kernel equations
\begin{equation}\label{eq:mix-kernel}
 dH=\mathcal J_A\,,\qquad dG-\partial H=\mathcal J_M\,,
\end{equation}
where the subscripts on \(\mathcal J\) collect the words with
the respective output type. 

\subsubsection{Equations by input word}
\paragraph{Algebra output.}
The first three rows involve a single potential each, the next six
involve two, and the last involves three.
\begingroup\small
\setlength{\arraycolsep}{3pt}\renewcommand{\arraystretch}{1.2}
\[
\begin{array}{c|r@{\;}c@{\;}l}
 w&\multicolumn{3}{c}{dH=\mathcal J}\\ \hline
 {\rm AAAMM}&d_xH_{\rm AAMM}&=&\mathcal J_{\rm AAAMM} \\
 {\rm MAAAM}&d_yH_{\rm MAAM}&=&\mathcal J_{\rm MAAAM} \\
 {\rm MMAAA}&d_zH_{\rm MMAA}&=&\mathcal J_{\rm MMAAA} \\
 \hline
 {\rm AAMAM}&d_xH_{\rm AMAM}+d_yH_{\rm AAMM}&=&\mathcal J_{\rm AAMAM} \\
 {\rm AAMMA}&d_xH_{\rm AMMA}+d_zH_{\rm AAMM}&=&\mathcal J_{\rm AAMMA} \\
 {\rm AMAAM}&d_xH_{\rm MAAM}-d_yH_{\rm AMAM}&=&\mathcal J_{\rm AMAAM} \\
 {\rm AMMAA}&d_xH_{\rm MMAA}-d_zH_{\rm AMMA}&=&\mathcal J_{\rm AMMAA} \\
 {\rm MAAMA}&d_yH_{\rm MAMA}+d_zH_{\rm MAAM}&=&\mathcal J_{\rm MAAMA} \\
 {\rm MAMAA}&d_yH_{\rm MMAA}-d_zH_{\rm MAMA}&=&\mathcal J_{\rm MAMAA} \\
 \hline
 {\rm AMAMA}&d_xH_{\rm MAMA}-d_yH_{\rm AMMA}+d_zH_{\rm AMAM}&=&\mathcal J_{\rm AMAMA}
\end{array}
\]
\endgroup

\paragraph{Module output.}
Once $H$ is fixed, four rows involve a single unknown potential $G$ each, while the
remaining six relate pairs.
\begingroup\small
\setlength{\arraycolsep}{3pt}\renewcommand{\arraystretch}{1.2}
\[
\begin{array}{c|r@{\;}c@{\;}l}
 w&\multicolumn{3}{c}{dG=\mathcal J+\partial H}\\ \hline
 {\rm AAMMM}&d_xG_{\rm AMMM}&=&\mathcal J_{\rm AAMMM}+H_{\rm AAMM}^{\widehat5} \\
 {\rm MAAMM}&d_yG_{\rm MAMM}&=&\mathcal J_{\rm MAAMM}+H_{\rm MAAM}^{\widehat5}-H_{\rm AAMM}^{\widehat0} \\
 {\rm MMAAM}&d_zG_{\rm MMAM}&=&\mathcal J_{\rm MMAAM}+H_{\rm MMAA}^{\widehat5}-H_{\rm MAAM}^{\widehat0} \\
 {\rm MMMAA}&d_tG_{\rm MMMA}&=&\mathcal J_{\rm MMMAA}-H_{\rm MMAA}^{\widehat0} \\
 \hline
 {\rm AMAMM}&d_xG_{\rm MAMM}-d_yG_{\rm AMMM}&=&\mathcal J_{\rm AMAMM}+H_{\rm AMAM}^{\widehat5} \\
 {\rm AMMAM}&d_xG_{\rm MMAM}-d_zG_{\rm AMMM}&=&\mathcal J_{\rm AMMAM}+H_{\rm AMMA}^{\widehat5} \\
 {\rm AMMMA}&d_xG_{\rm MMMA}-d_tG_{\rm AMMM}&=&\mathcal J_{\rm AMMMA} \\
 {\rm MAMAM}&d_yG_{\rm MMAM}-d_zG_{\rm MAMM}&=&\mathcal J_{\rm MAMAM}+H_{\rm MAMA}^{\widehat5}-H_{\rm AMAM}^{\widehat0} \\
 {\rm MAMMA}&d_yG_{\rm MMMA}-d_tG_{\rm MAMM}&=&\mathcal J_{\rm MAMMA}-H_{\rm AMMA}^{\widehat0} \\
 {\rm MMAMA}&d_zG_{\rm MMMA}-d_tG_{\rm MMAM}&=&\mathcal J_{\rm MMAMA}-H_{\rm MAMA}^{\widehat0}
\end{array}
\]
\endgroup

\subsubsection{Sources in terms of triangle indicators}
For each word \(w\), the source \(\mathcal J_w\) is the sum of the three
entries in its row. Column \(b\) gives the contribution of slots
\(b+1,b+2,b+3\), including the insertion sign \((-1)^{N_b}\).
A zero marks an \(AAA\) or \(MMM\) block. All labels refer to
\(q_0,\dots,q_5\). For two triangles sharing a diagonal, we list
the four vertices in cyclic boundary ordering:
\[
 [x,y,z,t]=[x,y,z]+[x,z,t]\,,\qquad
 [14,24,23,13]=[14,24,23]-[14,13,23]\,.
\]
The two factors of \(U\odot V=U\bar V+V\bar U\) are expanded independently.

\paragraph{The ten algebra-valued sources.}
\begingroup\small
\renewcommand{\arraystretch}{1.15}\setlength{\arraycolsep}{3pt}
\thinmuskip=1mu \medmuskip=2mu
\ifdim\linewidth<448pt \footnotesize\fi
\ifdim\linewidth<412pt \scriptsize\setlength{\arraycolsep}{1pt}\thinmuskip=0mu \medmuskip=1mu\fi
\[
\begin{array}{@{}c|ccc@{}}
 w& b=0 & b=1 & b=2\\ \hline
 \mathrm{AAAMM}&0&-[05,15,45]\odot[14,24,34]&+[05,15,25]\odot[45,24,34]\\
 \mathrm{MAAAM}&+[05,35,45]\odot[01,02,03]&0&-[01,02,05]\odot[25,35,45]\\
 \mathrm{MMAAA}&-[03,04,05]\odot[12,13,01]&+[01,04,05]\odot[12,13,14]&0\\
 \mathrm{AAMAM}&+[05,35,45]\odot[03,13,23]&+[05,15,45]\odot[14,24,23,13]&-[05,15,25]\odot[45,24,23,35]\\
 \mathrm{AAMMA}&-[05,35,34,04]\odot[03,13,23]&+[05,15,14,04]\odot[34,13,23]&-[05,15,25]\odot[34,35,23]\\
 \mathrm{AMAAM}&-[05,35,45]\odot[03,13,12,02]&-[05,15,45]\odot[12,13,14]&+[05,15,12,02]\odot[25,35,45]\\
 \mathrm{AMMAA}&+[03,04,05]\odot[23,02,12]&-[05,15,14,04]\odot[23,24,12]&+[05,15,12,02]\odot[23,24,25]\\
 \mathrm{MAAMA}&-[05,35,34,04]\odot[01,02,03]&+[01,04,05]\odot[14,24,34]&+[01,02,05]\odot[25,35,34,24]\\
 \mathrm{MAMAA}&-[03,04,05]\odot[23,02,01,13]&-[01,04,05]\odot[14,24,23,13]&-[01,02,05]\odot[23,24,25]\\
 \mathrm{AMAMA}&+[05,35,34,04]\odot[03,13,12,02]&-[05,15,14,04]\odot[34,13,12,24]&-[05,15,12,02]\odot[25,35,34,24]
\end{array}
\]
\endgroup

\paragraph{The ten module-valued sources.}
Note that the boundary terms \(\partial H\) are kept separately in \(dG=\mathcal J+\partial H\).
\begingroup\small
\renewcommand{\arraystretch}{1.15}\setlength{\arraycolsep}{3pt}
\thinmuskip=1mu \medmuskip=2mu
\ifdim\linewidth<448pt \footnotesize\fi
\ifdim\linewidth<412pt \scriptsize\setlength{\arraycolsep}{1pt}\thinmuskip=0mu \medmuskip=1mu\fi
\[
\begin{array}{@{}c|ccc@{}}
 w& b=0 & b=1 & b=2\\ \hline
 \mathrm{AAMMM}&+[45,04,34]\odot[03,13,23]&-[45,04,14]\odot[34,13,23]&0\\
 \mathrm{MAAMM}&+[45,04,34]\odot[01,02,03]&-[45,04,01,15]\odot[14,24,34]&+[25,02,01,15]\odot[45,24,34]\\
 \mathrm{MMAAM}&+[45,04,03,35]\odot[12,13,01]&-[45,04,01,15]\odot[12,13,14]&-[12,15,01]\odot[25,35,45]\\
 \mathrm{MMMAA}&0&+[14,15,01]\odot[23,24,12]&-[12,15,01]\odot[23,24,25]\\
 \mathrm{AMAMM}&-[45,04,34]\odot[03,13,12,02]&+[45,04,14]\odot[34,13,12,24]&-[25,02,12]\odot[45,24,34]\\
 \mathrm{AMMAM}&-[45,04,03,35]\odot[23,02,12]&+[45,04,14]\odot[23,24,12]&+[25,02,12]\odot[45,24,23,35]\\
 \mathrm{AMMMA}&-[34,35,03]\odot[23,02,12]&0&+[25,02,12]\odot[34,35,23]\\
 \mathrm{MAMAM}&+[45,04,03,35]\odot[23,02,01,13]&+[45,04,01,15]\odot[14,24,23,13]&-[25,02,01,15]\odot[45,24,23,35]\\
 \mathrm{MAMMA}&+[34,35,03]\odot[23,02,01,13]&-[14,15,01]\odot[34,13,23]&-[25,02,01,15]\odot[34,35,23]\\
 \mathrm{MMAMA}&+[34,35,03]\odot[12,13,01]&+[14,15,01]\odot[34,13,12,24]&+[12,15,01]\odot[25,35,34,24]
\end{array}
\]
\endgroup

\subsection{The complete local kernels}
\label{subsec:list88}
Ultimately, finding a local solution is straightforward. One begins with the equations containing a single unknown function and proceeds to the remaining ones, where the guiding principles of Section~\ref{sec:guidingprinciples} substantially simplify the analysis. Below we present the AS kernels for every input ordering in a form that makes
locality manifest term by term. Each product in \(H_w\) is local in
the single pair of module inputs, whereas each product in \(G_w\) is local in
at least one pair of module inputs, which may vary from term to term.
The phase is that of~\eqref{eq:mix-transform}. A square \(Q\) counts
once, while \(U\odot V\) denotes two ordered products. All coefficients
are \(\pm1\). 

\paragraph{The six algebra-valued maps, common to both solutions.}
\begingroup\small\setlength{\jot}{2pt}
\thinmuskip=2.25mu
\begin{align*}
 H_{\rm AAMM}&=[04,14,34]\odot[13,23,34]\,,\\[3pt]
 H_{\rm AMAM}&=-[02,04,34]\odot[02,24,34]+[02,12,24]\odot[04,24,34]+Q(02,24,34)+[04,14,34]\odot[12,13,34]\\*
 &\quad{}-[04,14,34]\odot[12,24,34]+[12,14,34]\odot[12,24,34]-Q(12,24,34)\,,\\[3pt]
 H_{\rm AMMA}&=-[02,03,04]\odot[02,12,23]+[02,03,23]\odot[02,12,23]-[02,04,12]\odot[12,23,24]\\*
 &\quad{}-[02,04,24]\odot[02,12,24]-Q(02,12,23)+Q(02,12,24)+[04,12,14]\odot[12,23,24]\,,\\[3pt]
 H_{\rm MAAM}&=[01,02,04]\odot[02,24,34]-Q(01,02,24)+[01,02,24]\odot[01,04,24]\\*
 &\quad{}+Q(01,02,34)-[01,02,34]\odot[01,04,34]\,,\\[3pt]
 H_{\rm MAMA}&=-[01,04,24]\odot[01,02,24]+[02,23,24]\odot[01,02,04]+Q(01,02,24)+[01,03,04]\odot[01,13,23]\\*
 &\quad{}-[01,03,04]\odot[01,02,23]+[01,03,23]\odot[01,02,23]-Q(01,02,23)\,,\\[3pt]
 H_{\rm MMAA}&=[01,03,04]\odot[01,12,13]\,.
\end{align*}
\endgroup

\paragraph{The four module-valued maps of \(I_{88}\).}
\begingroup\small\setlength{\jot}{2pt}
\thinmuskip=2.25mu
\begin{align*}
 G^{88}_{\rm AMMM}&=Q(02,12,23)-[02,12,23]\odot[03,12,23]+[02,12,23]\odot[03,12,34]\\*
 &\quad{}-Q(02,12,34)+[02,12,34]\odot[02,23,34]\,,\\[3pt]
 G^{88}_{\rm MAMM}&=-Q(01,02,23)+[01,02,23]\odot[01,03,23]-[01,02,23]\odot[01,03,34]+Q(01,02,34)\\*
 &\quad{}+[01,02,34]\odot[02,23,34]+[01,03,34]\odot[01,13,23]-[01,14,34]\odot[13,23,34]\,,\\[3pt]
 G^{88}_{\rm MMAM}&=Q(12,24,34)-[12,24,34]\odot[12,14,34]+[12,24,34]\odot[01,14,34]-Q(01,24,34)\\*
 &\quad{}-[01,24,34]\odot[01,12,24]-[01,14,34]\odot[12,13,34]+[01,03,34]\odot[01,12,13]\,,\\[3pt]
 G^{88}_{\rm MMMA}&=-Q(12,23,24)-[12,23,24]\odot[12,14,23]+[12,23,24]\odot[01,14,23]\\*
 &\quad{}+Q(01,23,24)-[01,23,24]\odot[01,12,24]\,.
\end{align*}
\endgroup

\paragraph{The four module-valued maps of \(I_{76}\).}
\begingroup\small\setlength{\jot}{2pt}
\thinmuskip=2.25mu
\begin{align*}
 G^{76}_{\rm AMMM}&=[02,12,23]\odot[03,23,34]\,,\\[3pt]
 G^{76}_{\rm MAMM}&=[01,02,23]\odot[03,23,34]+[01,03,34]\odot[01,13,23]+Q(01,13,23)-[01,13,23]\odot[01,13,34]\\*
 &\quad{}-[01,14,34]\odot[13,23,34]+[01,23,34]\odot[13,23,34]-Q(13,23,34)\,,\\[3pt]
 G^{76}_{\rm MMAM}&=-[12,24,34]\odot[01,12,14]-[01,14,34]\odot[12,13,34]-Q(12,13,34)+[12,13,34]\odot[01,13,34]\\*
 &\quad{}+[01,03,34]\odot[01,12,13]-[01,12,34]\odot[01,12,13]+Q(01,12,13)\,,\\[3pt]
 G^{76}_{\rm MMMA}&=-[12,23,24]\odot[01,12,14]\,.
\end{align*}
\endgroup

\paragraph{Further restrictions on the labels.}
Our guiding principles do not require the following two restrictions; rather, they specify the restricted class used in constructing the solutions:
\begin{itemize}
\item Each label \(kl\) (\(k<l\)) joins points separated by one
or two module steps, \(f(l)-f(k)\in\{1,2\}\). Equivalently, the
two points belong to different chains after cutting at all three
module slots. For \(AAMM\), the allowed labels are
\(03,13,23,04,14,24,34\).
\item In a noncrossing triangle, no two chords have interlaced
endpoints around the circle (though chords may share an endpoint).
This condition is imposed separately in each spinor plane: it concerns
intersections of chords with one another, whereas the locality
test asks whether each chord joins the two chains.
\end{itemize}
Both solutions obey these restrictions. 

\subsection{Counting contractions}
\label{subsec:count88}
Neither solution suffers from the clone problem, yet some vertices (or specific terms thereof) turn out to be more local than expected on general grounds. Let \(r<s<t\) denote the three module slots, including the paired output
when appropriate. In the table below, the first three count columns list the number of products
local in the indicated pair alone, while the last three list the products
local in precisely the indicated two pairs. All counts refer to
the displayed expansions.
\begingroup\small
\setlength{\arraycolsep}{4pt}\renewcommand{\arraystretch}{1.12}
\[
\begin{array}{c|c|c|r|rrr|rrr}
 & w & r,s,t & \text{terms} & rs & rt & st & rs,rt & rs,st & rt,st\\ \hline
 \text{both}&{\rm AAMM}&0,3,4&2&0&0&0&0&0&2\\
 &{\rm AMAM}&0,2,4&12&0&0&6&0&0&6\\
 &{\rm AMMA}&0,2,3&12&0&0&6&0&6&0\\
 &{\rm MAAM}&0,1,4&8&0&0&6&0&2&0\\
 &{\rm MAMA}&0,1,3&12&0&0&6&0&6&0\\
 &{\rm MMAA}&0,1,2&2&0&0&0&0&2&0\\
 \hline
 I_{88}&{\rm AMMM}&2,3,4&8&3&3&0&2&0&0\\
 &{\rm MAMM}&1,3,4&12&3&3&0&4&0&2\\
 &{\rm MMAM}&1,2,4&12&0&3&3&2&0&4\\
 &{\rm MMMA}&1,2,3&8&0&3&3&0&0&2\\
 \hline
 I_{76}&{\rm AMMM}&2,3,4&2&0&0&0&0&2&0\\
 &{\rm MAMM}&1,3,4&12&3&0&3&2&2&2\\
 &{\rm MMAM}&1,2,4&12&3&0&3&2&2&2\\
 &{\rm MMMA}&1,2,3&2&0&0&0&0&2&0\\
 \hline
\end{array}
\]
\endgroup
For instance, all twelve products of \(AMAM\) are local in \((24)\),
and six are also local in \((04)\). The six algebra kernels account for \(48\)
products in either solution. Counting only module-valued maps, \(I_{88}\)
contains \(24\) products local in a single pair and \(16\) local
in two pairs, whereas for \(I_{76}\) these numbers are \(12\) and \(16\), respectively.
The difference in total term count stems entirely from \(AMMM\) and its mirror \(MMMA\).

\subsection{A single vertex principle}
As discussed in \cite{Sharapov:2026dyk}, a desirable property of any family of structure maps is that all maps can be reconstructed from a single seed vertex via simple relations. While there are underlying mathematical structures responsible for the identities below, let us simply list the relations for the solution $\mathbf{88}$. Taking $AMMM$ as the seed vertex,
\[
 G_{\rm AMMM}(b,X,Y,Z\mid a)
 =[X-b,X,Y]\odot[Z,Z+a,Y]+Q(X-b,Y,Z)-Q(X,Y,Z)\,,
\]
one verifies that
\begin{align*}
 G_{\rm MMMA}(X,Y,Z,a\mid b)
 &=-G_{\rm AMMM}(-a,Z,Y,X\mid-b)\,,\\
 H_{\rm AAMM}(a,b,X,Y\mid Z)
 &=G_{\rm AMMM}(b,X,Y,Z\mid a)-G_{\rm AMMM}(b,X,Y,Z\mid0)\,,\\
 H_{\rm MMAA}(Y,Z,a,b\mid X)
 &=H_{\rm AAMM}(a,b,X,Y\mid Z)\,,\\
 H_{\rm MAAM}(Z,a,b,X\mid Y)
 &=G_{\rm AMMM}(b,X,Y,Z\mid a)-G_{\rm AMMM}(b,X,Y,Z+a\mid0)\,,
\end{align*}
and, consequently, the remaining five maps read
\begin{align*}
 G_{\rm MAMM}(X,b,Y,Z\mid a)
 &=-G_{\rm AMMM}(-b,X,Y,Z\mid a)\\
 &\quad-H_{\rm AAMM}(a,b,Y,X\mid Z)-H_{\rm AAMM}(-a,b,Y,Z\mid X)\,,\\
 G_{\rm MMAM}(Y,Z,a,X\mid b)
 &=G_{\rm AMMM}(a,X,Z,Y\mid-b)\\
 &\quad+H_{\rm AAMM}(a,-b,X,Y\mid Z)+H_{\rm AAMM}(a,b,Y,X\mid Z)\,,\\
 H_{\rm AMAM}(a,X,b,Y\mid Z)
 &=-H_{\rm AAMM}(a,-b,X,Y\mid Z)\\
 &\quad-H_{\rm AAMM}(a,b,Y,X\mid Z)-H_{\rm MAAM}(X,-a,b,Y\mid Z)\,,\\
 H_{\rm MAMA}(Z,a,X,b\mid Y)
 &=-H_{\rm MAAM}(Z,a,-b,X\mid Y)\\
 &\quad-H_{\rm AAMM}(a,b,Y,X\mid Z)-H_{\rm AAMM}(-a,b,Y,Z\mid X)\,,\\
 H_{\rm AMMA}(b,Y,Z,a\mid X)
 &=H_{\rm AAMM}(a,-b,X,Y\mid Z)\\
 &\quad+H_{\rm MAAM}(Z,a,b,Y\mid X)+H_{\rm AAMM}(-a,b,Y,Z\mid X)\,.
\end{align*}
The only notable difference between solutions $\mathbf{88}$ and $\mathbf{76}$ is that $\mathbf{76}$ satisfies slightly fewer relations.

\subsection{Dualities, shuffles, and symmetries}
There are numerous relations among the vertices, which are generated by $6$ basic identities. The first is of duality type:
\begin{equation}\label{eq:g180-duality}
 H_{\rm MMAA}(Y,Z,a,b\mid X)=H_{\rm AAMM}(a,b,X,Y\mid Z)\,.
\end{equation}
Two other generators involve four terms:
\begin{equation}\label{eq:g180-sign}
\begin{aligned}
 &G_{\rm AMMM}(b,X,Y,Z\mid a)-H_{\rm AAMM}(a,b,X,Y\mid Z)\\
={}&G_{\rm AMMM}(b,X,Y,Z\mid -a)-H_{\rm AAMM}(-a,b,X,Y\mid Z)\,,
\end{aligned}
\end{equation}
\begin{equation}\label{eq:g180-swap}
\begin{aligned}
 &G_{\rm AMMM}(b,X,Y,Z\mid a)-H_{\rm AAMM}(a,b,X,Y\mid Z)\\
={}&G_{\rm AMMM}(b,X,Z,Y\mid a)-H_{\rm AAMM}(a,b,X,Z\mid Y)\,.
\end{aligned}
\end{equation}
Finally, there are $3$ shuffle-like relations:
\begin{align}
0={}&G_{\rm MAMM}(X,b,Y,Z\mid a)+G_{\rm AMMM}(-b,X,Y,Z\mid a)\notag\\
 &+H_{\rm AAMM}(a,b,Y,X\mid Z)+H_{\rm AAMM}(-a,b,Y,Z\mid X)\,,\label{eq:g180-a}\\[4pt]
0={}&-H_{\rm AMMA}(b,Y,Z,a\mid X)+H_{\rm MMAA}(Y,Z,a,-b\mid X)\notag\\
 &+H_{\rm MAAM}(Z,a,b,Y\mid X)+H_{\rm AAMM}(-a,b,Y,Z\mid X)\,,\label{eq:g180-x}\\[4pt]
0={}&H_{\rm MAMA}(Z,a,X,b\mid Y)+H_{\rm MAAM}(Z,a,-b,X\mid Y)\notag\\
 &+H_{\rm MMAA}(X,Z,a,b\mid Y)+H_{\rm MMAA}(Z,X,-a,b\mid Y)\,.\label{eq:g180-y}
\end{align}

\subsection{Symbols}
The AS frame simplifies every algebraic operation, though occasionally it is useful to pass back to oscillator symbols expressed as functions of $p_{ij}$; this subsection provides the explicit conversion rules. Throughout, we suppress the overall factor of
\(k\bar k\). 
Each spinor plane contributes one copy of the closed simplex
\[
 \triangle=\{(s,t)\mid s,t\geq 0,\ s+t\leq 1\}\,,\qquad
 \int_{\triangle^2}=\int_0^1ds\int_0^{1-s}dt
                 \int_0^1d\bar s\int_0^{1-\bar s}d\bar t\,.
\]
For example, for the two triangles appearing in $AAMM$, the exponents are
\begin{align*}
 E_{04,14,34}&=p_{12}+p_{13}+p_{14}+p_{23}+p_{24}+p_{34}
                +s(p_{01}-p_{12}-p_{13}-p_{14})\\
 &\quad+t(p_{01}+p_{02}+p_{03}-p_{14}-p_{24}-p_{34})\,,\\
 E_{13,23,34}&=p_{01}-p_{04}-p_{14}+p_{23}
                +s(p_{02}+p_{12}-p_{23}-p_{24})\\
 &\quad+t(p_{02}+p_{03}+p_{04}+p_{12}+p_{13}+p_{14})\,.
\end{align*}
A bar replaces \((p_{ij},s,t)\) with \((\bar p_{ij},\bar s,\bar t)\).
The complete symbol of the two-product kernel reads
\begin{equation}\label{eq:sy88-seed}
 \begin{aligned}
 F_{\rm AAMM}=\int_{\triangle^2}\Big\{&
 (p_{12}+p_{13})(\bar p_{02}+\bar p_{12})\,
 e^{E_{04,14,34}+\bar E_{13,23,34}}\\
 &+(p_{02}+p_{12})(\bar p_{12}+\bar p_{13})\,
 e^{E_{13,23,34}+\bar E_{04,14,34}}\Big\}\,.
 \end{aligned}
\end{equation}
In the first term, the barred exponent contains no
\(\bar p_{34}\); in the second term, the unbarred exponent contains no
\(p_{34}\). This explicitly illustrates locality in the input pair \((34)\)
without requiring either sector to be local individually.

\subsubsection*{A table of symbols for both representatives}

The same rule applies to every input ordering. Let \(a,b,c\) now stand
for pair labels, each of the form \(ij=q_i+q_j\). The single-plane
symbol assigned to a triangle is
\begin{align}
 E_{a,b,c}&=(1-s-t)E_a+sE_b+tE_c\,,\notag\\
 I_{a,b,c}&=\int_{\triangle}ds\,dt\,
       \bigl(N_{a,b,c}-\delta_{a,b,c}(2+E_{a,b,c})\bigr)e^{E_{a,b,c}}\,.
 \label{eq:sy88-I}
\end{align}
In the expressions for \(H_w\) and \(G_w\) in Section~\ref{subsec:list88}, keep every numerical coefficient
and replace each product by
\begin{equation}\label{eq:sy88-rule}
 [a,b,c]\overline{[d,e,f]}\ \longmapsto\ I_{a,b,c}\,\bar I_{d,e,f}\,.
\end{equation}
In particular, the square \(Q(a,b,c)\) involves independent integrations
in the two planes. The entries \(E_{ij}\) below are indexed by
\emph{points}, whereas the contractions \(p_{ij}\) on the right are indexed
by oscillator slots.
\begingroup\small\setlength{\arraycolsep}{4pt}
\[
 \begin{array}{c|l@{\qquad}c|l}
 a&E_a&a&E_a\\ \hline
01 & -p_{02}-p_{03}-p_{04}+p_{23}+p_{24}+p_{34} & 13 & p_{01}-p_{04}-p_{14}+p_{23}\\
02 & -p_{03}-p_{04}+p_{12}+p_{34} & 14 & p_{01}+p_{23}+p_{24}+p_{34}\\
03 & -p_{04}+p_{12}+p_{13}+p_{23} & 23 & p_{01}+p_{02}-p_{04}+p_{12}-p_{14}-p_{24}\\
04 & p_{12}+p_{13}+p_{14}+p_{23}+p_{24}+p_{34} & 24 & p_{01}+p_{02}+p_{12}+p_{34}\\
12 & p_{01}-p_{03}-p_{04}-p_{13}-p_{14}+p_{34} & 34 & p_{01}+p_{02}+p_{03}+p_{12}+p_{13}+p_{23}
 \end{array}
\]
\endgroup
The following table provides \(N=N_{a,b,c}\) and
\(\delta=\delta_{a,b,c}\) for the \(44\) triangles of the two
local presentations, including the reflected words. An odd permutation
of the three labels multiplies both entries by \(-1\), while relabeling the
simplex weights simultaneously leaves the exponential unchanged.
\begingroup\small\setlength{\arraycolsep}{4pt}
\[
 \begin{array}{c|lr@{\qquad}c|lr}
 (a,b,c)&N&\delta&(a,b,c)&N&\delta\\ \hline
01,02,04 & -p_{23}-p_{24} & 0 & 02,04,12 & p_{13}+p_{14} & 0\\
01,02,23 & -p_{02}+p_{24} & 0 & 02,04,24 & -p_{12}-p_{34} & -1\\
01,02,24 & -p_{02} & 0 & 02,04,34 & -p_{12} & -1\\
01,02,34 & -p_{02}-p_{23} & 0 & 02,12,23 & -p_{01}+p_{14} & 0\\
01,03,04 & -p_{24}-p_{34} & 0 & 02,12,24 & -p_{01} & 0\\
01,03,23 & p_{04} & -1 & 02,12,34 & -p_{01}-p_{13} & 0\\
01,03,34 & -p_{02}-p_{03} & 0 & 02,23,24 & p_{04} & 0\\
01,04,24 & -p_{34} & -1 & 02,23,34 & p_{12} & 1\\
01,04,34 & -p_{23} & -1 & 02,24,34 & p_{03} & 0\\
01,12,13 & p_{03}-p_{34} & 0 & 03,12,23 & -p_{04} & 1\\
01,12,14 & p_{03}+p_{04} & 0 & 03,12,34 & -p_{01}+p_{03} & 0\\
01,12,24 & p_{34} & 1 & 03,23,34 & -p_{01}-p_{02} & 0\\
01,12,34 & p_{03} & 1 & 04,12,14 & -p_{13}-p_{14} & 0\\
01,13,23 & p_{02}-p_{24} & 0 & 04,14,34 & -p_{12}-p_{13} & 0\\
01,13,34 & p_{23} & 1 & 04,24,34 & -p_{13}-p_{23} & 0\\
01,14,23 & p_{02}-p_{04} & 0 & 12,13,34 & -p_{03}-p_{13} & 0\\
01,14,34 & p_{02}+p_{03} & 0 & 12,14,23 & -p_{01} & -1\\
01,23,24 & p_{04}-p_{24} & 0 & 12,14,34 & -p_{01} & -1\\
01,23,34 & -p_{02} & 1 & 12,23,24 & p_{04}+p_{14} & 0\\
01,24,34 & p_{03}-p_{23} & 0 & 12,23,34 & p_{01} & 1\\
02,03,04 & -p_{34} & 0 & 12,24,34 & p_{03}+p_{13} & 0\\
02,03,23 & p_{04}-p_{12} & -1 & 13,23,34 & -p_{02}-p_{12} & 0
 \end{array}
\]
\endgroup
Alternatively, to obtain \(MMAA,MAMA,MMMA,MMAM\) from their reflected
counterparts, one applies the following substitution in both sectors of the
completed symbol
\begin{equation}\label{eq:sy88-reflection}
 p_{0i}\longmapsto-p_{0,5-i}\,,\qquad
 p_{ij}\longmapsto p_{5-j,5-i}\quad(1\leq i<j\leq4)
\end{equation}
and multiplies the result by \(+1\) for an algebra output and by \(-1\) for
a module output.

\section{Contact terms from quartic vertices}
\label{app:contact}
Of the \(76\) products of triangle indicators in \(I_{76}\), \(48\) have algebra
output and do not enter the direct zero-form source. We retain the
remaining \(28\) products in their original form, prior to applying any
triangle identities or summing over background placements. Two separate
questions arise: whether a given product contributes to the constant-oscillator
component of the source, and whether its radial integral diverges.

The answer is as follows. Twelve products contribute to
\(P^{(0)}_{AA'}\), and only four exhibit a divergent vierbein integral.
In each of these four cases, a single spin-connection term cancels the
pole of the vierbein, so the full background connection yields a convergent
radial integral for every one of the \(28\) products individually. Upon restricting to external scalar legs, $20$ terms cancel in pairs, while the remaining $8$ are evaluated below. 

\paragraph{The three kinds of triangles.} We treat the vertices term by term, as all essential properties can be identified directly in the AS frame. Let \(j=0,1,2,3\) count the module inputs to the left of the background insertion,
so that the input orderings are \(AMMM\), \(MAMM\), \(MMAM\), and \(MMMA\). On the five ordered points \(q_0,\dots,q_4\) of a single spinor plane, set
\[
 [ij,kl,mn]=\Delta_0(q_i+q_j,q_k+q_l,q_m+q_n)\,,\qquad
 h=q_{j+1}-q_j\,,\qquad y=q_0-q_4\,.
\]
Here \(h\) is the algebra momentum and \(y\) is the output oscillator.
The three sums \(q_{i-1}+q_i\) with \(1\le i\le4\) and \(i\ne j+1\),
taken in order, are denoted by \(X,Y,Z\); they are dual to the three module
momenta \(p_1,p_2,p_3\) independently of \(j\). In each plane, the AS transform involves the measure
\(d^2X\,d^2Y\,d^2Z/(2\pi)^2\) and the phase
\begin{align*}
 \Phi_j&=(X-Y)\cdot(Z-Y)+K\cdot y+
       (B_j+(-1)^j y)\cdot h+X\cdot p_1+Y\cdot p_2+Z\cdot p_3\,,\\
 K&=X-Y+Z\,,\qquad (B_0,B_1,B_2,B_3)=(K,X+Y-Z,-X+Y+Z,K)\,.
\end{align*}

Since we are interested in the scalar source ($y$-dependence) and in $\Omega$ as an algebra input ($h$-dependence), we must set $y=h=0$, possibly after taking one or two derivatives with respect to them. Setting $y=h=0$ can cause the triangle in the corresponding $\Delta$-function to degenerate, leaving three distinct possibilities, which we denote by \(S,W,T\):
\begin{itemize}
\item \(S\) collapses at \(h=0\) for arbitrary \(y\) and thus requires at least one background derivative in its own plane;
\item \(W\) collapses at \(y=0\) for arbitrary \(h\), so its contribution to \(P^{(0)}\) vanishes even after differentiating with respect to \(h\) (though an output derivative can still yield a nonzero trace);
\item \(T\) reduces to \([X,Y,Z]\) at \(h=y=0\), which is the only case where a nondegenerate triangle remains.
\end{itemize}

To read off the labels at \(h=y=0\), set \(X=a+b\), \(Y=b+c\), and \(Z=c+a\).
The point sequences for \(j=0,1,2,3\) reduce, respectively, to
\((a,a,b,c,a)\), \((a,b,b,c,a)\), \((a,b,c,c,a)\), and \((a,b,c,a,a)\).
Retaining \(h\) and \(y\) before taking the limit reveals which step causes the area to vanish.
For example, at \(j=1\) one finds
\[
\begin{array}{c|c|c|l}
 &\text{labels}&\text{arguments}&\text{defining property}\\ \hline
 S &[01,13,23]&(X,Y-h,Y)&\text{collapses at }h=0\text{ for every }y\\
 W &[01,03,34]&(X,Z+y,Z)&\text{collapses at }y=0\text{ for every }h\\
 T &[01,13,34]&(X,Y-h,Z)&\text{has all three letters at }h=y=0
\end{array}
\]
Commuting the Klein operators to the right leaves \(C_1,\pi C_2,C_3\) and
\(\pi^j\Omega\), with the common outgoing \(\bar k\) suppressed.
With \(D_{hA}=-\partial/\partial h^A\) and
\(D_{\bar h B}=-\partial/\partial\bar h^B\), the vierbein and the
two spin connections correspond to the differential operators
\[
 e\ \longmapsto\ \tfrac{(-1)^j}{2}D_{hA}D_{\bar h B}\,,\qquad
 \omega\ \longmapsto\ -\tfrac i4 D_{hA}D_{hB}\,,\qquad
 \bar\omega\ \longmapsto\ \tfrac i4D_{\bar h A}D_{\bar h B}\,.
\]
We set \(h=\bar h=0\) after acting on the kernel, and put
\(P^{(0)}_{AB}=P_{AB}|_0\) and
\(T_{\rm tr}=\partial^A\bar\partial^B P_{AB}|_0\), where the subscript zero
now denotes evaluation at vanishing output oscillators. Integrating the covariant
derivative by parts, the ordered integrand density reads
\begin{equation}\label{sc76:kg}
 \mathcal K(z)=\frac{e^{-E_4z}}{2z^3}
 \left[(izk_4^A\bar k_4^B-i\epsilon^{AB})P^{(0)}_{AB}-T_{\rm tr}\right]\,.
\end{equation}
The three incoming factors of \(z\) cancel \(z^{-3}\). A \(W\) factor
annihilates \(P^{(0)}\), whereas an output derivative in \(T_{\rm tr}\) can
differentiate its vanishing area. An \(S\) factor requires a background
derivative in its own plane; in particular, only the vierbein can
act on a square \(S\bar S\).

\paragraph{Reading the table.}
For generic momenta satisfying \(q_{12},q_{23}>0\), the two triples yield
the small-\(z\) expansion at fixed phases
\begin{equation}\label{sc76:rb}
 (\mathcal K_e,\mathcal K_\omega,\mathcal K_{\bar\omega})
 =\frac{\boldsymbol r}{2z A_{ij}}+
   \frac{\boldsymbol b}{8}\log\frac{z_*}{z}+O(1)\,,\qquad
 A_{ij}=2\bigl(E_i+E_j+\operatorname{Re}(w_i\cdot w_j)\bigr)\,.
\end{equation}
Here \(z_*>0\) is an arbitrary reference scale, and the pair \(ij\) is indicated
only when the two triangles share a common end; a dash denotes a bounded
density. The last column of Table~\ref{it76:table} records the fate of each term upon
summing over the four background placements at fixed ordering of \(C_1,C_2,C_3\),
where a row number identifies the canceling partner on scalar inputs.
For instance, at \(\mathbf k_1=\mathbf k_3=0\) and \(E_2=E_4=1/2\),
rows 1 and 3 yield \(-\log(2)/8\) and \(+\log(2)/8\) individually.

\begin{table}[!htbp]
\centering
\begingroup\footnotesize\setlength{\tabcolsep}{2.6pt}\renewcommand{\arraystretch}{1.13}
\begin{tabular}{@{}rrlcccccrc@{}}
\hline
Row&\(j\)&Signed product&Type&\(P^{(0)}\)&\(ij\)&\(\boldsymbol r\)&\(\boldsymbol b\)&\(\sum b\)&Scalars\\
\hline
1&\(0\)&\(+[02,12,23]\overline{[03,23,34]}\)&\(S\bar W\)&\(0\)&\(\text{--}\)&\((0,0,0)\)&\((0,0,0)\)&\(0\)&3\\
2&&\(+[03,23,34]\overline{[02,12,23]}\)&\(W\bar S\)&\(0\)&\(\text{--}\)&\((0,0,0)\)&\((0,0,0)\)&\(0\)&4\\
\hline
3&\(1\)&\(+[01,02,23]\overline{[03,23,34]}\)&\(S\bar W\)&\(0\)&\(\text{--}\)&\((0,0,0)\)&\((0,0,0)\)&\(0\)&1\\
4&&\(+[03,23,34]\overline{[01,02,23]}\)&\(W\bar S\)&\(0\)&\(\text{--}\)&\((0,0,0)\)&\((0,0,0)\)&\(0\)&2\\
5&&\(+[01,03,34]\overline{[01,13,23]}\)&\(W\bar S\)&\(0\)&\(23\)&\((0,0,0)\)&\((-2,0,1)\)&\(-1\)&22\\
6&&\(+[01,13,23]\overline{[01,03,34]}\)&\(S\bar W\)&\(0\)&\(23\)&\((0,0,0)\)&\((-2,1,0)\)&\(-1\)&23\\
7&&\(+[01,13,23]\overline{[01,13,23]}\)&\(S\bar S\)&\(e\)&\(23\)&\((0,0,0)\)&\((2,0,0)\)&\(2\)&26\\
8&&\(-[01,13,23]\overline{[01,13,34]}\)&\(S\bar T\)&\(e,\omega\)&\(23\)&\((0,0,0)\)&\((0,1,0)\)&\(1\)&kept\\
9&&\(-[01,13,34]\overline{[01,13,23]}\)&\(T\bar S\)&\(e,\bar\omega\)&\(23\)&\((0,0,0)\)&\((0,0,1)\)&\(1\)&kept\\
10&&\(-[01,14,34]\overline{[13,23,34]}\)&\(W\bar S\)&\(0\)&\(12\)&\((0,0,0)\)&\((2,0,-1)\)&\(1\)&17\\
11&&\(-[13,23,34]\overline{[01,14,34]}\)&\(S\bar W\)&\(0\)&\(12\)&\((0,0,0)\)&\((2,-1,0)\)&\(1\)&18\\
12&&\(+[01,23,34]\overline{[13,23,34]}\)&\(T\bar S\)&\(e,\bar\omega\)&\(12\)&\((1,0,-1)\)&\((-6,0,7)\)&\(1\)&kept\\
13&&\(+[13,23,34]\overline{[01,23,34]}\)&\(S\bar T\)&\(e,\omega\)&\(12\)&\((1,-1,0)\)&\((-6,7,0)\)&\(1\)&kept\\
14&&\(-[13,23,34]\overline{[13,23,34]}\)&\(S\bar S\)&\(e\)&\(12\)&\((0,0,0)\)&\((-2,0,0)\)&\(-2\)&19\\
\hline
15&\(2\)&\(-[12,24,34]\overline{[01,12,14]}\)&\(S\bar W\)&\(0\)&\(\text{--}\)&\((0,0,0)\)&\((0,0,0)\)&\(0\)&27\\
16&&\(-[01,12,14]\overline{[12,24,34]}\)&\(W\bar S\)&\(0\)&\(\text{--}\)&\((0,0,0)\)&\((0,0,0)\)&\(0\)&28\\
17&&\(-[01,14,34]\overline{[12,13,34]}\)&\(W\bar S\)&\(0\)&\(12\)&\((0,0,0)\)&\((-2,0,1)\)&\(-1\)&10\\
18&&\(-[12,13,34]\overline{[01,14,34]}\)&\(S\bar W\)&\(0\)&\(12\)&\((0,0,0)\)&\((-2,1,0)\)&\(-1\)&11\\
19&&\(-[12,13,34]\overline{[12,13,34]}\)&\(S\bar S\)&\(e\)&\(12\)&\((0,0,0)\)&\((2,0,0)\)&\(2\)&14\\
20&&\(+[12,13,34]\overline{[01,13,34]}\)&\(S\bar T\)&\(e,\omega\)&\(12\)&\((0,0,0)\)&\((0,1,0)\)&\(1\)&kept\\
21&&\(+[01,13,34]\overline{[12,13,34]}\)&\(T\bar S\)&\(e,\bar\omega\)&\(12\)&\((0,0,0)\)&\((0,0,1)\)&\(1\)&kept\\
22&&\(+[01,03,34]\overline{[01,12,13]}\)&\(W\bar S\)&\(0\)&\(23\)&\((0,0,0)\)&\((2,0,-1)\)&\(1\)&5\\
23&&\(+[01,12,13]\overline{[01,03,34]}\)&\(S\bar W\)&\(0\)&\(23\)&\((0,0,0)\)&\((2,-1,0)\)&\(1\)&6\\
24&&\(-[01,12,34]\overline{[01,12,13]}\)&\(T\bar S\)&\(e,\bar\omega\)&\(23\)&\((1,0,-1)\)&\((-6,0,7)\)&\(1\)&kept\\
25&&\(-[01,12,13]\overline{[01,12,34]}\)&\(S\bar T\)&\(e,\omega\)&\(23\)&\((1,-1,0)\)&\((-6,7,0)\)&\(1\)&kept\\
26&&\(+[01,12,13]\overline{[01,12,13]}\)&\(S\bar S\)&\(e\)&\(23\)&\((0,0,0)\)&\((-2,0,0)\)&\(-2\)&7\\
\hline
27&\(3\)&\(-[12,23,24]\overline{[01,12,14]}\)&\(S\bar W\)&\(0\)&\(\text{--}\)&\((0,0,0)\)&\((0,0,0)\)&\(0\)&15\\
28&&\(-[01,12,14]\overline{[12,23,24]}\)&\(W\bar S\)&\(0\)&\(\text{--}\)&\((0,0,0)\)&\((0,0,0)\)&\(0\)&16\\
\hline
\end{tabular}
\endgroup
\caption{All 28 module-valued products in \(I_{76}\). The \(P^{(0)}\)
column lists the active insertions. Both triples are ordered as
\((e,\omega,\bar\omega)\) and include the displayed sign.
In the last column, a row number identifies the canceling partner,
and \emph{kept} marks a term surviving in the scalar answer.}
\label{it76:table}
\end{table}

\paragraph{Four-scalar contribution.} We introduced the phases $\theta_i$ into the plane waves to keep track of helicities; to project onto the scalar leg, we average over $\theta_i$. Equivalently, a scalar
descendant on leg \(i\) carries equal degrees \((n_i,n_i)\) in the two oscillators. 

Why do twenty products cancel? In the pairs \((7,26)\) and \((14,19)\), both derivatives must hit the two
collapsing areas; the remaining kernels then agree within each pair,
while the vierbein changes sign, so these four terms cancel for arbitrary
module inputs. The various cancellation mechanisms are summarized in the table below:
\begin{center}
\begin{tabular}{@{}l c p{0.59\linewidth}@{}}
\hline
Triangle types & Terms & Contribution to the four-scalar contact term\\
\hline
\(S\bar S\) & \(4\) & Two pairs cancel for arbitrary module inputs.\\[2pt]
\(S\bar W,\ W\bar S\) & \(16\) & Eight pairs cancel upon projection onto scalars.\\[2pt]
\(S\bar T,\ T\bar S\) & \(8\) & All eight terms survive the scalar projection.\\
\hline
\end{tabular}
\end{center}
For \(S\bar S\), both background derivatives must act on the two
vanishing areas. The kernels in each pair then agree, while commuting
the vierbein past one Klein operator reverses its sign, which
explains the cancellations of rows \((7,26)\) and \((14,19)\)
in Table~\ref{it76:table}. Each product containing \(W\) or \(\bar W\) gives \(P^{(0)}_{AB}=0\),
though an output derivative can still act on the vanishing area, so the trace
\(\partial^A\bar\partial^B P_{AB}|_{y=\bar y=0}\) can contribute.
For example, in rows 1 and 3 the vierbein traces cancel against each other.

\section{FDA vs.\ Noether}
\label{app:NoetherFDA}
The purpose of this appendix is to discuss the relation between the Noether procedure and the FDA approach, with a primary focus on higher-spin applications. 

Given that field interactions can involve higher derivatives (which is already true for a scalar field starting at quartic order, since quartic amplitudes are parameterized by two Mandelstam invariants, or two conformal cross-ratios in AdS/CFT) and that higher-spin symmetry mixes spins and derivatives, it is almost inevitable that higher-spin gravity contains an unbounded number of derivatives. If every vertex with fixed spins and external legs contains only finitely many derivatives, the theory is perturbatively local and standard field-theoretic techniques can be expected to apply. Conversely, when the number of derivatives remains unbounded even for fixed external legs, two scenarios arise: (i) the derivative expansion admits a well-defined notion of convergence, which simultaneously restricts admissible field redefinitions; or (ii) the derivative expansion does not (yet) admit a well-defined realization as an equivalence class of derivative series modulo field redefinitions. Chiral higher-spin gravity is perturbatively local, whereas for the AdS dual of vector models we have effectively been in regime~(ii), at least prior to the present work. 

To clarify the locality problem further, it is instructive to compare the conventional Noether procedure (see, e.g., \cite{Berends:1984rq}) with the FDA approach \cite{Vasiliev:1988sa}. The Noether procedure, which is most naturally formulated within the BV--BRST formalism (see, e.g., \cite{Barnich:1994db, Barnich:2000zw, Kaparulin:2012px}), constructs interactions order by order starting from a free action $S_2$ invariant under linearized gauge transformations $\delta_0$:
\begin{align}
    \delta S&=0= (\delta_0 +g\delta_1+\dots)(S_2+gS_3+g^2 S_4+\dots)= g(\delta_0 S_3+\delta_1 S_2)+\dots\,.
\end{align}
One usually assumes that the coupling constant $g$ counts the homogeneity degree in the fields: e.g., $S_3$ is cubic in the fields, $\delta_0 \Phi=\nabla \xi$ (suppressing indices), and $\delta_1 \Phi= R_1(\Phi,\xi)$, where $R_1$ is bilinear in its arguments. While $R_1$ encodes the structure constants of the higher-spin algebra, its Jacobi identity emerges only among the consistency conditions at order $g^2$. Consequently, prior to solving at least part of the quartic consistency conditions at order $g^2$, the underlying higher-spin algebra is not yet manifest; for the same reason, the field content organizes into a genuine higher-spin multiplet only at quartic order. By contrast, a major advantage of the FDA approach is that one works from the outset with objects transforming covariantly under the full higher-spin symmetry. The initial data for an FDA consist of a higher-spin algebra and its module---substantially more structure than a collection of free Fronsdal fields, which is all that enters $S_2$ and $\delta_0$. 

It is well known that the Noether procedure is cohomologically trivial unless locality restrictions are imposed \cite{Barnich:1993vg}: one can always push a perturbative deformation to the next order if arbitrary nonlocalities are permitted. Specifically, at cubic order, the consistency condition takes the form $\delta_0 S_3+ \delta_1 S_2=0$. Here, $\delta_1 S_2$ is proportional to the kinetic wave operator $E$ defining the free equations of motion (of the form $\square \Phi=0$ in flat space and $(\square+\Lambda)\Phi=0$ in $(A)dS$ for massless fields). Provided one is allowed to invert (or ``divide'' by) $E$, one can solve for $\delta_1$ starting from an arbitrary $S_3$, and similarly at all higher orders. 

Theories such as Yang--Mills theory and general relativity can be reconstructed via the Noether method only if the spaces of allowed vertices and gauge transformations are restricted to local ones, and vertices are quotiented out by local field redefinitions. Arbitrary nonlocal field redefinitions can trivialize any interaction; see Appendix~\ref{app:clones} for an explicit illustration. If the AdS dual of vector models is genuinely nonlocal in this sense, the Noether procedure cannot be applied unless one identifies a restricted class of nonlocal vertices and nonlocal field redefinitions yielding a nontrivial quotient. 

It is also well known that the FDA formulation can be derived directly from the BV--BRST formulation of a given theory and encodes the same BRST cohomology \cite{Barnich:2010sw,Barnich:2009jy}. Properly interpreted, the FDA formulation is the minimal model (in the sense of $L_\infty$-algebras) of the BV--BRST complex. Any apparent discrepancy between the FDA and BV--BRST approaches lies solely in the choice of perturbative expansion parameter: in the BV--BRST formalism, one typically expands in powers of the fields (or in the coupling constant counting field homogeneity), whereas in the FDA approach one expands in the arity of the $A_\infty$-/$L_\infty$-structure maps. 

The decisive step that gives the FDA formulation an edge over the standard BV--BRST setup is taking a known higher-spin algebra as the starting point. One can achieve the same effect within the BV--BRST framework by inserting the corresponding structure constants directly into the master action or BRST charge; conversely, within the FDA approach, one occasionally starts from free fields when the underlying algebra is not yet known, thereby mimicking the conventional Noether procedure.   

On the other hand, certain locality properties are less transparent in the FDA approach because it introduces infinitely many auxiliary fields encoding derivatives of unbounded order of the physical fields. These auxiliary fields are present from the very outset, already at the free level. Consequently, a generic $L_\infty$ structure map can generate an infinite series in derivatives---an artifact unrelated to higher-spin symmetry per se. The most prominent manifestation of this phenomenon is the clone problem, which is examined in detail in Appendix~\ref{app:clones}. Within the Noether procedure, by contrast, one does not introduce an unbounded number of derivatives without controlling admissible field redefinitions, which naturally prevents the clone problem from arising.

\section{The clone problem: fixing redefinitions}
\label{app:clones}
As should be clear from the main text and Appendix~\ref{app:NoetherFDA}, a convenient toy model for illustrating the clone problem is a single scalar field (or a collection of scalar fields, to avoid index symmetrizations). We take the scalars to be massive and work in flat space; extending the discussion to spinning fields on $(A)dS$ merely complicates the kinematics without introducing anything conceptually new, as the mass term mimics the effective mass-like terms of massless higher-spin fields in $(A)dS$.

\paragraph{Cubic interactions.} At the level of three-point interactions (or bilinear terms in the equations of motion), $a_0\phi^3$ represents a unique equivalence class of vertices, and all higher-derivative terms $a_k (\pl^k\phi)^2$ can be eliminated. Specifically, suppose the equation of motion reads
\begin{align}
    (\square +m^2)\phi&= a_0 \phi^2 +\sum_{k=1}^\infty\frac{a_k}{m^{2k}} (\pl^k \phi)^2\,.
\end{align}
Physically, there is a unique on-shell three-point amplitude (since all invariants $p_i\cdot p_j$ are fixed in terms of $m^2$), which is just a single coupling constant $\lambda$. Equivalently, all terms on the right-hand side are related by field redefinitions to $\phi^2$: for instance, $\phi\rightarrow \phi+\alpha \phi^2$ induces an extra $-\alpha\bigl(2(\pl \phi)^2-m^2 \phi^2\bigr)$ on the right-hand side. Using a field redefinition of the form
\begin{align}\label{nonlocalrep}
    \phi \rightarrow \phi+ \sum_{k=0}^\infty \frac{c_k}{m^{2k}}(\pl^k \phi)^2\,,
\end{align}
one can eliminate any clone with coefficient $a_k$. When infinitely many clones are present, the required field redefinition is itself nonlocal. Once arbitrary nonlocal redefinitions are permitted, one can even eliminate the local term $a_0\phi^2$, which is physically inadmissible. For completeness, expressing the original field $\phi$ in terms of the redefined field $\psi$, the formal redefinition removing $a_0\phi^2$ is
\[
\phi=\psi-\frac{a_0}{m^2}\sum_{k=0}^{\infty}\frac{2^k}{m^{2k}}(\partial^k\psi)^2\,,\qquad c_k=-\frac{2^ka_0}{m^2}\,.
\]
Modulo the free equations of motion, the resummed quadratic correction is $a_0(\square+m^2)^{-1}(\psi^2)$, so the nonlocal transformation can be written directly as
\[
\phi=\psi+a_0(\square+m^2)^{-1}(\psi^2)\,.
\]

\paragraph{Comparison with the FDA approach.} Normally, one sets $a_0=\lambda$ and $a_{k>0}=0$. In an FDA description, the corresponding vertex is $\mathcal{U}(\Omega,C,C)$. On shell, the zero-form $C$ packages an infinite tower of auxiliary fields $C^{A(k),A'(k)}\sim \nabla^{AA'}\dots\nabla^{AA'}\phi$. Consequently, unless additional conditions are imposed, a generic $\mathcal{U}(\Omega,C,C)$ vertex carries nonzero coefficients $a_k$ for all $k$. While the equations look formally consistent for any numerical sequence $a_k$, the resulting cubic amplitude is proportional to $\lambda=\sum_{k=0}^{\infty}\tfrac{a_k}{2^k}$, which can easily diverge without further constraints. Clearly, such formally consistent equations do not define a bona fide field theory unless $\lambda$ is finite and well defined. 

Whenever a local representative of the interaction exists (such as $a_0 \phi^2$) and the theory is local, one can ensure that $\mathcal{U}(\Omega,C,C)$ satisfies $a_{k>0}=0$. For arbitrary spins, three-point amplitudes and correlators always admit local interaction vertices; the local representative can be reached by applying a field redefinition $C\rightarrow C+ f(C,C)$ to $\mathcal{U}(\Omega,C,C)$, where $f(C,C)$ may include nonlocal terms of the type~\eqref{nonlocalrep}.

As an example directly relevant to the main text, consider a term proportional to $\exp[p_{23} +\bar{p}_{23}]$ in the symbol of the vertex $\mathcal{U}_1(\omega,C,C)$. Setting the first argument to the background connection $\Omega$ replaces it effectively with the vierbein $e^{AA'} y_A \bry_{A'}$. For fixed external and internal spins on the two $C$-fields, we encounter a derivative expansion of the form
\begin{align}
    \sum_k a_k C_{A(2s_1)B(k),B'(k)} C\fdu{A(2s_2)}{B(k),B'(k)}\sim \sum_k a_k \nabla_{BB'}\dots\nabla_{BB'} C_{A(2s_1)} \nabla^{BB'}\dots\nabla^{BB'}C_{A(2s_2)}\,.
\end{align}
The exact coefficients for specific choices of vertices were computed and analyzed in \cite{Boulanger:2015ova,Skvortsov:2015lja}, showing that vertices closely resembling the star-product are overly nonlocal and produce a divergent sum over $a_k$. Computing the corresponding correlator in AdS is more involved because momentum conservation alone cannot be used to eliminate contracted derivatives; instead, the correlator receives a contribution proportional to $\sum_k a_k c_k$, where the model-independent coefficients $c_k$ account for the noncommutativity of covariant derivatives.

It is worth emphasizing that these issues are not specific to scalar fields and carry over directly to higher-spin fields on $(A)dS$: (a) one can construct a formally consistent interaction encoding an arbitrary numerical sequence $a_k$, for which the physical amplitude or correlator---given by a weighted sum of the $a_k$---may diverge; and (b) each interaction admits infinitely many higher-derivative ``clones'' related to one another by field redefinitions involving arbitrarily many derivatives. 

Issue~(a) demonstrates that formal consistency---such as having an FDA---does not automatically yield a well-defined field theory. Issue~(b) is the root cause of~(a), as it permits infinitely many distinct-looking terms in the equations of motion that all contribute to the same physical observable.  

It is therefore essential to quotient out by the equivalence relation~(b), i.e., to select the lowest-derivative representative of each interaction and ensure that all physical amplitudes and correlators remain finite. In higher-spin gravities, the exact same mechanism operates, except that vertices and field redefinitions mix infinitely many fields; unfortunately, higher-spin symmetry by itself does not fix these field redefinitions.

Nevertheless, a key advantage of the FDA formulation is that it remains nontrivial even under highly nonlocal field redefinitions that lie well outside the class admissible in standard local field theory. Within the Noether or BV--BRST framework, the analogous situation arises once one fixes the component of the master action or BRST charge encoding the higher-spin algebra. This does not contradict \cite{Barnich:1993vg}, which essentially states that the Noether procedure is cohomologically trivial unless locality is imposed.

As shown by direct computation in \cite{Boulanger:2012bj}, evaluating Vasiliev's equations with the standard contracting homotopy generates infinitely many clones in the $\UU(\Omega,C,C)$ vertex whose net contribution $\sum_k a_k$ to the AdS/CFT correlator diverges, accounting for the puzzles encountered in \cite{Giombi:2009wh,Giombi:2010vg,Giombi:2012he}. 

\paragraph{Quartic interactions.} The next crucial case is that of quartic interactions. Consider four scalar fields $\phi_i$ with masses $m_i$ obeying the equation of motion
\begin{equation}
    (\Box+m_4^2)\phi_4
    =
    g\,V_4(\phi_1,\phi_2,\phi_3)+O(g^2)\,.
    \label{eq:scalar4-eom}
\end{equation}
We introduce the derivative contraction operators
\begin{equation}
    P_{ij}:=\partial_{x_i}\cdot\partial_{x_j}\,,
    \qquad
    x=P_{12}\,,\quad y=P_{13}\,,\quad z=P_{23}\,.
\end{equation}
The most general quartic interaction vertex (cubic in the source fields) is then parameterized as
\begin{equation}
\begin{split}
    V_4(\phi_1,\phi_2,\phi_3)
    &=
    \left.
    F_4(P_{12},P_{13},P_{23})
    \phi_1(x_1)\phi_2(x_2)\phi_3(x_3)
    \right|_{x_i=X}\,,\\
    F_4(x,y,z)
    &=
    \sum_{a,b,c\geq0}f_{abc}\,x^a y^b z^c\,.
\end{split}
\label{eq:scalar-general-cubic-symbol}
\end{equation}
The three nonnegative integers $(a,b,c)$ count the numbers of contracted derivative pairs between the field pairs $(1,2)$, $(1,3)$, and $(2,3)$, respectively.

\paragraph{Field redefinitions and the principal ideal.} Consider a perturbative field redefinition of the form
\begin{equation}
    \phi_4
    =
    \varphi_4+
    g\,\mathcal V_{R_4}(\varphi_1,\varphi_2,\varphi_3)
    +O(g^2)\,,
\end{equation}
where $R_4(x,y,z)$ is a polynomial in the same three contraction variables. Substituting this redefinition into~\eqref{eq:scalar4-eom} shifts the vertex symbol as
\begin{equation}
    F_4\longmapsto
    F_4-(\Box_{\mathrm{tot}}+m_4^2)R_4\,,
\end{equation}
where the total d'Alembertian $\Box_{\mathrm{tot}}$ acts on the product of the three input fields. Modulo the free equations of motion,
\begin{equation}
\begin{split}
    \Box_{\mathrm{tot}}+m_4^2
    &=
    \sum_{i=1}^3\Box_i
    +2(P_{12}+P_{13}+P_{23})+m_4^2
    \\
    &\simeq
    2(x+y+z)-m_1^2-m_2^2-m_3^2+m_4^2\,.
\end{split}
\end{equation}
Defining the mass-dependent constant
\begin{equation}
    c_4:=
    \frac{m_1^2+m_2^2+m_3^2-m_4^2}{2}\,,
\end{equation}
the action of a field redefinition takes the algebraic form
\begin{equation}
    F_4(x,y,z)\longmapsto
    F_4(x,y,z)-2(x+y+z-c_4)R_4(x,y,z)\,.
    \label{eq:scalar-general-redefinition}
\end{equation}
Consequently, the space of inequivalent polynomial vertices is given by the quotient ring
\begin{equation}
    \mathcal Q_4
    =
    \frac{\mathbb R[x,y,z]}
    {(x+y+z-c_4)}\,.
    \label{eq:scalar-general-quotient}
\end{equation}
The field-redefinition ideal is thus principal, generated by a single linear polynomial. Dividing $F_4(x,y,z)$ by $(x+y+z-c_4)$ yields the explicit decomposition
\begin{equation}
\begin{split}
    F_4(x,y,z)
    ={}&
    F_4(x,y,c_4-x-y)
    +(x+y+z-c_4)G_4(x,y,z)\,.
\end{split}
\end{equation}
Hence, a unique representative independent of $z$ is given by
\begin{equation}
    F_4^{\mathrm{red}}(x,y)
    =
    F_4(x,y,c_4-x-y)\,.
    \label{eq:scalar-general-reduced}
\end{equation}
This is precisely how we resolve the clone problem in the main text via $(ij)$-locality: namely, by ensuring that there are no (infinitely many) contractions between at least one pair $(ij)$ of zero-forms $C$.

\section{Quintic}
\label{app:Quintic}
In this appendix, we present an explicit example of a quintic vertex. The simplest mixed quintic components belong to $M^{2,1}_5$ of type $AAMMM$ and $AMMMM$, corresponding to $\VV(\omega,\omega,C,C,C)$ and $\UU(\omega,C,C,C,C)$, respectively. We adopt the same notation as for the quartic vertices. First, the two kernels are related by a simple duality:
\begin{equation}\label{eq:I76-quintic-cut}
 G_{\rm AMMMM}(q;\bar q)=
 H_{\rm AAMMM}(-q_5,q_0,q_1,q_2,q_3,q_4;\,
                \bar q_5,\bar q_0,\bar q_1,\bar q_2,\bar q_3,\bar q_4)\,.
\end{equation}
Label the AS points $q_0,\dots,q_5$ in the order dictated by the word under
consideration, and write $ij=q_i+q_j$ and
$\widehat{ij}=q_i-q_j$ inside triangle brackets. Recall that the quartic seed reads
\[
 H^{76}_{\rm AAMM}
 =[13,23,34]\,\overline{[14,34,04]}+\overline{[13,23,34]}\,[14,34,04]\,.
\]
In terms of these brackets, the two quintic kernels take the form
\begin{align*}
 H_{\rm AAMMM}
 &=-\overline{[13,23,34]}\,[14,34,45]\,[\widehat{51},45,\widehat{50}]-[13,23,34]\,\overline{[14,34,45]}\,[\widehat{51},45,\widehat{50}]\\
 &\phantom{=}-[13,23,34]\,[\widehat{41},34,45]\,\overline{[15,45,05]}\,,\\[3pt]
 G_{\rm AMMMM}
 &=-\overline{[02,12,23]}\,[03,23,34]\,[\widehat{40},34,45]-[02,12,23]\,\overline{[03,23,34]}\,[\widehat{40},34,45]\\
 &\phantom{=}-[02,12,23]\,[\widehat{30},23,34]\,\overline{[04,34,45]}\,.
\end{align*}
In the ordering of factors displayed above, $h=1,2,3$ indicates
that the first, second, or third triangle factor is barred, respectively. 

\paragraph{Explicit symbols.}
The algebra-valued map is given by
\[
 M_5^{2,1}(\mathbf a,\mathbf b,\boldsymbol{\alpha},\boldsymbol{\beta},\boldsymbol{\gamma})=
 \left.F_{\rm AAMMM}\,
 \mathbf a_1\mathbf b_2\boldsymbol{\alpha}_3\boldsymbol{\beta}_4\boldsymbol{\gamma}_5
 \right|_{y_i=\bar y_i=0,\ 1\leq i\leq5}\bar k\,.
\]
The right-hand Klein factor is $\bar k$ for both maps. Setting
$\tau_1,\tau_2\geq0$ and $\tau_3=1-\tau_1-\tau_2\geq0$, the oscillator symbol reads
\begin{equation}\label{eq:I76-quintic-full}
 F_{\rm AAMMM}=\sum_{h=1}^3
 \int d\nu_h\,d\tau_1\,d\tau_2\,
 \mathcal P_h\bar{\mathcal P}_h\,e^{E_h+\bar E_h}\,.
\end{equation}
The barred and unbarred factors depend on independent integration variables and
carry different homogeneity degrees; the index $h$ matches the ordering of the kernels above.

\smallskip\noindent
\emph{The two end positions.}
For $h=1,3$, we use the measure $d\nu_h=du_1\,dv_1\,du_2\,dv_2$ over the domain
\[
 \sum_{i=1}^3u_i=\sum_{i=1}^3v_i=1\,,\qquad
 u_i,v_i\geq0\,,\qquad u_iv_j-v_iu_j\leq0\quad(i<j)\,.
\]
Defining $\rho=1+\sum_{1\leq i<j\leq3}(u_iv_j-v_iu_j)$, we obtain
\begin{align*}
 \mathcal P_1&=(p_{12}+p_{13})^2\,,\qquad
 \mathcal P_3=(p_{02}+p_{12})^2\,,\\
 E_1&=p_{23}+\rho(p_{12}+p_{13})+u_1p_{14}-u_2p_{15}+u_3p_{01} +v_1(p_{24}+p_{34})-v_2(p_{25}+p_{35})+v_3(p_{02}+p_{03})\,,\\
 E_3&=p_{01}+\rho(p_{02}+p_{12})+v_1p_{23}-v_2p_{24}+v_3p_{25} +u_1(p_{03}+p_{13})-u_2(p_{04}+p_{14})+u_3(p_{05}+p_{15})\,.
\end{align*}

\noindent
\emph{The middle position.}
For $h=2$, we use $d\nu_2=du\,dv\,ds\,dt$ on the domain
$0\leq u\leq v\leq1$, $0\leq s\leq t\leq1$. Setting
$B_i=(1-t)p_{0i}+(1+s-t)p_{1i}-t p_{i5}$ for $i=2,3,4$, we have
\begingroup\small
\begin{align*}
 \mathcal P_2&=p_{12}+B_2\big[(1+u-v)p_{12}+u p_{13}-(1-u)p_{14}\big]\,,\\
 E_2&=(1-s)p_{01}-s p_{15}+(1+u-v)B_2+v p_{23}-(1-v)p_{24}
       +uB_3-(1-u)B_4\,.
\end{align*}
\endgroup

\noindent
\emph{The barred triangle.} Finally, we find
\begingroup\small
\begin{align*}
 \bar{\mathcal P}_1&=\bar p_{02}+\bar p_{12}-\bar p_{25}\,,\qquad
 \bar{\mathcal P}_2=\bar p_{02}+\bar p_{03}+\bar p_{12}+\bar p_{13}\,,\qquad
 \bar{\mathcal P}_3=\bar p_{12}+\bar p_{13}+\bar p_{14}\,,\\
 \bar E_1&=\bar p_{01}-\bar p_{05}-\bar p_{15}+(1-\tau_1)\bar{\mathcal P}_1
          +\tau_3(\bar p_{03}+\bar p_{13}-\bar p_{35})\\
 &\quad -(1-\tau_3)(\bar p_{04}+\bar p_{14}-\bar p_{45})
          +(1-\tau_2)\bar p_{23}-\tau_2\bar p_{24}\,,\\
 \bar E_2&=\bar p_{01}+\bar p_{23}+(1-\tau_1)\bar{\mathcal P}_2
          +\tau_3(\bar p_{04}+\bar p_{14})-(1-\tau_3)(\bar p_{05}+\bar p_{15})\\
 &\quad +(1-\tau_2)(\bar p_{24}+\bar p_{34})-\tau_2(\bar p_{25}+\bar p_{35})\,,\\
 \bar E_3={}&\bar p_{23}+\bar p_{24}+\bar p_{34}
 +(1-\tau_1)(\bar p_{12}+\bar p_{13}+\bar p_{14})
 +(1-\tau_3)\bar p_{01}+\tau_3\bar p_{15}\\
 &+\tau_2(\bar p_{02}+\bar p_{03}+\bar p_{04})
 +(1-\tau_2)(\bar p_{25}+\bar p_{35}+\bar p_{45})\,.
\end{align*}
\endgroup
The table below summarizes the locality properties of each term, listing all local pairs while keeping
the output slot of $H$ separate. Slot numbers refer to the respective
input words, and the output of $G$ is paired with an algebra element.
\[
 \begin{array}{c|c|c|c}
 h&H_{\rm AAMMM}\ \text{inputs}&H_{\rm AAMMM}\ \text{with output}
   &G_{\rm AMMMM}\ \text{inputs}\\ \hline
 1&(34),(45)&(04),(05)&(23),(34),(35),(45)\\
 2&(34),(45)&(05)&(23),(34),(45)\\
 3&(34),(35),(45)&(05)&(23),(24),(34),(45)
 \end{array}
\]
In principle, all remaining quintic vertices can also be constructed, though presenting them in a compact form requires a somewhat different language.

\footnotesize

\providecommand{\href}[2]{#2}\begingroup\raggedright\endgroup

\end{document}